\documentclass[aps,prl,reprint,floatfix,amsmath,amssymb]{revtex4-2}
\PassOptionsToPackage{hyphens}{url}
\usepackage{xcolor,graphicx,mathtools,booktabs,tikz}
\definecolor{referenceblue}{HTML}{194769}
\usepackage[colorlinks=true,linkcolor=black,citecolor=black,urlcolor=referenceblue]{hyperref}
\newcommand{\Perm}{\operatorname{Perm}}
\newcommand{\Tr}{\operatorname{Tr}}
\newcommand{\leanref}[1]{\csname leanlink:#1\endcsname}
\newcommand{\leanentry}[4]{%
  \expandafter\def\csname leanlink:#1\endcsname{%
    \href{https://github.com/ybzhang-nxu/amplitude-complexity-barriers/blob/abce98556f5015dfe05e0192855160fedda7a945/lean/Amplitude/#3.lean\#L#4}{\mbox{\small\sffamily Lean~#2}}}}
\leanentry{Amplitude.PivotChart.lift_project}{01}{PivotChart}{109-L111}
\leanentry{Amplitude.ChartDensity.identity}{02}{ChartDensity}{31-L61}
\leanentry{Amplitude.MHV.two_root_spinor_product}{03}{MHVCollapse}{142-L168}
\leanentry{Amplitude.MHV.cauchy_inverse}{04}{MHVCollapse}{286-L293}
\leanentry{Amplitude.MHV.borchardt_color_minor}{05}{MHVCollapse}{673-L678}
\leanentry{Amplitude.MHV.hamiltonian_minor_sum}{06}{RootedCycles}{160-L193}
\leanentry{Amplitude.MHV.hamiltonian_color_two_determinants}{07}{RootedCycles}{197-L213}
\leanentry{Amplitude.SpectatorFree.spectator_free_isolation}{08}{SpectatorFree}{159-L174}
\leanentry{Amplitude.NMHV.slice_hodges_minor}{09}{HodgesSlice}{41-L49}
\leanentry{Amplitude.LocalPoles.Residues.restrict_common_pole}{10}{LocalPoles}{128-L152}
\leanentry{Amplitude.FixedBeams.lift_fixed_evaluator}{11}{FixedBeams}{126-L152}
\leanentry{Amplitude.AnalyticPaths.expected_cost}{12}{AnalyticPaths}{143-L155}
\leanentry{Amplitude.UnaryGate.quadratic_work}{13}{UnaryGate}{156-L171}
\leanentry{Amplitude.JetClosure.regular_limit}{14}{JetClosure}{129-L137}
\leanentry{Amplitude.Helicity.ym_reduction}{15}{Helicity}{182-L208}
\leanentry{Amplitude.GravityWeight.chiral_projection}{16}{GravityWeight}{105-L110}
\leanentry{Amplitude.FullWeight.inclusive_of_swap_laws}{17}{FullWeightPermanent}{113-L128}
\leanentry{Amplitude.FullWeight.TreeWitness.marked_HE_twin_witness}{18}{TreeWitness}{182-L212}
\leanentry{Amplitude.EntrySeries.entry_jet}{19}{EntrySeries}{180-L193}
\leanentry{Amplitude.ClosureBound.finite_permanent}{20}{ClosureBound}{45-L50}
\leanentry{Routing.gaps}{21}{Bounds}{344-L359}
\leanentry{Routing.lowest_degree}{22}{Bounds}{507-L520}
\leanentry{Routing.return_iff}{23}{Bounds}{557-L576}
\leanentry{Amplitude.Matching.trace_matching}{24}{Matching}{317-L326}
\leanentry{Amplitude.Matching.block_identity}{25}{Matching}{255-L257}
\leanentry{Spectral.simultaneous}{26}{Bounds}{1000-L1013}
\leanentry{Plane.cycleTrace}{27}{Plane}{257-L264}
\leanentry{Plane.doubletCap}{28}{Plane}{188-L190}
\leanentry{Plane.filterAfterPadding}{29}{Plane}{163-L167}
\leanentry{Interpolation.determine}{30}{Interpolation}{132-L138}
\leanentry{Stabilization.stabilizes}{31}{Stabilization}{86-L91}
\leanentry{Stabilization.fixedLimit}{32}{Stabilization}{99-L106}
\leanentry{Simultaneous.finiteProduct}{33}{Simultaneous}{22-L49}
\leanentry{Simultaneous.twoStage}{34}{Simultaneous}{68-L89}
\leanentry{Amplitude.AnalyticPaths.locally_constant_cost_ae}{35}{AnalyticPaths}{120-L139}
\leanentry{Amplitude.ChartDensity.specialize_joint}{36}{ChartDensity}{124-L138}
\leanentry{Amplitude.ColorSupport.invariant_compression_mass}{37}{ColorSupport}{79-L96}
\leanentry{Amplitude.ColorSupport.su3_real_cartan_string_support}{38}{ColorSupport}{263-L274}
\leanentry{Amplitude.ColorSupport.compact_color_string_support}{39}{ColorSupport}{198-L222}
\leanentry{Amplitude.HierarchyBounds.contact_bound}{40}{HierarchyBounds}{76-L120}
\leanentry{Amplitude.HierarchyBounds.recurrence}{41}{HierarchyBounds}{53-L62}
\leanentry{Amplitude.HierarchyBounds.deletion}{42}{HierarchyBounds}{127-L182}
\leanentry{Amplitude.Precision.truncation}{43}{Precision}{29-L77}
\leanentry{Amplitude.HierarchyRecovery.recovery}{44}{HierarchyRecovery}{373-L375}
\leanentry{Amplitude.JetCompiler.compile_tape}{45}{JetCompiler}{264-L282}
\leanentry{Amplitude.GravityCompiler.compile_permanent}{46}{GravityCompiler}{49-L54}
\leanentry{Amplitude.EventBound.event_and_mean_bound}{47}{EventBound}{119-L133}
\leanentry{Amplitude.ClosureBound.event_and_mean_of_joint}{48}{ClosureBound}{61-L76}

\begin{document}
\hypersetup{pdftitle={Color Sums, Helicity, and the Complexity of Gluon and Graviton Tree Amplitudes},
  pdfauthor={Yaobo Zhang}}
\title{Color Sums, Helicity, and the Complexity\\of Gluon and Graviton Tree Amplitudes}
\author{Yaobo Zhang}
\email{yaobozhang@nxu.edu.cn}
\affiliation{School of Physics, Ningxia University, Yinchuan 750021, China}
\date{December 28, 2026}
\begin{abstract}
Two color sums with the same number of terms can have sharply different computational costs, even for the same maximally helicity-violating (MHV) gluon tree. In four-dimensional $\mathrm{SU}(N)$ Yang--Mills theory at fixed $N$, we sum the squared amplitude over both beam colors and restrict every outgoing color to a common fixed real subspace $V$. If the generators in $V$ commute, the sum takes $O(n)$ field operations for $n$ gluons. Otherwise, we give a complex border reduction from the $k\times k$ permanent using $O(k^2)$ external legs. For the full color sum, the reduction holds for every helicity assignment with at least two legs of each sign. For a prescribed gluon color component and for graviton trees in Einstein gravity, the threshold is three of each sign. Recent lower bounds for the permanent imply superpolynomial cost for deterministic exact evaluation in our model. On strongly ordered angular configurations, however, a deterministic algorithm approximates the full-color MHV weight to relative error $\epsilon$ in $\mathrm{poly}_N(n,1/\epsilon)$ arithmetic operations and tests.
\end{abstract}
\maketitle

\textit{A helicity threshold}---
To calculate the unpolarized four-jet cross section for $gg\to gggg$, Parke and Taylor left the helicity sum until the end \cite{PTFourJets}. Up to permutations and parity, they needed just two nonzero helicity configurations. With all legs outgoing, $({-}{-}{+}{+}{+}{+})$ and $({-}{-}{-}{+}{+}{+})$ differ by one flip. In their 1986 Letter \cite{PT}, Parke and Taylor noted that only two-particle denominators survived in the leading-color squared amplitude for the first configuration. They added, ``We do not expect such a simple expression for the other helicity amplitudes.''

The flip opens a three-particle channel \cite{MPX}. At $(p_2+p_3+p_4)^2=0$ the residue factors into two four-gluon trees, each with two negative helicities. Such maximally helicity-violating (MHV) trees remain simple at higher multiplicity. A Parke--Taylor product gives each cyclic gluon order \cite{PT,MPX,BG}. For one choice of external colors even the sum over orders is a product. The MHV graviton tree is a single reduced determinant \cite{Hodges}. In a next-to-MHV (NMHV) amplitude, how much work does it take to sum over the ways of distributing the particles between the two MHV trees?

Consider eight particles. Arrange four positive-helicity legs in a $2\times2$ array. We choose complex momenta so that two channels share a pole. One sends the diagonal pair to the left tree, the other the off-diagonal pair. If $y_{ij}$ is the ratio of the factors for placing leg $ij$ on the left or right, the normalized residue is $y_{11}y_{22}+y_{12}y_{21}$. A determinant would subtract the second product. On a $k\times k$ array the allowed assignments give the permanent $\Perm_k(Y)=\sum_{\pi\in\mathfrak S_k}\prod_i y_{i,\pi(i)}$. Each matrix entry is controlled by its own spinor.

In 1926 Dirac wrote these two polynomials in consecutive equations for the symmetric and antisymmetric products of one-particle wave functions \cite[Eqs.~(14) and (15)]{Dirac1926}. Here all particles remain bosons. Each permutation specifies which legs join each of the two trees.

There is a second way to obtain the same polynomial. Keep the MHV helicities and change only the color sum. For two beams and $n-2$ outgoing gluons, sum both beam colors and retain two orthonormal color directions on each outgoing leg. In $\mathrm{SU}(3)$ the two diagonal generators give a product. Replace them by the two off-diagonal Pauli generators in one $2\times2$ block. There are still $2^{n-2}$ outgoing assignments. Their squared amplitudes now sum to a function from which we recover a general permanent. The distinction is whether the generators commute.

\begin{table}[t]
\caption{Exact trees and full-color weights with $r=\min(n_+,n_-)$. The $O(\cdot)$ entries give upper bounds. $\Perm_k$ denotes a border reduction with $k=\Theta(\sqrt n)$ for every helicity placement. The prescribed colors lie in one $2\times2$ block of the complexified color algebra.}
\label{tab:result}
\begin{ruledtabular}
\begin{tabular}{lcc}
Observable & $r=2$ & $r\ge3$\\
\hline
One cyclic gluon order & $O(n)$ & $O(n^4)$\\
Gluons, colors $E,F,H,\ldots,H$ & $O(n)$ & $\Perm_k$\\
Full-color gluon weight & $\Perm_k$ & $\Perm_k$\\
Einstein gravitons & $O(n\log^2 n)$ & $\Perm_k$
\end{tabular}
\end{ruledtabular}
\end{table}

Table~\ref{tab:result} locates the threshold. For $r<2$ the generic rational trees vanish for $n\ge4$. At $r=2$ the formulas above or their parity conjugates apply. For $r\ge3$ we recover the permanent from both the prescribed gluon component and the graviton amplitude, even with equal numbers of both helicities. A single cyclic order remains polynomial throughout by Berends--Giele recursion \cite{BG}.

The distinction between a component and a sum matters already in the first column. For the full MHV color sum at fixed $N$, the work of Thasci, edited by Herzog \cite{Thasci}, gave a reduction using $\Theta(k^4)$ legs. The leading-color construction in the same work uses $\Theta(k^2)$. We obtain the quadratic threshold at fixed $N$, including for the physical $\mathrm{SU}(3)$ sum. The helicity threshold and the inclusive weights were treated in the \href{https://arxiv.org/abs/2612.05160v2}{preceding version}. Here we classify the common outgoing color projections at MHV, include full color for every nonvanishing helicity word, and give a relative approximation on a class of real events.

Return now to the sum that Parke and Taylor postponed. For five gluons the color-summed square depends on the choice of the two negative legs $i,j$ only through $(p_i\cdot p_j)^4$. Including parity, the helicity sum simply replaces this factor by $2\sum_{a<b}(p_a\cdot p_b)^4$ \cite{MPX}. At six points, MHV amplitudes and their parity conjugates account for 30 of the 50 nonvanishing helicity assignments. The other 20 have three helicities of each sign. In 1988 Kunszt and Stirling estimated the full helicity sum at leading color by multiplying the contribution of the first 30 by $50/30=5/3$ \cite{KunsztStirling,ManganoParke}.

Could the sum over unobserved states be easier to compute than a single amplitude? A direct calculation of the unpolarized weight at fixed momenta might bypass the individual amplitudes. We show how to recover a general permanent from either exact sum
\begin{equation}
 W_n=\sum_{\mathbf c,\mathbf h}|\mathcal A_{\mathbf h}(\mathbf c)|^2,
 \qquad G_n=\sum_{\mathbf h}|\mathcal M_{\mathbf h}|^2 ,
 \label{eq:weight}
\end{equation}
where $\mathcal A$ and $\mathcal M$ are gluon and graviton trees, $\mathbf h$ labels helicities, and $\mathbf c$ labels gluon colors in an orthonormal adjoint basis. We omit couplings and initial-state averages. The key is to reverse part of the original calculation. A complex collinear pole selects a parent helicity even after summing over the daughter helicities. For even $n$, pairing the legs this way isolates the square of a single amplitude for $n/2$ gravitons. This square involves no complex conjugation [Eq.~(\ref{eq:chiral})]. For gluons we must still sum over the parent colors. In further collinear limits we arrange for this sum to cancel interference between distinct permutations while retaining every diagonal term with equal weight.

\textit{Why the permanent?}---
Both the determinant and the permanent have $k!$ terms. In a determinant, adding a multiple of one row to another produces extra terms that cancel in pairs. In the permanent the same pairs add.

Can changing entry signs turn a permanent into a determinant? Negating $y_{12}$ works in our eight-particle example. The next square array, with $3^2+4=13$ legs in all, illustrates the obstruction in Szeg{\H o}'s solution to a 1913 problem of P{\'o}lya \cite{McCuaig}. Each entry of a $3\times3$ matrix occurs in two of the six permutation products. Negating it leaves the product of their coefficient signs unchanged. That product is $-1$ for the determinant and $+1$ for the permanent.

On a zero--one matrix the permanent counts the ways to choose a 1 in each row without repeating a column. In 1979 Valiant proved this counting problem $\#\mathrm P$-complete \cite{ValiantCounting}.

Valiant's algebraic theorem \cite{Valiant,Burgisser24} concerns polynomial families. In $\mathrm{VP}$ the degree, variable count, and arithmetic circuit size are polynomially bounded. Summing $g(x,b)$ in $\mathrm{VP}$ over all assignments to polynomially many bits $b$ gives $\mathrm{VNP}$. Over $\mathbb C$ the permanent is $\mathrm{VNP}$-complete. Every such sum is a permanent of polynomially larger order with variables and constants as entries.

Completeness alone gives no superpolynomial lower bound. In 1982 Jerrum and Snir \cite{JerrumSnir} proved that using only addition, multiplication, and nonnegative constants requires exactly $k(2^{k-1}-1)$ multiplications for the permanent. A term using one column twice can never cancel. These rules exclude the very cancellations that simplified the six-gluon calculation.

Two recent preprints \cite{Claude,OpenAI} prove superpolynomial lower bounds for certain $\mathrm{VNP}$ sums even when cancellations are allowed. Valiant's substitutions transfer the bounds to the permanent. We recover it from scattering amplitudes by taking normalized limits.

Let $S_n$ count binary field operations in a rational circuit on external spinors, with reuse and arbitrary constants fixed across events \cite{BCS97}. Near a pole, intermediate values can diverge while the normalized output stays finite. The reductions below convert a circuit for any case marked $\Perm_k$ in Table~\ref{tab:result} or for either inclusive weight into division-free circuits converging coefficientwise to the permanent, with polynomial overhead. The least size sufficient in this limit is the permanent's \emph{border complexity} \cite{Burgisser24,Burgisser}.

The reduction is independent of lower bounds. Theorem~1.4 of Ref.~\cite{Claude} covers Laurent-series limits. Theorem~1.1 of Ref.~\cite{OpenAI} requires convergence only in degree $k$ (Sec.~\ref{sm:recovery}). For large $n$ these imply, respectively,
\begin{align}
 S_n&\ge 2^{\Omega((\log n)^{4/3})},\notag\\
 S_n&\ge \exp\!\left[c\frac{(\log n)^2}{(\log\log n)^2}\right]
 \quad(c>0).
 \label{eq:bounds}
\end{align}
For each deterministic exact algorithm in our model these bounds apply to almost every event in an open physical region, even at fixed beam momenta. For approximate values the conclusion can change, even on the same open sets.

\textit{The MHV starting point}---
The gluon color decomposition sums cyclic amplitudes with their color factors \cite{MPX,DDM}. Write $p_i=\lambda_i\tilde\lambda_i^t$, $\langle ij\rangle=\det(\lambda_i,\lambda_j)$ and $[ij]=\det(\tilde\lambda_i,\tilde\lambda_j)$. For $\mathrm{SU}(N)$, $N\ge2$, use matrix units $E=E_{12}$ and $F=E_{21}$ on legs 1 and 2, and $H=E_{11}-E_{22}$ on the other legs. With negative helicities on $i,j$, the sum gives, up to a common phase,
\begin{equation}
 \mathcal A^{\rm MHV}_{EFH\cdots H}
 =-\frac{\langle ij\rangle^4}{\langle12\rangle^2}
   \prod_{a=3}^n\frac{2\langle12\rangle}
                         {\langle1a\rangle\langle2a\rangle}.
 \label{eq:product}
\end{equation}
To insert one more $H$, sum over the gaps where it can enter a trace. In the chart $\lambda_i=\alpha_i(1,z_i)^t$ the spinor scales factor out. The kinematic factor for inserting $a$ between $b$ and $c$ is $(z_a-z_b)^{-1}-(z_a-z_c)^{-1}$. When we sum over gaps, the two contributions next to any earlier $H$ cancel because the colors commute. Only the gaps at $E$ and $F$ survive, giving the factor indexed by $a$ in Eq.~(\ref{eq:product}). Related products occur in multiphoton MHV amplitudes \cite{KleissStirling1986,OzerenStirling2005}. Unnormalized Hermitian colors $(\sigma_x,\sigma_x)$ at even $n$ and $(\sigma_x,\sigma_y)$ at odd $n$ give $2$ and $2i$ times the same component at every helicity.

A permanent already appears at MHV. For general prescribed Cartan--Weyl colors the sum over cyclic orders involves permanents of Cauchy blocks $C_{ij}=1/(z_j^\prime-z_i)$, fixed by two lists of spinor coordinates. Borchardt's 1857 paper \cite{BorchardtOriginal,Borchardt} gives $\Perm C=\det(C^{\circ2})/\det C$, where $C^{\circ2}$ denotes the entrywise square. This identity lets us evaluate the full MHV color component with two determinants (End Matter).

\textit{Two color directions per gluon}---
Fix the two negative helicities $u,v$. In the scattering equations all cyclic orders have support on the same MHV solution \cite{CHYfull,DTWmhv,DTWsector}. The numerator $\langle uv\rangle^4$ is common to them all. What remains to be computed on this solution?

Let $V$ be a fixed real subspace of the compact color algebra, represented by Hermitian generators with $\Tr(T_aT_b)=\delta_{ab}$. Denote the full orthonormal basis by $\mathcal B$ and a basis orthonormal in $V$ by $\mathcal B_V$. At real momenta put
\begin{equation}
 W[V]=\sum_{a,b\in\mathcal B}
 \sum_{c_3,\ldots,c_n\in\mathcal B_V}
 |\mathcal A_{uv}(a,b,c_3,\ldots,c_n)|^2 .
 \label{eq:projected}
\end{equation}
This contraction depends only on the projector. A restricted sum probes the color tensor. The full adjoint gives the usual color sum at fixed helicities.

\textit{Theorem 1 (color)}---Fix $N\ge2$. If $[V,V]=0$, then $W[V]$ costs $O_N(n)$ field operations. Otherwise for $k\ge2$ and every $n\ge b_V k^2$,
\begin{equation}
 \underline L(\Perm_k)\le C_V(S_n+n)(2k+1)^2.
 \label{eq:cost}
\end{equation}
Here $\underline L$ is border complexity over $\mathbb C$. The constants may depend on the embedding of $V$. The statement holds for rational circuits and, for each fixed deterministic exact evaluator in the model below, for its executed cost at almost every event on a regular open patch. Both beams may be fixed.

Strip $\langle uv\rangle^4\prod_i\alpha_i^{-2}$ from the tree. Denote the sum of cyclic traces divided by the corresponding cyclic products of $z$ differences by $F_S$ on a label set $S$. The gap cancellation used in Eq.~(\ref{eq:product}) gives, for $i\in S$ and $|S|\ge3$,
\begin{equation}
 F_S=\sum_{j\ne i}
 \frac{F_{S\setminus\{i\}}(T_j\leftarrow[T_j,T_i])}{z_i-z_j}.
 \label{eq:insertion}
\end{equation}
The two gaps next to $j$ give opposite signs and opposite matrix orders. The two-point seed is $-\Tr(T_aT_b)/(z_a-z_b)^2$. This insertion formula holds at finite energies.

Commuting generators can be diagonalized together. Only the beam colors $E_{ab},E_{ba}$ contribute in a Cartan--Weyl basis. For each such pair, every outgoing label supplies the same squared charge $\sum_{H\in\mathcal B_V}|H_{aa}-H_{bb}|^2$. For the full Cartan plane $\mathfrak t$ of $\mathrm{SU}(3)$ this is two. Restoring the spinor factors gives
\begin{equation}
 W[\mathfrak t]=6\frac{|\langle uv\rangle|^8}{|\langle12\rangle|^4}
 \prod_{j=3}^n\frac{2|\langle12\rangle|^2}
 {|\langle1j\rangle\langle2j\rangle|^2}.
 \label{eq:easy}
\end{equation}
For $E_{13},E_{31}$ the two conventional Cartan generators have squared charges $1/2$ and $3/2$. Every outgoing string contributes to this product.

\textit{Why a second matching?}---
For the Pauli plane $D$, two successive brackets preserve $D$ and the third triplet direction separately. Continue the two angular lists $z,\bar z$ independently from the real patch. Collinear limits in different orders give two adjoint chains \cite{DDM}. A pair of labels shared by the chains can enter the two orders differently. On $D\otimes D$ its normalized tensor is $2\alpha P+\beta S$, where $P$ projects onto the invariant pairing and $S$ interchanges the factors. Put $K=S-P$. Choosing $\alpha=(1-\xi)/2$ and $\beta=\xi$ gives $P+\xi K$.

Two further pairs at $(\alpha,\beta)=(0,1),(1,-1)$ eliminate the doublets and the third triplet direction. We first clear denominators at generic slopes and then specialize the resulting polynomials. This order permits the two singular parameter choices (Sec.~\ref{sm:plane}).

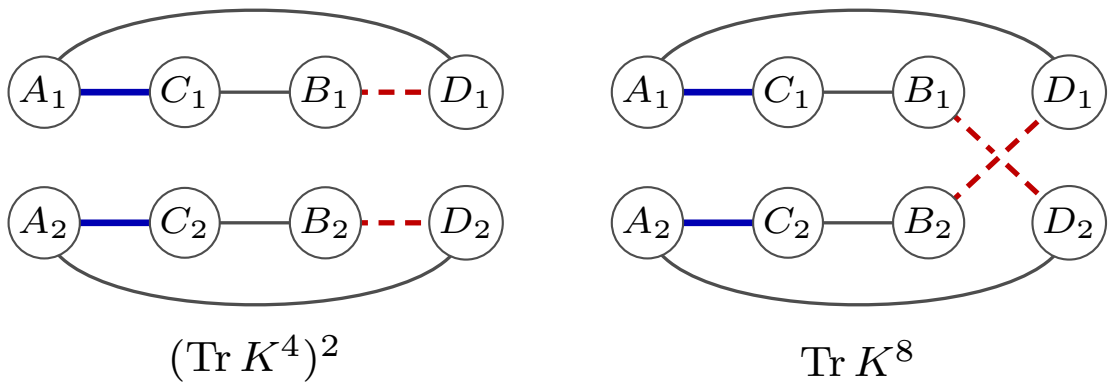
\begin{figure}[!htbp]
\centering
\begin{tikzpicture}[x=.60cm,y=.64cm,
  vertex/.style={circle,draw=black!70,fill=white,inner sep=.7pt,minimum size=12.5pt,font=\scriptsize},
  first/.style={draw=blue!70!black,line width=1.25pt},
  second/.style={draw=red!75!black,line width=1pt,densely dashed},
  link/.style={draw=black!70,line width=.62pt}]
\foreach \offset/\pair/\cycles in {0/0/{(\mathrm{Tr}\,K^4)^2},6.65/1/{\mathrm{Tr}\,K^8}}{
 \begin{scope}[shift={(\offset,0)}]
 \foreach \i/\y in {1/1.35,2/0}{
  \coordinate (A\i) at (0,\y);
  \coordinate (C\i) at (1.55,\y);
  \coordinate (B\i) at (3.10,\y);
  \coordinate (D\i) at (4.65,\y);
  \draw[first] (A\i)--(C\i);
  \draw[link] (C\i)--(B\i);
 }
 \draw[link] (D1) .. controls (4.65,2.48) and (0,2.48) .. (A1);
 \draw[link] (D2) .. controls (4.65,-1.13) and (0,-1.13) .. (A2);
 \ifnum\pair=0
   \draw[second] (B1)--(D1); \draw[second] (B2)--(D2);
 \else
   \draw[second] (B1)--(D2); \draw[white,line width=2.8pt] (B2)--(D1);
   \draw[second] (B2)--(D1);
 \fi
 \foreach \lbl in {A,C,B,D}
  \foreach \i in {1,2} \node[vertex] at (\lbl\i) {$\lbl_{\i}$};
 \node[font=\footnotesize] at (2.325,-1.40) {$\cycles$};
 \end{scope}
}
\end{tikzpicture}
\caption{How the second matching equalizes the two coefficients
at $k=2$. Fix the first matching $A_iC_i$ (blue).
The two choices of the second matching $B_{\sigma(i)}D_i$ (dashed)
give two four-cycles or one eight-cycle, including the compulsory
links (gray). Exchanging the first matching interchanges the two
weights. Their sum is unchanged.}
\label{fig:average}
\end{figure}

Take two $k\times k$ arrays with weights $\xi=qY_{ij}$ and $\xi=q$, respectively. Connect their vertices by $2k$ compulsory $K$'s as in Fig.~\ref{fig:average}. Each of the $2k(k+1)$ sites uses one variable or compulsory pair and two further $P$ pairs to route the indices. Including the beams and the two filters gives $6+12k(k+1)$ legs. Subtracting the unwanted contributions explicitly saves four legs. Single insertions at the start of the chains allow any larger multiplicity.

Every vertex must touch a second $K$ since $KP=0$. At order $q^{2k}$ the choices therefore form two perfect matchings $\pi,\sigma$. A cycle of length $l$ in $\sigma^{-1}\pi$ carries $4l$ copies of $K$. Since $K^2=I-P$, its trace is three. For fixed $\pi$, varying $\sigma$ runs through all return permutations. For \emph{any} weight $w$ on these permutations,
\begin{align}
 &\sum_{\pi,\sigma}w(\sigma^{-1}\pi)\prod_iY_{i,\pi(i)}
 \notag\\[-2pt]
 &\hspace{12mm}=\left(\sum_{\tau}w(\tau)\right)\Perm_k(Y).
 \label{eq:average}
\end{align}
For the plane $w(\tau)=3^{\#\mathrm{cycles}(\tau)}$. At $k=2$ the two coefficients are both $3^2+3=12$, apart from common factors. More generally, with $J$ the all-ones matrix and the cycle weight $\alpha^{\#\mathrm{cycles}}$ in the $\alpha$-permanent \cite{VereJones,Crane},
\begin{equation}
 \Perm^{(\alpha)}\!\begin{pmatrix}0&Y\\J&0\end{pmatrix}
 =\left[\prod_{j=0}^{k-1}(\alpha+j)\right]\Perm_k(Y).
 \label{eq:block}
\end{equation}
Every contributing permutation alternates between the two blocks. Applied to the local operators of Ref.~\cite{Thasci} at $\alpha=N^2-1$, Eq.~(\ref{eq:block}) reduces the sufficient number of legs at $N=k=3$ from 4651 to 196 (Sec.~\ref{sm:matchings}). This count uses that work's operators. The independent construction in Secs.~\ref{sm:tensors}--\ref{sm:matchings} allows weights depending on the cycle lengths.

\textit{Beyond a Pauli plane}---
Why should a pair of noncommuting colors suffice in a general embedding? Even if the allowed colors generate the entire algebra, nested brackets of one length can miss most of it. For example, the subspace of pairs $(x,2x)$ with $x\in\mathfrak{su}(2)$ generates two copies, but brackets of length $l$ always give $(y,2^l y)$. A sum over the original labels also introduces their covariance in the space of bracket outputs.

We use two traces. A two-valent trace measures a metric $g$ on the fused colors. A four-valent trace measures a double bracket in that metric. To join them we need the inverse metric. The difficulty is to realize all these operations with the same angles across representations and with a bounded number of physical legs at each site.

Take the joint complex Zariski closure $X_m$ of normalized open chains on $4m$ labels, restricted to matching parity sectors. Concatenation gives $X_m X_l\subseteq X_{m+l}$. Ordering two long groups oppositely in the two copies gives $C_l\in X_l$ tending to an invertible limit. Translate a set of maximum dimension by $C_l$ for every sufficiently large $l$. Its image is closed and irreducible of the same dimension, so it fills the target. Thus all sufficiently late dimensions are maximal. For all sufficiently large $m,l$,
\[
 X_{m+1}C_l=X_{m+l+1}=X_m C_{l+1}.
\]
Since $C_{l+1}C_l^{-1}\to I$, closedness gives $X_m\subseteq X_{m+1}$. Equal dimension gives equality. An identity and a trace pairing obtained as long-chain limits now belong to a closure at one fixed length.

A second stabilization keeps two arguments open. Insert the full color covariances before passing to the nonsingular part of $g$. A path of $2u+1$ bivalent vertices gives positive-base exponential sums in $u$. A polynomial identity valid on the stable tail holds also at $u=-1$, which gives the inverse metric up to a known power of the normalization. First replace all the separators by trace pairings. Only then can we compress the edges and insert the inverse metrics. This order preserves one simultaneous circuit bound. A connected graph forces a common factor. Its positive cycle traces give a nonzero coefficient in Eq.~(\ref{eq:average}). The lengths depend on $V$ alone (Sec.~\ref{sm:allspaces}).

\textit{Theorem 2 (helicity)}---For every placement with $r\ge3$, the gluon component with colors $E,F,H,\ldots,H$ and the Einstein graviton tree obey Eq.~(\ref{eq:reduction}) below. At $r=2$ they admit rational circuits of sizes $O(n)$ and $O(n\log^2 n)$, respectively. Both inclusive weights in Eq.~(\ref{eq:weight}) obey the same reduction. With all gluon colors summed and helicities fixed, Eq.~(\ref{eq:cost}) holds already at $r\ge2$, with constants depending only on $N$.

For the full-color statement, take the less numerous helicity to be negative. Merge two negative gluons in the first copy and the corresponding two positive gluons in the conjugate copy. The leading collinear term fixes the parent helicity and contracts the daughter colors to $C_A\delta_{ab}$. Repeating $r-2$ times leaves an MHV weight on $n-r+2$ legs. Summing also over placements at MHV changes only a known numerator (Sec.~\ref{sm:matchings}). A sum over \emph{all} helicities calls for a different argument. We first consider a single amplitude.

At MHV the Hodges matrix retains its form after one elimination. Cachazo and Day \cite{CachazoDay2026} update the square spinors and diagonal entries in linear time per step, giving $O(n^2)$ operations. We use the resultant form of the reduced determinant \cite{CachazoResultants2013,MaiZhangMHV}. Momentum conservation leaves two polynomials of degree at most $n-3$. Fast polynomial arithmetic evaluates their resultant and the normalization directly from the spinors in $O(n\log^2 n)$ operations (Sec.~\ref{sm:resultant}).

\textit{Encoding assignments in a propagator}---
Start with two negative helicities on $1,2$ and flip leg $3$. Put $1,3$ on the left, $2,n$ on the right. At eight points, give legs $4,5,6,7$ weights $10,28,12,30$ in row order. Only $10+30$ and $28+12$ reach 40. For $k^2$ legs choose base $B=k+1$ and set
\begin{equation}
 w_{ij}=B^{i-1}+B^{k+j-1},\qquad T=\sum_{d=0}^{2k-1}B^d .
 \label{eq:digits}
\end{equation}
Each array leg increments one row digit and one column digit. As in Karp's encoding of exact cover \cite{Karp1972}, there are no carries. A subset reaches $T$ exactly when it selects one entry in each row and column \cite{MatchingNote}.\nocite{Prunescu} Give any surplus legs weight $10(T+1)$.

We impose this condition at a propagator pole while conserving four-momentum and leaving $k^2$ entries free. Take $\lambda=(1,x)^t$ on each leg and $\tilde\lambda=(0,-w)^t$ on every weighted leg. The weighted legs have parallel square spinors and free angle slopes $x$. The four hard slopes on legs $1,3,2,n$ are $-1,1,-7,7$, respectively. Give these legs first square-spinor components $-1/2,1/2,1/14,-1/14$. Set the second components on legs $1,3$ to $(T+e)/2$ and solve conservation for the other two. For the subset $S$ joining $1,3$ on the left the inverse propagator is
\begin{equation}
 P_{13S}^{\,2}=\sum_{a\in S}w_a-T-e.
 \label{eq:cut}
\end{equation}
Indeed, the first column of $P_{13S}=p_1+p_3+\sum_{a\in S}p_a$ is $(0,1)^t$, so its determinant reads the required sum from the second column. For generic distinct weighted slopes near 5, every other channel with hard legs on both sides stays off shell.

Every sum of weighted momenta is itself null. Yet for three or more weighted legs the corresponding lower tree has at most one negative helicity and vanishes as a rational function. For a positive pair only the branch $\langle ab\rangle=0$ can have a pole. Here the angles are distinct. At each matching pole the product of the two MHV trees has a regular extension nearby. Subtracting these products divided by their propagator denominators removes all poles through the point. Thus the residues add with no higher pole when the denominators coincide (Sec.~\ref{sm:slice} \cite{Supplement}).

To compute the residue, we need the factor each leg contributes on either side of the cut. In gravity the MHV sum over labeled trees \cite{GravityTrees} admits a determinant representation whose principal Hodges minors sum over rooted forests \cite{FengHe2012}. On this slice, deleting the two hard legs and the internal leg leaves a diagonal minor on each side. A leg with slope $x_a$ contributes $w_a/(x_a^2-1)$ on the left or $w_a/(49-x_a^2)$ on the right. For gluons the $H$ insertion in Eq.~(\ref{eq:product}) gives $-2/(x_a+1)$ on the left or $2/(x_a+7)$ on the right. Divide out the product $K$ of all right-hand factors and the common hard prefactor. For each selected leg the remaining factor $y$ is its left factor divided by its right factor. For the gluon amplitude $\mathcal T_n=\mathcal A_n$ or the graviton amplitude $\mathcal T_n=\mathcal M_n$, summing the residues gives
\begin{align}
 \left.e\mathcal T_n/K\right|_{e=0}
  &=\Perm_k\!\left((y(x_{ij}))_{ij}\right),\notag\\
 y_{\rm GR}(x)&=\frac{49-x^2}{x^2-1},\qquad
 y_{\rm YM}(x)=-\frac{x+7}{x+1}.
 \label{eq:residue}
\end{align}
The derivative of the inverse propagator is $-1$ for every matching. With $U$ the set of weighted legs and the tree phase stripped, the two normalizations are
\begin{align}
 K_{\rm YM}&=\frac{16}{7}\prod_{a\in U}\frac{2}{x_a+7},\notag\\
 K_{\rm GR}&=\pm\frac{16}{49}\prod_{a\in U}\frac{w_a}{49-x_a^2}.
\end{align}
Moving one node of an MHV Cauchy block changes an entire row or column. Here each $y$ is locally invertible, so we can vary one entry at a time while conserving momentum. Independent checks at eight and nine points using MHV vertices \cite{MHVrules,Risager} and the KLT momentum kernel \cite{KLT,Kernel} reproduce the residues modulo a prime (Sec.~\ref{sm:checks}).

\textit{Why every placement?}---By parity take $n_-\le n_+$. In gravity merge excess negative legs in pairs at $[ab]=0$. The $(--+)$ three-point vertex leaves a negative parent, so the residue removes one negative leg. Stop at three. For gluons first merge each positive $E$ or $F$ with a negative $H$ at $\langle ab\rangle=0$. The $(++-)$ vertex leaves a negative charged parent. Then merge excess negative $H$ legs with the negative $E$ at $[ab]=0$. The commutators $[E,H]=-2E$ and $[F,H]=2F$ preserve the charged colors up to scale. At least $n/2+1$ legs remain, with precisely the helicities used in Eq.~(\ref{eq:residue}).

\textit{Inside the polarization sum}---
For even $n$, group the external particles into daughter pairs. After complexification each polarization sum pairs opposite helicities in the two copies of the amplitude. At $\langle ab\rangle=0$, a double pole requires two $(++-)$ vertices \cite{DixonReview,BDPR}. Equal daughter helicities would force two negative daughters in one copy. Mixed helicities give a positive internal leg at both vertices and thus a negative parent in both remaining trees. Before setting $\lambda_a=\lambda_b$, multiply by $\langle ab\rangle^2$ for gluons or $(\langle ab\rangle/[ab])^2$ for gravitons. The two mixed choices exchange factors and add. The branch $[ab]=0$ selects a positive parent. The daughter color sum identifies the two gluon parent colors. These poles use complex momenta with only one bracket vanishing.

Taking these limits successively at otherwise generic momenta isolates, up to known nonzero factors,
\begin{equation}
 \sum_{\mathbf c}\mathcal A_{\mathbf h}(\mathbf c)^2
 \quad\text{or}\quad \mathcal M_{\mathbf h}^2
 \label{eq:chiral}
\end{equation}
on $n/2$ legs. These are bilinear squares without conjugation, in a Hermitian basis for the gluons. For MHV gluons, Ganguly \cite[Eq.~(29)]{Ganguly} expressed this bilinear at any multiplicity as a color factor times the sum of the squares of the ordered amplitudes. The physical MHV weight of Theorem~1 involves complex conjugation. Choose three negative parents and extract the coefficient of $e^{-2}$. In gravity Eq.~(\ref{eq:residue}) immediately gives the square of a permanent. For gluons, distinct matching residues can still interfere.

\begin{figure}[t]
\centering
\includegraphics[width=.85\columnwidth]{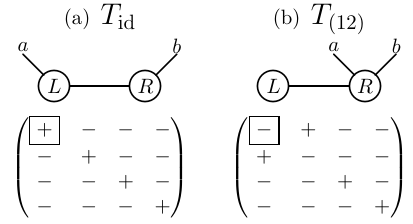}
\caption{Exchange of twin colors at each site for $k=4$. The signs denote symmetry or antisymmetry of the leading tensor $T_\pi$. At $(1,1)$ the twins split between $L,R$ for the identity (a) and both join $R$ for the transposition $(12)$ (b). Opposite boxed signs imply zero interference after the color sum.}
\label{fig:twins}
\end{figure}

To separate the assignments, put twin positive-helicity parents of equal weight at each site $ij$. Use $B=2k+1$ in Eq.~(\ref{eq:digits}) to prevent carries with two legs per site. Give the twins angle slopes differing by $tX_{ij}$. At a selected site one twin joins each MHV tree. At leading order as $t\to0$, either can go left with the same kinematic factor, so their color tensor is symmetric. At an unused site both twins join the right tree, where the pole fuses them into an antisymmetric color commutator. For distinct matchings, exchange colors at a site selected by just one of them (Fig.~\ref{fig:twins}). This preserves the color sum and reverses the leading interference term, so it vanishes. Each unused site supplies a pole $1/(tX_{ij})$ in each copy. Multiplying each residue by $t^{k^2-k}\prod_{ij} X_{ij}$ and sending $t$ to zero leaves one factor $X_{ij}$ per selected site.

It remains to give the diagonal terms equal weight. With $k=2^d$ columns, merge neighboring sites in each row in successive collinear limits. The resulting binary tree of commutators can carry the selected leaf to any other position by swapping children. The kinematic factors agree once the row has merged, and squaring removes the signs from the swaps. With real slopes all color components have a common phase in a Hermitian basis, so a single nonzero tensor evaluation suffices. The End Matter gives such an evaluation even at depth one. All diagonal contractions have a common value $C_k\ne0$. After removing the pole factors the gluon result is
\begin{equation}
 C_k\sum_{\pi}\prod_{i=1}^k X_{i,\pi(i)}^2
       = C_k\Perm_k(X^{\circ2}).
 \label{eq:inclusive-perm}
\end{equation}
For odd $n$ one can first recover the preceding even weight. Use a leading soft graviton \cite{CS} or average two orthogonal real gluon splittings \cite{CataniSeymour} (Sec.~\ref{sm:full}).

\textit{What an exact algorithm must compute}---
Let $\underline L$ denote division-free border size over $\mathbb C$. For the two specified amplitudes at $r\ge3$ and both inclusive weights we find
\begin{equation}
 \underline L(\Perm_k)\le C_N(S_n+n)(k+1)^2 .
 \label{eq:reduction}
\end{equation}
These four reductions hold for $k=2^d\ge2$ and $n\ge4k^2+8$, allowing $k=\Theta(\sqrt n)$ at every large $n$. For amplitudes with only $1,2,3$ negative, $n\ge k^2+4$ suffices for any $k\ge2$. Padding by an identity block preserves the permanent. Polynomial-size scattering circuits would therefore put $\mathrm{VNP}$ in the coefficientwise closure of $\mathrm{VP}$ \cite{Valiant,Burgisser24}.

How can a complex pole constrain a calculation on real events far from any singularity? Exact values on an open patch determine the rational observable and hence its residues. We must bound the cost of extracting them. Consider a deterministic algorithm exact on such a patch of regular $2\to n-2$ scattering. Use spinors for amplitudes and momenta for weights. Allow field operations, sign and equality tests \cite{BSS89}, square roots and even unary real analytic functions on open domains. Let $S_n$ now count the operations and tests on the executed path. At almost every event this path is valid and analytic on a neighborhood. Indeed, each test on an analytic patch is locally fixed except on zeros of a nontrivial analytic function, a set of measure zero \cite{Mityagin}. Identically zero arguments are handled separately. If both noncollinear incoming momenta are fixed, a common change of spinor bases sends a varying incoming pair to the fixed one. Homogeneity restores the answer with $O(n)$ operations (Sec.~\ref{sm:limits}).

In free spinor coordinates at a lifted physical center $p$, expand the path along $p+\sum_{i=1}^k z^i v_i$ with variable vectors $v_i$ through order $k$. Its Taylor coefficients have a shared division-free circuit costing $O((S_n+n)(k+1)^2)$ operations \cite{Strassen,DuttaJindalPandeySinhababu2021}. These coefficients belong to the rational scattering observable. Any polynomial relation obeyed by all coefficient vectors of circuits of that size therefore gives a rational identity in $p$ on the patch. Zariski density of the lifted real patch extends these identities to all regular complex centers. This is precisely the bound in the Zariski closure. Taking a normalized residue preserves it (End Matter).

Only after taking the residues do we let slopes coincide. The resulting functions are regular at the chosen centers. In Eq.~(\ref{eq:residue}), $y_{\rm YM}(-4)=y_{\rm GR}(5)=1$ and both derivatives are nonzero. Invert locally to set each entry to $1+zY_{ij}$ through order $k$. In Eq.~(\ref{eq:inclusive-perm}) divide by the nonzero constant $C_k$ and set $X_{ij}=\sqrt{1+zY_{ij}}$. For $G_n$ remove known factors and take the series square root with constant term $k!$ \cite{Kaltofen1987,IkenmeyerSanyal2022}. In all four cases the coefficient of $z^k$ is $\Perm_k(Y)$ (Sec.~\ref{sm:recovery}). This proves Eq.~(\ref{eq:reduction}) for almost every event and gives the same lower bounds on mean cost under any absolutely continuous distribution on the patch.

For the color networks keep the joint Taylor coefficients through order $2k$. Before specializing the second grid to ones, the term of order $2k$ has degree $2k$ in the two sets of entries together. The same closure argument now gives Eq.~(\ref{eq:cost}). The shared coefficient tuple matters because the kinematic limits and the subsequent tensor replacements must preserve a single size bound.

\textit{Which parts of an event can be reused?}---
For full-color MHV, fixing all directions leaves a linear-cost energy scan once the angular factor has been stored. Now vary $L$ outgoing directions on an open set, holding the remaining momenta fixed. Fix all but four of the active energies and determine these four by conservation. For fixed $L$, polynomially many samples suffice for exact interpolation (Sec.~\ref{sm:scans}). Conversely, even if the program and its constants are chosen after seeing the frozen data, Eq.~(\ref{eq:cost}) holds with $L$ in place of $n$ for each such program almost everywhere in the $2L$ query coordinates, subject to the rank and positivity conditions in Sec.~\ref{sm:scans}. Taking $L=\lfloor n^\eta\rfloor$ with fixed $0<\eta<1$ suffices for superpolynomial cost in $n$.

\textit{What if we ask for relative accuracy?}---
The ordered limits in the reduction need not be physical. For full $\mathrm{SU}(2)$, for example, the transfer operator $T(X)=\Tr(X)I-X^t$ has eigenvalues $2,1,-1$. Two pairs in independently continued angular lists give
\[
 (T^2+\sqrt5\,T)(T^2-\sqrt5\,T)=-4I .
\]
No single full-color open chain at fixed positive length approaches the identity up to normalization on the real slice (Sec.~\ref{sm:realbarrier}). This obstruction leaves room to estimate the final scalar weight.

\textit{Theorem 3 (precision)}---Fix $N$ and $0<\epsilon\le1$. On the angular configurations specified below, the full-color MHV weight $W$ admits a deterministic estimate $|\widehat W-W|\le\epsilon W$ in $\mathrm{poly}_N(n,1/\epsilon)$ arithmetic operations and tests.

Place the beams at $0,\infty$. Make the $n-1$ finite directions the leaves of a rooted binary tree. Process deeper nodes first. At node $v$ delete representative $i$ and keep $j_*$ from the other child, retaining zero to the end. For every other available finite target $j$ require
\begin{equation}
 \left|\frac{z_i-z_{j_*}}{z_i-z_j}\right|\le\delta^b,\qquad
 b=\mathrm{depth}(v)-\mathrm{depth}(\mathrm{LCA}(v,j)),
 \label{eq:promise}
\end{equation}
where LCA denotes the lowest common ancestor. With a supplied tree and schedule, $\delta=1/512$ suffices. Without them it suffices that some schedule works at $1/1024$. A farthest pair then lies in opposite branches. Assigning each direction to its nearer endpoint and recursing recovers the tree. Arbitrary new representatives respecting the beam satisfy the weaker bound.

In Eq.~(\ref{eq:insertion}) a different target costs a factor at most $\delta^b$. In the squared tree every undisturbed cut carries one invariant color pairing. Changes on disjoint parts therefore factor. We retain all combinations of disjoint connected changes, truncating only the cost of each connected part at $\lceil\log_2(n/\epsilon)\rceil$. A bound on the logarithmic derivative controls the relative error including interference \cite{HPR,MH}. Section~\ref{sm:bounds} constructs nonempty open sets at fixed beam momenta for every $n\ge6$. The exact reduction applies on these same sets whenever $n\ge b_N k^2$.

\textit{Conclusion and outlook}---
The two rank-two projectors in $\mathrm{SU}(3)$ give the same number of terms, the same MHV numerator and the same scattering-equation solution. Only one admits independent insertions. Color-dressed recursion \cite{DHM,Comix} and changes of color basis \cite{KeppelerSjodahl2012,Multiplet,ColorFFT} make exact sums accessible at finite multiplicity. Theorems 1 and 2 address their asymptotic cost.

Can we keep just the largest color contributions? For $\mathrm{SU}(3)$ take the six off-diagonal matrix units and a real orthonormal Cartan pair on each leg. At any event with $0<W_n<\infty$, retaining three quarters of $W_n$ by direct truncation requires at least $(\sqrt6)^n/2$ color assignments, or 3888 for ten gluons (Sec.~\ref{sm:support}). This argument does not bound sampling costs.

For a nonnegative rational matrix, Jerrum, Sinclair and Vigoda \cite{JerrumSinclairVigoda2004} gave a randomized polynomial-time relative approximation to its permanent. At real $X$, $X^{\circ2}$ in Eq.~(\ref{eq:inclusive-perm}) is nonnegative. Estimating that residue alone would leave the full event weight undetermined. Theorem~3 works directly with the interference terms on a narrow set of events. Its operation count gives no guarantee on floating-point precision or on the cost of phase-space integration. Can the angular condition be relaxed to cover well-separated jets?
\begin{acknowledgments}
\textit{Acknowledgments.}\enspace This work was supported by the National Natural Science Foundation of China (Grant No.~12605132), the Ningxia Natural Science Foundation (Grant No.~2026AAC030080) and the Research Start-up Fund for Young Faculty of Ningxia University.
\end{acknowledgments}

\noindent\textit{Data availability.} The ancillary files contain the finite checks and Lean queries (Sec.~\ref{sm:checks}). See Ref.~\cite{Software} for the Lean sources and audit reports.

\par\noindent\textit{AI use.} The author used DeepSeek, \mbox{OpenAI Codex} and GPT~Astra for proofs and Lean verification, and Codex for literature searches, writing and testing.

\bibliography{refs}
\clearpage
\section*{End Matter}
\textit{Two determinants for prescribed MHV colors}---A charged leg $E_{ab}$ carries a fundamental color index from $a$ to $b$. A nonzero trace follows a closed tour through all the charged legs. Strip off common spinor factors and remove diagonal legs by the rule following Eq.~(\ref{eq:product}). Set $M_{ef}=1/(z_f-z_e)$ if the head of edge $e$ is the tail of edge $f$, and zero otherwise. Equal in- and out-degrees at each color allow row and column permutations that put $M$ into square Cauchy blocks. On a generic chart Cauchy inversion gives $(M^{-1})^t=\operatorname{diag}(u)M\operatorname{diag}(v)$. Choose a root edge. Let $D$ be the identity with a zero at the root and $M^{\circ2}$ the entrywise square. The tour sum is
\begin{equation}
 \det M\;\det\!\left[\operatorname{diag}(u_e v_e)M^{\circ2}-D\right].
 \tag{E1}\label{eq:two-det}
\end{equation}
In the principal-minor expansion, inclusion--exclusion removes cycle covers with a cycle disjoint from the root \cite{Cycle}. Borchardt's identity converts permanents of the Cauchy blocks into determinant ratios \cite{Borchardt}. Restoring the diagonal insertion factors and spinor prefactor gives the prescribed component. Unbalanced assignments and trees with only Cartan colors vanish. Section~\ref{sm:mhv} gives the derivation \cite{Supplement}.

\par\medskip
\textit{A nonzero color contraction}---Give legs $1,2$ colors $E,F$, the remaining hard and surplus legs $H$, and each selected twin pair $H,E$. The left vertex already carries $E$. Another $E$ raises its charge under $H$ to at least 4, beyond what the exchanged adjoint can balance. Thus only $H$ goes left. Every unmarked subtree can supply any of $E,F,H$ up to scale by $[H,E]=2E$, $[H,F]=-2F$ and $[E,F]=H$. Follow the marked $E$ up each right row. Choose $H$ for each sibling except the last, where $F$ produces $H$ at the root. This works already for $k=2$. Both vertices reduce to nonzero products of the form~(\ref{eq:product}). In a Hermitian basis every cubic color tree has the same phase for real slopes. Removing it leaves a positive sum of real squares.

\par\medskip
\textit{Taking a residue through a circuit}---At a regular center $p$ of the free spinor coordinates, keep the coefficients of $F(p+\sum_{i=1}^k v_i z^i)$ through order $k$ as polynomials in the $v_i$. A reciprocal uses only the inverse of a scalar constant term and truncated convolutions. For a unary analytic gate the first $k+1$ Taylor coefficients at its input center are scalars. Group the polynomial in blocks of length $\lceil\sqrt{k+1}\rceil$ and use Horner's rule in the corresponding power. This takes $O(k^2)$ scalar operations plus $O(\sqrt k)$ fast convolutions, still $O(k^2)$ in total.

Once the bound holds at all regular centers, substitute rationally in the input series. This avoids evaluating gates where a divisor might vanish. Write the normalized result as $A(t,v)/B(t,v)$ with finite limit at $t=0$. Cancel common powers of $t$. At a generic center $a$, $B(0,a)\ne0$, so the Taylor coefficients specialize regularly. Closedness preserves the bound. The maps cost $O(n)$ rational operations in total, with two spectator spinors enforcing momentum conservation (Sec.~\ref{sm:circuits}).
\onecolumngrid\clearpage
\setcounter{secnumdepth}{2}
\fontsize{10}{11.82}\selectfont
\setlength{\parindent}{1.2em}
\newcommand{\smcite}[1]{\cite{#1}}
\renewcommand{\theHtable}{supp.\arabic{table}}
\setcounter{section}{0}
\setcounter{equation}{0}
\setcounter{table}{0}
\renewcommand{\thesection}{S\arabic{section}}
\renewcommand{\theequation}{S\arabic{equation}}
\renewcommand{\thetable}{S\arabic{table}}
\renewcommand{\theHequation}{supp.\arabic{equation}}
\renewcommand{\theHsection}{supp.\arabic{section}}
\phantomsection\label{proofstart}\begin{center}
{\large\bfseries Supplemental Material}\\[4pt]
{\large Color Sums, Helicity, and the Complexity of Gluon and Graviton Tree Amplitudes}\\[4pt]
Yaobo Zhang
\end{center}
\noindent\textbf{Proof guide.} For Theorem~1, Sec.~\ref{sm:physical} treats the full color sum and explicit projections, and Sec.~\ref{sm:allspaces} proves the general commutation criterion. Theorem~2 uses the MHV formulas in Sec.~\ref{sm:kinematics}, the helicity reductions in Sec.~\ref{sm:circuits} and the fixed-word color sum in Sec.~\ref{sm:physical}. Section~\ref{sm:precision} treats angular scans and proves Theorem~3. Numbered Lean links open individual proof steps. Section~\ref{sm:checks} explains how to query them and reproduce the finite checks.

\section{Kinematics and MHV amplitudes}\label{sm:kinematics}

\subsection{On-shell spinors and the physical real form}\label{sm:space}

We work over $\mathbb C$, use all-outgoing momenta, and remove the momentum-conservation delta function, coupling, and common tree phase. Write $p_i=\lambda_i\tilde\lambda_i^t$ with two-component columns. We use $\langle ij\rangle=\det(\lambda_i,\lambda_j)$, $[ij]=\det(\tilde\lambda_i,\tilde\lambda_j)$, $P_I=\sum_{i\in I}p_i$, and $s_I=\det P_I$. Thus $s_{ij}=\langle ij\rangle[ij]$ and $s_I=s_{I^c}$. A cut identifies the two complementary sets. Both sides of a nontrivial cut have at least two external particles.

Let $\Lambda$ be the $2\times n$ matrix of angle columns and let $B$ be the $n\times2$ matrix of square rows. Work throughout on the rank-two angle locus
\begin{equation}
 X_n=\{(\Lambda,B):\Lambda B=0,\quad \operatorname{rank}\Lambda=2\}.
 \label{sm:onshell}
\end{equation}
Choose two columns $i,j$ with $\langle ij\rangle\ne0$. Keeping all angles and the other squares free, solve the four conservation equations for the two missing squares. Projecting a conserved event to these data and lifting it back recovers the event (\leanref{Amplitude.PivotChart.lift_project}). Thus $X_n$ is a vector bundle over the rank-two angle locus. These smooth irreducible charts of dimension $4n-4$ overlap on dense open sets.

For fixed energy signs $\epsilon_i=\pm1$ the real locus has $\tilde\lambda_i=\epsilon_i\overline{\lambda_i}$. At nonzero momentum the differential of $\lambda\mapsto\epsilon\lambda\lambda^*$ has the phase direction as kernel and the null-cone tangent hyperplane as image. Two noncollinear momenta supply distinct hyperplanes, so conservation has full real rank. The physical locus has real dimension $4n-4$. Where both spinor matrices have rank two it is the fixed set of the antiholomorphic involution exchanging the spinors by signed conjugation. Its tangent space complexifies to that of $X_n$. Complexifying local real analytic parameters thus gives holomorphic coordinates. In these coordinates an identity on an open real box extends to the complex polydisc (\leanref{Amplitude.ChartDensity.identity}). Clearing denominators and using irreducibility extends rational identities to $X_n$.

\subsection{The gluon tree at fixed color}\label{sm:mhv}

Work at generic momenta in two-derivative pure Yang--Mills theory \cite{DixonReview,SingleGluon,ART}. For $n\ge4$, power counting leaves at most $n-2$ momentum factors per tree term in Feynman gauge, forcing a contraction of two external polarizations. For all-plus or single-minus helicities these contractions vanish with a common positive-helicity reference angle, chosen on the negative leg when present.

At MHV and $n\ge5$ a cut has three negative helicities counting the internal line. Only an adjacent three-point $(++-)$ factor can leave a nonzero tree on the other side. Locality, factorization and gauge independence therefore leave only simple adjacent angle poles. Thus $Q=A(1,\ldots,n)\prod_i\langle i,i+1\rangle$ with cyclic indices is regular in codimension one on Eq.~\eqref{sm:onshell}. The rank-deficient square locus has fiber codimension $n-3\ge2$. Smoothness gives regularity everywhere. Dimension four and the little-group weights give degree zero under common square-spinor scaling. Regularity at the fiber origin makes $Q$ independent of the squares. It extends polynomially across the deficient angle locus of codimension $n-1$. Lorentz invariance and the weights give $Q\propto\langle uv\rangle^4$ for negative labels $u,v$. An adjacent positive pair exists for $n\ge5$, so its residue fixes the constant from four points \cite{PT,MPX}.

The scattering equations \cite{CHYfull} have a single contributing MHV solution up to projective equivalence \cite{DTWmhv,DTWsector}. Indeed, $\sigma_i=\langle i\xi\rangle/\langle i\eta\rangle$ solves them by Schouten and momentum conservation. At any solution with distinct finite punctures set
\[
 D(x)=\prod_i(x-\sigma_i),\qquad
 M(x)=D(x)\sum_i\frac{\lambda_i\tilde\lambda_i^t}{x-\sigma_i}.
\]
Conservation gives $\deg M\le n-2$. The determinant of $M/D$ vanishes at infinity, has no double poles by masslessness and has zero residues by the scattering equations. Hence $M=L R^t$ for polynomial columns obtained by taking a primitive nonzero column direction of $M$. Their degrees obey $d_L+d_R\le n-2$. Write $\lambda_i=t_iL(\sigma_i)$ and $\tilde\lambda_i=s_iR(\sigma_i)$, so $t_i s_i=1/D'(\sigma_i)$.

Delete two momentum rows and columns for the reduced Pfaffian. Use $\lambda_u$ as the positive-helicity reference and a common square reference for both negatives. Only $v$ can pair with a positive polarization. Exactly one such pair is needed to match the other $n-2$ polarizations with momentum rows. Grouping by this pair leaves determinants with $n-3$ positive rows of the block
\[
 C_{ij}=\frac{s_i}{\langle ui\rangle}
 \frac{[R(\sigma_i)R(\sigma_j)]}{\sigma_i-\sigma_j}s_j\langle uj\rangle .
\]
The middle kernel has degree at most $d_R-1$ in each variable. Its diagonal extension gives zero row sums by $s_j\langle uj\rangle=\langle u L(\sigma_j)\rangle/D'(\sigma_j)$ and interpolation for degree at most $n-2$. The positive rows have rank at most $d_R$. Nonvanishing requires $d_R\ge n-3$ and generic angles require $d_L\ge1$, forcing $d_L=1$. Thus $x\mapsto[L(x)]$ is a M\"obius map, as claimed.

\paragraph{The color tensor.} For negative legs $r,s$, insert the Parke--Taylor partial amplitudes \cite{PT} into the single-trace color decomposition \cite{MPX}. The equivalent structure-constant decomposition is given in Ref.~\cite{DDM}. In the trace basis this gives
\begin{equation}
 \mathcal A_{r,s}(T)=\langle rs\rangle^4
 \sum_{\substack{(i_1,\ldots,i_n)\text{ a permutation}\\i_1=1}}
 \frac{\mathrm{Tr}(T_{i_1}\cdots T_{i_n})}
 {\langle i_1 i_2\rangle\cdots\langle i_n i_1\rangle}.
 \label{sm:trace}
\end{equation}
A cyclic word occurs once. Set $\lambda_i=\alpha_i(1,z_i)^t$ on a dense chart and divide out $\langle rs\rangle^4\prod_i\alpha_i^{-2}$. The remaining denominators are products of successive differences $z_j-z_i$.

\paragraph{Removing diagonal legs.}
Inserting a diagonal color $D_d$ of entries $h_{d,c}$ in a gap $i,j$ with intermediate fundamental color $c$ multiplies its weight by
\begin{equation}
 h_{d,c}\frac{z_j-z_i}{(z_d-z_i)(z_j-z_d)}
 =h_{d,c}\left(\frac1{z_d-z_i}-\frac1{z_d-z_j}\right).
 \label{sm:insert}
\end{equation}
Represent a charged leg $E_{ab}$ as an edge $e$ from $a$ to $b$. At each previously inserted diagonal leg, the entering and leaving colors agree, so the two terms obtained by summing gaps cancel there. At a charged leg $e$ their difference is
$(h_{d,\mathrm{head}(e)}-h_{d,\mathrm{tail}(e)})/(z_d-z_e)$. Thus successive diagonal insertions multiply independently by the sum of these differences over charged legs. Removing the diagonals in the reverse of their insertion order recovers each cyclic word exactly once when a charged leg anchors the word. If all colors are diagonal, inserting one leg in all gaps gives zero for $n\ge3$.

Put $E=E_{12}$, $F=E_{21}$, $H=E_{11}-E_{22}$. The two-edge word $E,F$ has weight $-(z_2-z_1)^{-2}$. Each new $H$ multiplies it by $2/(z_d-z_2)-2/(z_d-z_1)$. The same sum over insertion positions gives one eikonal factor per photon in the QED MHV amplitude with a massless fermion pair \cite{OzerenStirling2005}. With distinct slopes and nonzero scales, the insertion sum gives the spinor product (\leanref{Amplitude.MHV.two_root_spinor_product})
\begin{equation}
 \mathcal A_{r,s}(E,F,H,\ldots,H)
 =-\frac{\langle rs\rangle^4}{\langle12\rangle^2}
 \prod_{d=3}^n\frac{2\langle12\rangle}{\langle1d\rangle\langle2d\rangle}.
 \label{sm:two-root}
\end{equation}
All matrices lie in the same two-dimensional block of $\mathfrak{sl}_N$. Conjugating by a diagonal matrix implies that the $EE$ and $FF$ components vanish by their nonzero root charges, at any helicity. Conjugation interchanging the first two basis vectors sends $H$ to $-H$ and gives $\mathcal A(F,E)=(-1)^{n-2}\mathcal A(E,F)$. For $\sigma_x=E+F$, $\sigma_y=-i(E-F)$, multilinearity gives $\mathcal A(\sigma_x,\sigma_x)=2\mathcal A(E,F)$ at even $n$ and $\mathcal A(\sigma_x,\sigma_y)=2i\mathcal A(E,F)$ at odd $n$. Unit normalization of a generator only rescales each affected leg.

\paragraph{Two determinants for a general Cartan--Weyl assignment.}
Let $J$ be the set of charged legs and $m=|J|$. The trace of a word in matrix units equals one precisely when its edges form a closed walk and otherwise vanishes. Define the $m\times m$ matrix
\[
 M_{ef}=\begin{cases}(z_f-z_e)^{-1},&\mathrm{head}(e)=\mathrm{tail}(f),\\0,&\text{otherwise.}\end{cases}
\]
The charged sum is $\mathrm{HC}(M)$, the sum of edge products over single cycles through all $m$ labels. For each fundamental color $c$, let $I_c$ be the edges ending at $c$ and $J_c$ the edges starting there. If $|I_c|\ne|J_c|$ for some $c$ the answer vanishes. Otherwise independent row and column permutations decompose $M$ into square Cauchy blocks. Their row and column nodes are disjoint because charged edges have unequal endpoints. We work with distinct generic nodes, so each block is invertible. In each nonempty block define
\begin{align*}
 P_c(t)&=\prod_{e\in I_c}(t-z_e),&
 Q_c(t)&=\prod_{f\in J_c}(t-z_f),\\
 u_e&=-Q_c(z_e)/P'_c(z_e),&
 v_f&=P_c(z_f)/Q'_c(z_f).
\end{align*}
Partial fractions of $P_c/Q_c$ give a diagonal matrix $M\operatorname{diag}(v)M^t$. Evaluate the divided difference at two roots of $P_c$ for the off-diagonal zeros and take the derivative at one root for the diagonal entry $1/u_e$. Blockwise inversion therefore gives $(M^{-1})^t=\operatorname{diag}(u)M\operatorname{diag}(v)$ (\leanref{Amplitude.MHV.cauchy_inverse}).

Write $M[L]$ for the principal submatrix on $L\subseteq J$ and $K=M^{\circ2}$ for the entrywise square. Jacobi's complementary-minor identity gives
\[
 \det M[J\setminus L]=\det M\det (M^{-1})[L]
 =\det M\left(\prod_{e\in L}u_ev_e\right)\det M[L].
\]
To remove the permanent of $M[L]$, use Borchardt's identity \cite{Borchardt} on each balanced Cauchy block. Row and column permutations give the same determinant sign on both sides. Unbalanced classes admit no permutation of nonzero entries. Hence $\det M[L]\,\Perm M[L]=\det K[L]$ for every $L$ (\leanref{Amplitude.MHV.borchardt_color_minor}).

Choose a root $r_0\in J$. In the sum
\begin{equation}
 \sum_{L\ni r_0}(-1)^{m-|L|}\det M[J\setminus L]\,\Perm M[L]
 \label{sm:rooted-cycle}
\end{equation}
each cycle outside the root cycle can be put in either factor. Moving a cycle of length $h$ to the complementary determinant multiplies the sign by $(-1)^{h-1}(-1)^h=-1$. Only single cycles survive, giving $\mathrm{HC}(M)$ \cite{Cycle} (\leanref{Amplitude.MHV.hamiltonian_minor_sum}). Set $D_{r_0r_0}=0$, $D_{ee}=1$ elsewhere and $D_{ef}=0$ for $e\ne f$. Combining the two minor identities in Eq.~\eqref{sm:rooted-cycle} gives the determinant expansion (\leanref{Amplitude.MHV.hamiltonian_color_two_determinants})
\begin{equation}
 \mathrm{HC}(M)=\det M\;\det\bigl(\operatorname{diag}(u_ev_e)K-D\bigr).
 \label{sm:two-determinants}
\end{equation}
Multiplying by the diagonal insertion factors and the common scale restores Eq.~\eqref{sm:trace}. Empty charged assignments and unbalanced assignments were treated separately. Disconnected balanced edge lists give zero by Eq.~\eqref{sm:rooted-cycle}. The two determinants and all node products cost polynomially many rational arithmetic operations. This constructs a circuit for each prescribed component.

\subsection{The graviton tree as a univariate resultant}\label{sm:resultant}

We derive the MHV gravity bound in Table~\ref{tab:result} directly from the external spinors. The key is to evaluate the resultant of Ref.~\cite{CachazoResultants2013} in the coordinates of Appendix C.2.3 of Ref.~\cite{MaiZhangMHV}. We construct both polynomials directly, without forming the Hodges matrix or listing the pairwise brackets. The proof of this algorithm is given here in full.

For negative labels $p,q$, the Hodges formula \cite{Hodges} reads
\begin{equation}
 \mathcal M_n=\pm\langle pq\rangle^8
 \frac{\det\Phi^{abc}_{abc}}
 {(\langle ab\rangle\langle bc\rangle\langle ca\rangle)^2},
 \quad
 \Phi_{ij}=\frac{[ij]}{\langle ij\rangle}\quad (i\ne j).
 \label{sm:hodges}
\end{equation}
Deleting rows and columns $a,b,c$ selects the minor whose graph expansion sums forests rooted at those labels \cite{FengHe2012}. For reference angles $v,w$ the remaining diagonals are
$\Phi_{ii}=-\sum_{j\ne i}\Phi_{ij}\langle jv\rangle\langle jw\rangle/(\langle iv\rangle\langle iw\rangle)$.

\paragraph{From spinors to two polynomials.}
For $n\ge4$ set $d=n-3$ and write $\lambda_i=\alpha_i(1,z_i)^t$ with $\alpha_i\ne0$ and distinct $z_i$. Put $Y_i=\alpha_i\tilde\lambda_i$ and define
\begin{equation}
 h(u)=\prod_i(u-z_i),\qquad
 T(u)=\binom{F(u)}{G(u)}=\sum_i Y_i\,\frac{h(u)}{u-z_i}.
 \label{sm:resultant-input}
\end{equation}
Momentum conservation gives $\sum_iY_i=\sum_i z_iY_i=0$. The two highest coefficients of $T$ therefore vanish, leaving degrees at most $d$. Moreover $T(z_i)=h'(z_i)Y_i$.

\paragraph{The reduced determinant.}
Write $\det{}'\Phi$ for the minor divided by the squared bracket product in Eq.~\eqref{sm:hodges}. Use the degree-$(d,d)$ Sylvester resultant with descending coefficients of $F$ first. Then
\begin{equation}
 \det{}'\Phi=-\frac{\operatorname{Res}_{d,d}(F,G)}
                    {\prod_i\bigl(\alpha_i^4 h'(z_i)\bigr)} .
 \label{sm:resultant-formula}
\end{equation}
In the convention of Ref.~\cite{CachazoDay2026}, Eq.~(1.4), the amplitude for negative legs $p,q$ is $(-1)^{n+1}\langle pq\rangle^8\det{}'\Phi$.

To verify Eq.~\eqref{sm:resultant-formula}, let $e(u)=(1,u,\ldots,u^{d-1})^t$ and define the B\'ezout matrix $B$ by
\[
 e(u)^t B e(v)=K(u,v)=\frac{F(u)G(v)-G(u)F(v)}{v-u}.
\]
For $i\ne j$ we have $\Phi_{ij}=K(z_i,z_j)/(b_i b_j)$ with $b_i=\alpha_i^2 h'(z_i)$. This holds on the diagonal as well. Indeed, interpolation gives $\sum_j K(z_i,z_j)/h'(z_j)=0$ since $\deg_v K\le d-1$. This is the diagonal prescription with both reference spinors equal to $(0,1)^t$.

For the $d$ retained labels let $V$ have rows $e(z_i)^t$ and $D=\operatorname{diag}(b_i)$. The minor is $D^{-1}VBV^tD^{-1}$. Taking determinants gives the first identity below by the Vandermonde formula. The second expresses $\det B$ as a resultant.
\[
 \det{}'\Phi=\frac{\det B}{\prod_i\alpha_i^4\prod_{i<j}(z_j-z_i)^2},
 \qquad \det B=(-1)^{d(d+1)/2}\operatorname{Res}_{d,d}(F,G).
\]
For the second, evaluate $K$ on the distinct roots $r_i$ of a degree-$d$ polynomial $F$. The resulting matrix is diagonal with entries $-F'(r_i)G(r_i)$. Dividing its determinant by the squared Vandermonde gives the stated sign, and polynomial continuation covers all coefficients. Now use $\prod_i h'(z_i)=(-1)^{n(n-1)/2}\prod_{i<j}(z_j-z_i)^2$.

\paragraph{Fast evaluation.}
A balanced product tree starts with $(u-z_i,Y_i)$ at leaf $i$ and combines two children by
\[
 (h_L,T_L),(h_R,T_R)\longmapsto (h_Lh_R,\ T_Lh_R+h_LT_R).
\]
The root gives Eq.~\eqref{sm:resultant-input}. Pass $h'$ down the tree, taking the remainder modulo each child's polynomial. The leaves give all $h'(z_i)$. For polynomial multiplication cost $\mathsf M(n)$ each pass uses $O(\mathsf M(n)\log n)$ field operations \cite{SalvyVillardPrebet2026}.

Keep the prescribed degree $d$. The resultant vanishes if either polynomial is zero or both degrees fall below $d$. In the latter case the homogenizations share a root at infinity. Otherwise put a degree-$d$ polynomial first, multiplying by $(-1)^d$ on interchange. With $a=[u^d]F$ put $R=G-([u^d]G/a)F$. If $R=0$ return zero. For $j=\deg R<d$, evaluation at the roots of $F$ gives $\operatorname{Res}_{d,d}(F,G)=a^{d-j}\operatorname{Res}(F,R)$.

For successive Euclidean remainders $P,Q$ of degrees $m>\ell>0$, let $U=P\bmod Q$. When $U\ne0$,
\[
 \operatorname{Res}(P,Q)=(-1)^{m\ell}\operatorname{lc}(Q)^{m-\deg U}\operatorname{Res}(Q,U).
\]
For $\ell>0$ a zero remainder gives zero. A constant divisor $c$ gives $c^m$. The half-gcd algorithm computes the quotient sequence in $O(\mathsf M(n)\log n)$ operations. Each quotient gives the degree difference and the ratio of leading coefficients. The exponents $m-\deg U$ sum to at most $2d$, so the remaining products take linear work \cite{SalvyVillardPrebet2026,Villard2018}. Over $\mathbb C$ the fast Fourier transform gives $\mathsf M(n)=O(n\log n)$, hence $O(n\log^2 n)$ operations in total. Parity exchanges angle and square spinors.

\paragraph{Domains.}
Fixing the branches taken over the function field of the conserving chart gives a rational circuit on a dense open set. With exact zero tests the same bound holds whenever all $\langle ij\rangle$ with $i\ne j$ are nonzero. To obtain a finite chart, shear $(x_i,y_i)^t$ to $(x_i+\tau y_i,y_i)^t$. Since $\prod_i(x_i+\tau y_i)$ is a nonzero polynomial of degree at most $n$, some $\tau\in\{0,\ldots,n\}$ works. A product tree and multipoint evaluation find such a value within the same bound.

\section{Helicity and the reduction to the permanent}\label{sm:circuits}

\subsection{The half-collinear slice and the gravitational residue}\label{sm:slice}

We tune one parameter $e$ so that the channels at its pole encode subsets of prescribed weight. Assign positive integer weights $w_i$ to the positive legs $U=\{4,\ldots,n-1\}$ and fix an integer target $T>0$. Any surplus legs have weight $10(T+1)$. Set $W=\sum_{i\in U}w_i$, $M_x=\sum_{i\in U}w_ix_i$ and $T'=T+e$. With negative helicities on $1,2,3$, take $\lambda_a=(1,x_a)^t$ and $\tilde\lambda_a=(q_a,t_a)^t$ as follows, with generic distinct $x_i\in(5,5.01)$ for $i\in U$.
\begin{center}
\begin{tabular}{crrc}\toprule
$a$&$x_a$&$q_a$&$t_a$\\\midrule
$1$&$-1$&$-1/2$&$T'/2$\\
$3$&$1$&$1/2$&$T'/2$\\
$2$&$-7$&$1/14$&$[7(W-T')-M_x]/14$\\
$n$&$7$&$-1/14$&$[7(W-T')+M_x]/14$\\
$i\in U$&$x_i$&0&$-w_i$\\\bottomrule
\end{tabular}
\end{center}
The four hard momenta sum to a matrix with columns $0$ and $(W,M_x)^t$, canceling the weighted legs. Those legs have parallel square spinors but retain independent angles in the residues.

For $S\subseteq U$ write $V_S=\sum_{i\in S}w_i$, $D_S=\sum_{i\in S}w_i(x_i-5)$, $D=D_U$. Adding $S$ changes only a second column, by $(-V_S,-5V_S-D_S)^t$. Direct two-by-two determinants give
\begin{align}
 s_{13S}&= V_S-T',\nonumber\\
 s_{12S}&=(3W-9T'+15V_S)/7-3(D/2-D_S)/7,\nonumber\\
 s_{23S}&=(-4W+16T'-20V_S)/7+4(D/2-D_S)/7.\label{sm:chan}
\end{align}
At $e=0$ the coefficients of $x_i$ in $s_{12S},s_{23S}$ are $\pm3w_i/14,\pm2w_i/7$, so generic slopes exclude these finitely many competing cuts. For one hard leg $a$ and nonempty $S$, the determinant $-q_a\sum_{i\in S}w_i(x_i-x_a)$ has summands of one strict sign. These exclusions hold even without surplus legs (\leanref{Amplitude.SpectatorFree.spectator_free_isolation}). Up to complementation, only the identically singular pure-$U$ cuts and the cuts $13S$ with $V_S=T$ remain. For the latter $P_{13S}$ has first column $(0,1)^t$ and $\partial_e s_{13S}=-1$. The matching cuts below have at least three external legs on each side.

\paragraph{Restriction on the square-collinear locus.}
Tree locality and factorization give only simple generic poles, with residue in $s_I$ equal to the product of the lower trees summed over internal helicity and, for gluons, color. A split occurs at most once per cubic diagram and we choose regular external reference spinors. On a pure-$U$ side with at least four legs including the internal one, either helicity gives an all-plus or single-minus tree. Both vanish as rational functions. The distributional terms of Refs.~\cite{SingleGluon,SingleGravity} require parallel angles, excluded here. For a positive pair the $(++-)$ vertex requires parallel angles as well \cite{DixonReview}. In gravity the corresponding splitting factor is proportional to $[ij]/\langle ij\rangle$ up to regular little-group factors. Thus all pure-$U$ residues vanish on this branch.

To justify cancellation at the intersection, invert the external angle brackets. The chart ring is a localization of a polynomial ring and has unique factorization. For each cut, solving for two pivot square spinors on either side makes $Q=\Lambda_I B_I=-\Lambda_{I^c}B_{I^c}$ a free matrix, so $s_I=\det Q$ is irreducible. Varying the weights at fixed target keeps the pure-$U$ determinants zero while the matching determinants become distinct linear forms $V_S-T-e$. Two pure-$U$ factors are nonassociate since with hard pivots one depends on a free square spinor absent from the other. We can therefore cancel the zero-residue factors before restricting to the slice.

\paragraph{The Hodges minor.}
At $e=V_S-T$ the internal momentum $P=P_{13S}$ has first column $u=(0,1)^t$. Thus $\lambda_P=\lambda_{-P}=u$, $\tilde\lambda_P=(1,\alpha)^t$, $\tilde\lambda_{-P}=-(1,\alpha)^t$ for an irrelevant $\alpha$. With two negative legs $1,3$ on the left and negative leg $2$ on the right, the only nonzero internal assignment puts $P^-$ on the right. Both factors are MHV. In Eq.~\eqref{sm:hodges} we take references $1,3$ and delete $1,3,-P$ on the left, and take $2,n$ and delete $2,n,P$ on the right. Off-diagonal entries in the retained blocks vanish since $[ij]=0$ for $i,j\in U$. The references remove both hard-leg terms in a diagonal sum. The internal square brackets are $[i,-P]=-w_i$, $[i,P]=w_i$ and $\langle i u\rangle=1$. Each diagonal consequently is
\[
 L_{{\rm GR},i}=\frac{w_i}{x_i^2-1}\quad(i\in S),\qquad
 R_{{\rm GR},i}=\frac{w_i}{49-x_i^2}\quad(i\notin S).
\]
Each retained minor is the product of its diagonal entries (\leanref{Amplitude.NMHV.slice_hodges_minor}). Deleted bracket products of magnitudes $2,14$ and helicity numerators $2^8,1$ give $2^8/(2^2 14^2)=16/49$. The overall sign $\sigma_n$ is common to all matches since the valencies sum to $n+2$ and $\partial_e s_{13S}=-1$.

\paragraph{Adding the residues at a common pole.}
Extend each factorized matching numerator to a regular function $r_I$ near the point. Use the first column of $P_I$ as internal angle and $(1,(P_I)_{22}/(P_I)_{21})^t$ as internal square, negated on the other side. They reproduce $P_I$ on the divisor. On the slice $(P_I)_{21}=1$ and all MHV angle denominators remain nonzero. For either amplitude $\mathcal T$ the difference
\[
                 \mathcal T-\sum_{I\ \mathrm{matching}}\frac{r_I}{s_I}
\]
is regular. Indeed, factorization cancels each simple pole separately, so their product divides the cleared numerator. When all matching denominators specialize to $-e$, only a simple pole can remain, with coefficient $-\sum_I r_I|_{e=0}$ (\leanref{Amplitude.LocalPoles.Residues.restrict_common_pole}). In gravity this gives
\begin{equation}
 \left.\frac{e\mathcal M_n}{K_{\rm GR}}\right|_{e=0}
   =\sum_{S:V_S=T}\prod_{i\in S}y_{\rm GR}(x_i),\quad
 K_{\rm GR}=\sigma_n\frac{16}{49}\prod_{i\in U}R_{{\rm GR},i},\quad
 y_{\rm GR}(x)=\frac{49-x^2}{x^2-1}.
 \label{sm:gravity-res}
\end{equation}
Clearing denominators extends Eq.~\eqref{sm:gravity-res} to the rational function field of the slopes.

\subsection{Fixed beams and Taylor coefficients}
\label{sm:limits}
We count field operations with reuse and arbitrary scalar constants fixed across events \cite{BCS97}. A complex rational circuit computes the observable $F$ on $X_n$, with every divisor nonzero in its function field. Alternatively a real algorithm must be exact on a nonempty relative open patch of regular physical data. Allow real constants, field operations, sign and equality tests \cite{BSS89}, square roots, and unary functions real analytic on their open domains. Each operation costs one step. Complex amplitudes have two real outputs. Both models may depend on $n$ and the prescribed helicities.

\paragraph{Fixed incoming beams.}
Take $1,2$ as incoming labels independently of subsequent relabeling. Write $L,R$ for their invertible angle and square matrices and $L_0,R_0$ for a fixed physical pair. Acting on all spinors by $A=L_0 L^{-1}$ and $B=R_0 R^{-1}$ preserves conservation and signs since $R=-\overline L$ and $B=\overline A$. This continuous normalization fixes the chosen fiber pointwise and pulls any nonempty relatively open patch there back to a nonempty physical open set. Lorentz invariance, momentum degree $D$ and total helicity $H$ give
\[
 F(A\lambda,B\tilde\lambda)=(\det A)^{(D-H)/2}(\det B)^{(D+H)/2}F(\lambda,\tilde\lambda).
\]
After extracting determinant-one matrices the scalars act by a common momentum dilation and little-group rescaling. For amplitudes $D=4-n$ in Yang--Mills and $D=2$ in gravity, with $H$ the sum of signed helicities $\pm1$ or $\pm2$. For weights double $D$ and set $H=0$. Both exponents are integers. Given this covariance, dividing the fixed-beam evaluator's result by the determinant factors recovers $F$ locally (\leanref{Amplitude.FixedBeams.lift_fixed_evaluator}). Normalization and recovery cost $O(n)$.

Momentum inputs lift by $p_i=\lambda_i\tilde\lambda_i^t$. For amplitudes we use supplied spinor phases. If the algorithm instead fixes one component $\lambda_{ir}$ positive real per leg on a nonzero patch, multiply its result by $\prod_i(\epsilon_i\tilde\lambda_{ir}/\lambda_{ir})^{h_i}$ to restore raw phases. These conversions take $O(n)$ operations.

\paragraph{Cost on individual events.}
Fix a deterministic evaluator exact on the patch. In the original coordinates, possibly with fixed beams, cover the open set where a given finite prefix is stable by countably many connected analytic balls. The next test is analytic there, so it vanishes identically or has a null zero set \cite{Mityagin}. Include radicand signs among the tests, replacing a locally zero root by zero and otherwise retaining the positive region. Other gates have open domains. Countably many finite prefixes discard only a null set. Thus almost every event has a neighborhood with one analytic path of constant cost. Lift it as above if needed. We take $S_n$ to be this path length or the complex circuit size. A uniform lower bound on open patches of constant cost therefore holds almost everywhere and in the worst case. It also bounds the mean from below for any absolutely continuous law giving the input domain full mass (\leanref{Amplitude.AnalyticPaths.expected_cost}).

\paragraph{A shared Taylor computation.}
On a rational chart use free coordinates $v$. Recovering the omitted squares takes $O(n)$ gates. At a regular center $p$ form the tuple
\begin{equation}
 J_k(F;p)=\big([z^j]F(p+v(z))\big)_{j=0}^k,\qquad
 v(z)=\sum_{i=1}^k v_i z^i .
 \label{sm:jet}
\end{equation}
These are polynomials of degree at most $k$ in the independent vectors $v_i$, with coefficients regular in $p$. At each center in the lifted physical patch the path's complex Taylor expansion agrees with that of $F$ by Sec.~\ref{sm:space}. Replace the real and imaginary parts of each spinor by $(\lambda_i+\epsilon_i\tilde\lambda_i)/2$ and $(\lambda_i-\epsilon_i\tilde\lambda_i)/(2i)$.
Propagate coefficients modulo $z^{k+1}$ as in division elimination \cite{Strassen,DuttaJindalPandeySinhababu2021}. Products and reciprocals cost $O(k^2)$ by convolution, using $w_0=1/x_0$ and $w_j=-w_0\sum_{\ell=1}^j x_\ell w_{j-\ell}$ for $w=1/x$. For a unary gate at $x_0+\Delta$, $\Delta(0)=0$, split its Taylor polynomial $\sum_{j=0}^k b_j\Delta^j$ with scalar coefficients into blocks of length $m=\lceil\sqrt{k+1}\rceil$. Share the powers through $\Delta^m$ and use Horner's rule in $\Delta^m$. The scalar combinations cost $O(k^2)$. Fourier convolution over $\mathbb C$ gives $O(k\log(k+1))$ per product, keeping the $O(m)$ products within the quadratic bound (\leanref{Amplitude.UnaryGate.quadratic_work}).

Assign weight $i$ to the coordinates of $v_i$. Output $j$ has weight $j$, so the tuple lies in a finite coefficient space without restricting intermediate degrees. Take the Zariski closure of such tuples computed by one shared division-free complex circuit of size at most $s$. Pull this closed set back by the regular map $p\mapsto J_k(F;p)$. Density of the real patch (Sec.~\ref{sm:space}) extends the bound
\[
                     s=O((S_n+n)(k+1)^2)
\]
to all regular complex centers. For rational circuits start on the open set where every gate is legal. Only coefficients of $F$ enter this continuation, so the analytic gates need no evaluation at complex momenta.

\paragraph{Rational maps and limits.}
Suppose $G=h(F\circ T)$, where generic inputs map to regular points of $F$ and $h,T$ together take $q$ rational operations. At a generic center $a$ set $p=T(a)$. In Eq.~\eqref{sm:jet} substitute the positive-order coefficients of $T(a+v(z))-p$, then multiply the output series by $h(a+v(z))$ through order $k$. This costs $O((q+1)(k+1)^2)$ extra gates. Substitution and multiplication preserve weights and are polynomial maps on finite coefficient spaces. They therefore preserve membership in the corresponding enlarged closure. The bound extends to every regular center of $G$. Two summands can likewise be computed at the sum of their costs plus $O(k+1)$.

For a finite rational limit $G_t\to G_0$, cancel powers of $t$ to write $G_t=A(t,v)/B(t,v)$ with $B(0,v)\not\equiv0$. At generic $a$ with $B(0,a)\ne0$ the truncated reciprocal is regular in $t$. Thus $J_k(G_t;a)$ specializes coefficientwise to $J_k(G_0;a)$ and closedness preserves the bound (\leanref{Amplitude.JetClosure.regular_limit}). Extend again to all regular centers. We can iterate this step for normalized residues even if individual gates divide by quantities vanishing identically on the slice.

\subsection{Matching cuts and arbitrary helicity placements}\label{sm:placements}
Set $B=k+1$ and label $k^2$ positive legs by $1\le i,j\le k$. To each give the weight
\begin{equation}
 w_{ij}=B^{i-1}+B^{k+j-1},\qquad T=\sum_{a=0}^{2k-1}B^a.
 \label{sm:digits}
\end{equation}
Karp uses this positional encoding of incidence vectors to reduce exact cover to knapsack (Ref.~\cite{Karp1972}, p.~100). Each row or column digit sums to at most $k<B$. Thus a subset has weight $T$ precisely when it selects one site in each row and column, the graph of a permutation $\pi$. Give the $n-4-k^2\ge0$ remaining weighted legs the surplus weight. Equation~\eqref{sm:gravity-res} gives $\Perm_k((y_{\rm GR}(x_{ij})))$, where $\Perm_k(Y)=\sum_\pi\prod_iY_{i,\pi(i)}$.

For Yang--Mills fix the colors $E,F,H,\ldots,H$ as in Sec.~\ref{sm:mhv}. Every pure-$H$ subtree with two or more external legs has vanishing color current because a cubic color tree contains an innermost bracket $[H,H]$ and the quartic vertex decomposes into paired structure constants. At a target cut color factorization and the helicity argument of Sec.~\ref{sm:slice} give a pair of MHV amplitudes. The internal angle $u=(0,1)^t$ is at infinity in the affine chart. It contributes zero to the gap difference at that endpoint, as follows directly from $\langle i u\rangle=1$. The Cartan insertion of Eq.~\eqref{sm:insert} multiplies the two hard traces by
\[
 L_{\rm YM}(x)=-\frac2{x+1},\qquad R_{\rm YM}(x)=\frac2{x+7}.
\]
Indeed $[E,H]=-2E$, $[F,H]=2F$, and all other finite old legs carry $H$. The three-label expressions used as insertion seeds require only their angles. They need not conserve momentum before the remaining legs have been inserted.

The left hard factor is proportional to $\mathrm{Tr}(EQ)$ as a functional of its internal color $Q$. The right one is proportional to $\mathrm{Tr}(FQ)$. Contraction with the trace-dual basis therefore inserts $F$ on the left and $E$ on the right. The hard factors are
\[
 \frac{\langle13\rangle^4\mathrm{Tr}(E[H,F])}{\langle13\rangle\langle3u\rangle\langle u1\rangle}=16,\qquad
 \frac{\langle2u\rangle^4\mathrm{Tr}(F[H,E])}{\langle2n\rangle\langle nu\rangle\langle u2\rangle}=-1/7.
\]
Including the derivative of the propagator gives $16/7$. The local argument in Sec.~\ref{sm:slice} now gives
\begin{equation}
 \left.\frac{e\mathcal A_n}{K_{\rm YM}}\right|_{e=0}=\Perm_k\bigl((y_{\rm YM}(x_{ij}))\bigr),
 \qquad K_{\rm YM}=\frac{16}{7}\prod_{a\in U}R_{\rm YM}(x_a),\qquad
 y_{\rm YM}(x)=-\frac{x+7}{x+1}.
 \label{sm:ymres}
\end{equation}

\paragraph{Other helicity assignments.}
By parity take $r=\min(n_+,n_-)=n_-\ge3$. If $a$ charged gluons among $E,F$ are positive, pair each with one of the $r-2+a$ negative $H$ legs at $\langle ij\rangle=0$. Take equal angles and generic squares summing to the parent square. Each $(++-)$ vertex returns a negative parent of the same charged color. Now merge $r-3$ negative $H$ legs successively with the negative $E$ at $[ij]=0$, taking equal squares. Each $(--+)$ vertex preserves the negative parent. Thus the chain ends at an NMHV component with $b=n-r+3-a$ legs (\leanref{Amplitude.Helicity.ym_reduction}). At each step multiply by the vanishing bracket before restricting. The other bracket cancels between vertex and propagator, leaving a nonzero scalar by $[E,H]=-2E$ and $[F,H]=2F$. Section~\ref{sm:mhv} converts to the stated Hermitian choices.

In gravity merge $r-3$ negative pairs to obtain $b=n-r+3$. The three-point vertex squares the color-stripped gluon vertex \cite{KLT,BDPR}, so multiply by $[ij]/\langle ij\rangle$ to normalize each pole. Both constructions give $b\ge n/2+1$. It suffices that $b\ge k^2+4$. Take all limits at generic data before imposing the matching specialization.

\subsection{The two inclusive helicity sums}
\label{sm:full}
For fixed $\mathrm{SU}(N)$, $N\ge2$, let $W_n$ denote the sum of squared magnitudes of all gluon helicity and color components in an orthonormal Hermitian adjoint basis. Let $G_n$ denote the corresponding sum over Einstein graviton helicities. We suppress constant initial-state averages. For even $n=2b$, physical helicity conjugation gives the rational continuations, up to common phase conventions,
\begin{equation}
 W_{2b}=\sum_{\mathbf c,\mathbf h} \mathcal A_{\mathbf h}(\mathbf c) \mathcal A_{-\mathbf h}(\mathbf c),
 \qquad G_{2b}=\sum_{\mathbf h}\mathcal M_{\mathbf h}\mathcal M_{-\mathbf h}.
 \label{sm:w-rational}
\end{equation}
Equivalently pair opposite polarizations in the two copies on every leg, using the tensor squares of the gluon polarizations for the two graviton states.

To select a negative parent $P=\lambda\tilde\lambda^t$, take equal daughter angles $\lambda_a=\lambda_b=\lambda$ and generic squares adding to $\tilde\lambda$. Multiply $W$ by $\langle ab\rangle^2$ or $G$ by $(\langle ab\rangle/[ab])^2$ and restrict. A simple pole in each copy requires two $(++-)$ vertices. Equal daughter helicities would give two negatives in one copy. Mixed daughters leave a negative parent in both. All three square brackets are $\pm[ab]$, so for positive $i,j$ the vertex $[ij]^3/[jl][li]$ divided by $s_{ab}$ gives a scalar times $1/\langle ab\rangle$, or $[ab]/\langle ab\rangle$ in gravity after squaring the vertex. The two mixed choices exchange the factors and add. Gluon colors contract by $\sum_{a,b} f^{abe}f^{abe'}=C_A\delta^{ee'}$. Interchanging angle and square selects a positive parent.

With the single-copy pole maps fixed, the helicity sum selects the same word in both copies for each fixed parent color assignment (\leanref{Amplitude.GravityWeight.chiral_projection}). Take successive limits at generic data, using rationality at each step. Up to nonzero scalars this gives
\begin{equation}
 B_{\mathbf h}^{\rm YM}=\sum_{\mathbf c} \mathcal A_{\mathbf h}(\mathbf c)^2,\qquad
 B_{\mathbf h}^{\rm GR}=\mathcal M_{\mathbf h}^2 .
 \label{sm:fixed-helicity}
\end{equation}
The squares are bilinear. Choose negative parents $1,2,3$ and positive helicities elsewhere. For gravity with $b\ge k^2+4$, multiplying by $(e/K_{\rm GR})^2$ and restricting to $e=0$ gives $\Perm_k((y_{\rm GR}(x_{ij})))^2$ by Eq.~\eqref{sm:gravity-res}.

For gluons give each of the $k^2$ sites in Eq.~\eqref{sm:digits} two indexed twins of the same weight. Set $B=2k+1$ and assign the remaining $b-4-2k^2\ge0$ weighted legs the surplus weight. Each base digit is at most $2k$. A target subset takes one twin at each site of a permutation. At initially distinct slopes the local argument of Sec.~\ref{sm:slice} gives $R(\mathbf c)=(e\mathcal A_{\mathbf h}(\mathbf c))|_{e=0}$ as the sum of the matching products. Restricting $e^2B_{\mathbf h}^{\rm YM}$ gives $\sum_{\mathbf c}R(\mathbf c)^2$.

\paragraph{Orthogonality under a local exchange.}
Give the twins at $a=(i,j)$ slopes $z_a,z_a+tX_a$ with distinct generic $z_a$. At an unselected site both twins lie on the right. Multiplying its trace sum by the gap kills nonadjacent orders. The two adjacent orders have opposite signs and identical remaining denominators, yielding a commutator. The leading product pole requires adjacency for every unselected pair. At a selected site the twins lie on opposite sides. The two assignments coincide kinematically at $t=0$, giving a symmetric color tensor. Hence
\begin{equation}
 \lim_{t\to0} t^{k^2-k}\Big(\prod_a X_a\Big)R
     =\sum_{\pi\in S_k} X_\pi T_\pi,\qquad
 X_\pi=\prod_i X_{i,\pi(i)}.
 \label{sm:twinparity}
\end{equation}
Each matching has $k^2-k$ possible simple twin poles. Canceling their gaps leaves exactly $X_\pi$. The exchange eigenvalues of $T_\pi$ are $+1$ at selected sites and $-1$ elsewhere. Color contraction is exchange invariant \cite{KeppelerSjodahl2012}. For $\pi\ne\tau$, exchange at a site selected only by $\pi$ reverses the sign of $(T_\pi,T_\tau)$, forcing it to vanish. Squaring Eq.~\eqref{sm:twinparity} thus leaves $\sum_\pi X_\pi^2(T_\pi,T_\pi)$.

\paragraph{Equalizing the diagonal coefficients.}
Write $k=2^d$ with $d\ge1$. Label the columns by binary words $j_1\cdots j_d$ and take
\[
 z_{ij}=Z_i+\sum_{\ell=1}^d j_\ell u_\ell
\]
with distinct generic real row centers $Z_i$ and distinct dummy slopes. Take $u_d,\ldots,u_1\to0$ successively. Each right row starts with one leg per column, the unmatched commutator or the selected right twin. At stage $\ell$, multiplying by $u_\ell^{k2^{\ell-1}}$ retains the leading pole at all $k2^{\ell-1}$ sibling pairs on the right, bracketing their colors by adjacency. The left row has only the marked leg and stays regular. Double every exponent for the square.

The right root is now the complete binary bracketing of $k$ leaves. Swapping children along a path moves the mark to any leaf, permuting external indices and changing only the overall sign. Perform these swaps independently in every row. Both MHV factors depend only on angles, with cut angle $(0,1)^t$, propagator slope $-1$ and identical hard and dummy data. Thus no column weight affects the scalar. The limiting tensors $\widehat T_\pi$ have a common bilinear square $C_k$, possibly depending on $n,N$ and the fixed centers. Together the twin and row symmetries give $C_k\Perm_k(X^{\circ2})$ (\leanref{Amplitude.FullWeight.inclusive_of_swap_laws}).

To prove $C_k\ne0$, use $E,F,H,H$ on $1,2,3,b$, $H$ on surplus legs and $H,E$ on each marked pair. Another $E$ on the left would raise the external $\operatorname{ad}H$ charge to at least $4$, whereas the internal charge is at least $-2$. Invariance forces every marked $H$ left and $E$ right. Since $[E,F]=H$, $[H,E]=2E$ and $[H,F]=-2F$, each unmarked subtree can supply any of these colors up to scale. Along the marked path choose $H$ for each sibling except the last, where $F$ gives a right root proportional to $H$ even at $d=1$ (\leanref{Amplitude.FullWeight.TreeWitness.marked_HE_twin_witness}). Thus both MHV factors are nonzero by Sec.~\ref{sm:mhv}.

A nonzero tensor alone need not have nonzero bilinear square. In a Hermitian basis $[T^a,T^b]=i\sum_c f^{abc}T^c$ with real $f^{abc}$. Every cubic tree on the $b$ parents contributes the same phase $i^{b-2}$, and the kinematic coefficients and successive residues are real on the chosen split slice. Hence $C_k$ is $(-1)^{b-2}$ times a nonzero sum of real squares.

\paragraph{Odd multiplicities.}
For $n=m+1$ odd, remove one leg before taking the pair limits. In gravity give the extra leg spinors $t\lambda_q,t\tilde\lambda_q$ and adjust two spectator squares by $O(t^2)$ to preserve conservation. The leading soft theorem \cite{BDPR,CS} gives, up to overall normalization,
\[
 \lim_{t\to0}t^4 G_{m+1}=2 S_+ S_- G_m,\qquad
 S_+=\sum_{i=1}^m\frac{[qi]\langle ri\rangle^2}{\langle qi\rangle\langle rq\rangle^2},
\]
where $r$ is a generic reference and $S_-$ interchanges brackets. The $i$th term has a unique generic pole at $\langle qi\rangle=0$, so $S_+$ is nonzero as a rational function. The same holds for $S_-$. Divide out the soft factors on generic data at cost $O(m)$.

For gluons we recover $W_m$ from two copies of $W_{m+1}$. Choose generic outgoing $P=\lambda\tilde\lambda^t$ and $Q=\mu\tilde\mu^t$ from the $m$-leg event. For $\omega=1,i$ replace $P$ by daughters
\[
 \lambda_\pm=(\lambda\pm t\omega\mu)/\sqrt2,\qquad
 \tilde\lambda_\pm=(\tilde\lambda\pm t\omega^{-1}\tilde\mu)/\sqrt2,
\]
and scale the spectator momentum to $(1-t^2)Q$ by multiplying its square spinor by $1-t^2$. The daughters sum to $P+t^2Q$, so conservation is exact and $s_{+-}=t^2\det(P+Q)$. For real $t$ on the Lorentzian form the new momenta are physical at $|t|<1$. A little-group rescaling of the spectator restores conjugate spinors. The transverse splitting vectors for $\omega=1,i$ are proportional to $v+\bar v$ and $i(v-\bar v)$, where $v=\mu\tilde\lambda^t$, $\bar v=\lambda\tilde\mu^t$, $v^2=\bar v^2=0$ and $v\cdot\bar v\ne0$. They are orthogonal and of the same length.

The spin-correlated tree $g\to gg$ splitting tensor at fraction $z$ acts on the physical transverse plane by $2C_A[(z/(1-z)+(1-z)/z)I+2z(1-z)\hat v\hat v^t]$, up to the common coupling and propagator normalization \cite{CataniSeymour}. The two orthogonal unit dyads above average to $I/2$ and $z=1/2$ for the limiting split. The average tensor is $(9/2)C_A I$. Summing over the other legs therefore gives
\[
 \lim_{t\to0}\tfrac12 s_{+-}\bigl(W_{m+1}^{(1)}+W_{m+1}^{(i)}\bigr)=c_g W_m
 \quad (c_g\ne0).
\]
This identity continues from generic physical momenta by Sec.~\ref{sm:space}.

\paragraph{Cost of successive splittings.}
Keep two spectator angles as pivots. To reach $[ab]=0$ take $\lambda_a=\eta$, $\lambda_b=\lambda-\eta$, $\tilde\lambda_a=\tilde\lambda$, $\tilde\lambda_b=\tilde\lambda+t\xi$ with generic $\eta,\xi$. Exchange angle and square to reach $\langle ab\rangle=0$. Conservation fixes the omitted spectator squares, restoring them at $t=0$. Only daughter coordinates change among the free inputs, so the map and pole factor cost $O(1)$ per pair. Process the two pivot pairs last, switching to two recovered parents as pivots at cost $O(n)$. For fixed helicities two uninvolved positives suffice throughout. The spinor table and site normalizations cost $O(n)$. Shared binary prefix sums build column offsets with one addition per tree edge. Thus the total rational map cost $q$, counting at least one operation per limit, is $O(n)$.

\subsection{Permanent extraction and quantitative bounds}\label{sm:recovery}
Divide out the nonzero scalar $C$ in $C\,\Perm_k((g(x_{ij})))^p$, allowed regardless of its computation cost. The gluon amplitude uses $(g,a)=(y_{\rm YM},-4)$, the gluon sum $W_n$ uses $(x^2,1)$ and both gravity observables use $(y_{\rm GR},5)$. Only $G_n$ has $p=2$, with $p=1$ otherwise. The final functions are regular when every slope equals $a$. Since $g(a)=1$ and $g'(a)\ne0$, take $\psi(0)=a$ with $g(\psi(w))=1+w\bmod w^{k+1}$ (\leanref{Amplitude.EntrySeries.entry_jet}). Substitute $v_{ij}(z)=\psi(zY_{ij})-a$ in the shared tuple. Each order $\ell$ uses a scalar multiple of $Y_{ij}^\ell$, costing $O(k^3)$ gates for all powers.

We now have through order $k$ the coefficients $b_j$ of $P(z)^p$, where $P(z)=\Perm_k(\mathbf 1+zY)$ and $\mathbf 1$ is the all-ones matrix. For $p=1$ take $b_k$. For $p=2$ use truncated root extraction \cite{Kaltofen1987,IkenmeyerSanyal2022},
\[
 r_0=k!,\qquad
 r_j=\frac{b_j-\sum_{i=1}^{j-1} r_i r_{j-i}}{2k!}\quad(1\le j\le k).
\]
The recurrence costs $O(k^2)$ gates and fixes $r_0$ even on approximating tuples, so it acts polynomially on their coefficients. In both cases $[z^k]P(z)=\Perm_k(Y)$. The joint bound on the full normalized tuple thus gives a single-output closure bound (\leanref{Amplitude.ClosureBound.finite_permanent}). The weights in Sec.~\ref{sm:limits} make the approximants homogeneous of degree $k$.

Write $\underline L$ for the minimum size in the full coefficientwise closure of division-free complex circuits. For this single output the Zariski and Euclidean closures agree, and one can take witnesses with constants in $\mathbb C(t)$ by Theorem~2.4 of Ref.~\cite{Burgisser}. The preceding construction proves
\begin{equation}
 \underline L(\Perm_k)\le C_N(S_n+n)(k+1)^2.
 \label{sm:DE}
\end{equation}
Here $k\ge2$. For the amplitudes it suffices that the reduced multiplicity $b$ of Sec.~\ref{sm:placements} satisfies $b\ge k^2+4$. For $G_n$ it suffices that $n\ge2k^2+8$. For $W_n$ take $k$ a power of two and $n\ge4k^2+8$. The constant in gravity is independent of $N$. Padding any matrix to the next power of two with an identity block preserves the permanent. The largest uniformly admissible power of two is $\Theta(\sqrt n)$, for every sufficiently large $n$.

The reduction is independent of any permanent lower bound. The first bound $2^{\Omega((\log n)^{4/3})}$ uses Theorem~1.4 of Ref.~\cite{Claude}, since $\mathbb C(t)$ embeds in $\mathbb C((t))$. The second bound $\exp[c(\log n)^2/(\log\log n)^2]$ for some $c>0$ uses Theorem~1.1 of Ref.~\cite{OpenAI}, since projection to the degree-$k$ coefficients preserves membership in the Zariski closure. The polynomial overhead costs only $O(\log n)$ in the logarithm of the size. Neither implication controls approximate evaluation. For comparison, the permanent of a nonnegative matrix admits a randomized approximation scheme \cite{JerrumSinclairVigoda2004}.

\section{The full color sum and explicit projections}\label{sm:physical}

We study $W_{n,\mathbf h}=\sum_{\mathbf c}
|\mathcal A_{\mathbf h}(\mathbf c)|^2$ in an orthonormal
Hermitian color basis. We keep one word in the rational continuation
of Eq.~\eqref{sm:w-rational}.

\paragraph{Proposition~1.}
Fix $\mathrm{SU}(N)$, $N\ge2$. There are constants $b_N,C_N$
such that for every placement with $r=\min(n_-,n_+)\ge2$,
and $k\ge2$ with $n\ge b_N k^2$,
\begin{equation}
 \underline L(\Perm_k)\le C_N(S_n+n)(2k+1)^2
 \label{eq:colorbound}
\end{equation}
for the cost $S_n$ of $W_{n,\mathbf h}$ in either model of
Section~\ref{sm:limits}, with the same almost-everywhere quantifier.
In particular this includes the physical MHV weight.
We first obtain two independent cyclic sums on the same colors,
then construct four-index tensors whose contraction counts matchings.

\subsection{Independent angular variables and commuting colors}\label{sm:directions}
Let $u,v$ be the negative labels at MHV. Write
$\lambda_i=(1,z_i)^t$, $\tilde\lambda_i=s_i(1,w_i)^t$.
The four equations of momentum conservation are
\[
 \sum_i s_i(1,z_i,w_i,z_iw_i)^t=0.
\]
Each four-column minor is generically nonzero, as seen by assigning
the four pairs to the corners of a unit square. For $n\ge5$ the
kernel is contained in no coordinate hyperplane. Choose generic
constants for all but four scales and solve for the remaining four
at cost $O(n)$. All scales are generically nonzero.

Strip off $(\langle uv\rangle[uv])^4\prod_i s_i^{-2}$ and a
convention-dependent nonzero constant. The trace decomposition
and the Parke--Taylor formula give
\begin{align}
 D_n(z,w)&=\sum_{\mathbf c}F(z;\mathbf c)F(w;\mathbf c),\notag\\
 F(z;\mathbf c)&=\sum_{\sigma\ {\rm cyclic}}
 \frac{\Tr(t^{c_{\sigma_1}}\cdots t^{c_{\sigma_n}})}
 {\prod_{j=1}^n(z_{\sigma_{j+1}}-z_{\sigma_j})},
 \qquad \sigma_{n+1}=\sigma_1 .
 \label{eq:directions}
\end{align}
Here $t^a$ are fundamental generators and one representative of each
cyclic order is used. Conjugating a trace reverses the order, giving
only a common sign after relabeling. The real form relates the two
sets by conjugation. In this rational identity they are independent.
We removed the scales on an open set, so the pivot scales need not
remain finite in subsequent limits. An identity on $w=z$ alone
would not suffice.

\paragraph{An ordered matrix product.}
Use real totally antisymmetric $f_{abc}$ and skew matrices
$(J_a)_{bc}=f_{acb}$, so $[J_a,J_b]=\sum_c f_{abc}J_c$ and
$\sum_aJ_a^2=-C_A I$. Strip global phases. On each side place
three distinguished labels at $0,1,\infty$, using the homogeneous
representative $(0,1)^t$ at infinity. More explicitly, strip the
scale and helicity factors first at generic finite coordinates.
If the endpoint slopes are $Z,W$, multiply $D_n$ by $Z^2W^2$
before sending them to infinity. Each cyclic denominator contains
two brackets at that endpoint in each copy.
In the Del Duca--Dixon--Maltoni decomposition \cite{DDM} with endpoints
$0,\infty$, each order $\sigma$ of the $n-2$ other labels
contributes the ordered adjoint product
$J_{c_{\sigma_{n-2}}}\cdots J_{c_{\sigma_1}}$ between the two
endpoint colors. Transposing the opposite endpoint convention
reverses the word and gives a common sign from $J_a^t=-J_a$.
The denominator, up to an overall sign, is
\[
 z_{\sigma_1}\prod_{i=2}^{n-2}
 (z_{\sigma_i}-z_{\sigma_{i-1}}).
\]
This also follows by expanding nested commutators in the trace
and using partial fractions. Assign slopes $z_i=u_i t^{h_i}$ with
positive integer depths except for the label at 1 of depth zero.
Use distinct nonzero $u_i$ within each depth. The denominator order is
\[
 \sum_i h_i-\sum_{j=2}^{n-2}
       (h_{\sigma_j}-h_{\sigma_{j-1}})_+ .
\]
Multiplication by $t^{\sum_i h_i}$ and restriction to zero retain
only nonincreasing depth orders. This selection is termwise and
allows cancellations in the sum. Thus the label at 1 is last.
Take groups of one or two labels at a depth. A singleton inserts
$J_a$ up to a scalar. A pair of colors $a,b$ with coefficients $x,y$
inserts
\begin{equation}
 \frac{J_bJ_a}{x(y-x)}+\frac{J_aJ_b}{y(x-y)}.
 \label{eq:triplegluon}
\end{equation}
The same argument applies independently to $w$. The color at 0
identifies the two initial indices. Contracting the labels at 1 and
infinity gives $C_A\delta$ between the final indices. Each external
color between these ends is shared once between the two products.

\paragraph{Commuting colors.} Use the stripped cyclic kernel $F$ of Eq.~\eqref{eq:directions}, extended multilinearly to matrix arguments. For $|S|\ge3$ and any finite label $i$, summing all gaps by Eq.~\eqref{sm:insert} gives
\begin{equation}
 F_S=\sum_{j\in S\setminus\{i\}}
 \frac{F_{S\setminus\{i\}}(\ldots,T_j\leftarrow[T_j,T_i],\ldots)}
 {z_i-z_j}.
 \label{eq:exactward}
\end{equation}
The formula holds down to three labels with the algebraic seed $F_{\{j,k\}}=-\operatorname{tr}(T_jT_k)/(z_j-z_k)^2$. At infinity take the homogeneous limit above and drop that term from the sum. The two-point seed is a trace pairing. No two-particle scattering amplitude or momentum conservation on a subset is required. This insertion is exact at finite energies. The helicity numerator was removed first. Related current-algebra constructions appear in Ref.~\cite{BGcel}.

Identify the compact Lie algebra with traceless Hermitian matrices with bracket $-i[X,Y]$, using the ordinary matrix commutator in Eq.~\eqref{eq:exactward}. This difference contributes only a common phase. For an abelian subalgebra, simultaneous diagonalization puts all outgoing colors in one Cartan. Use the orthonormal Cartan--Weyl basis for both beams with respect to $\operatorname{tr}(X^\dagger Y)$. Two diagonal beams give zero by commutativity, and balance forces charged beams to be $E_{ab},E_{ba}$. Each remaining insertion gives its charge times a difference of two simple fractions. The norm square summed over its basis yields $b_{ab}$ times the squared spinor factor in Eq.~\eqref{eq:cartanweight}. For $\mathcal B$ an orthonormal basis of the common diagonal space, write $b_{ab}=\sum_{H\in\mathcal B}|H_{aa}-H_{bb}|^2$. The two-point seed supplies the prefactor, and summing both incoming colors yields
\begin{equation}
 W[\mathfrak h]=\frac{|\langle uv\rangle|^8}{|\langle12\rangle|^4}
 \left(\sum_{a\ne b} b_{ab}^{n-2}\right)
 \prod_{j=3}^n\frac{|\langle12\rangle|^2}{|\langle1j\rangle\langle2j\rangle|^2}.
 \label{eq:cartanweight}
\end{equation} For the full Cartan, the squared norm of the traceless vector $e_a-e_b$ is two. This proves the linear bound including the case of a zero projector.

\subsection{Four-index tensors and routing}\label{sm:tensors}
Let $V$ denote the real adjoint space of dimension $d=N^2-1$ and
$\Omega=\sum_{a=1}^d e_a\otimes e_a$. On $V\otimes V$ set
\begin{equation}
 T=\sum_a J_a\otimes J_a,\qquad
 P=\Omega\Omega^t/d,\qquad K=T-C_AP .
 \label{eq:colorgates}
\end{equation}
Here $T$ denotes an operator, unrelated to the target of
Eq.~\eqref{sm:digits}. All three matrices are symmetric and commute
with the swap $S$ of their two factors. Moreover,
\[
 2(C_AI-T)=-\sum_a(J_a\otimes I+I\otimes J_a)^2 .
\]
Its kernel consists of the invariants, hence is spanned by $\Omega$
by simplicity and Schur's lemma. Thus $C_A$ is a simple eigenvalue
of $T$, $P$ its spectral projector and $K\Omega=0$. Since
$\Tr T=0$, $\Tr K=-C_A$ and $K\ne0$.

\paragraph{Realizing polynomials of $T$.}
One common external label gives $T$. For a pair let the first
product have Eq.~\eqref{eq:triplegluon} and let the second have
two successive singletons with unit slope coefficients giving $J_bJ_a$. Then
\[
 \sum_{a,b} J_aJ_b\otimes J_bJ_a=T^2-\tfrac{C_A}{2}T .
\]
Subtract from $T^2$ and antisymmetrize in $a,b$ to get
$\frac12\sum_{a,b}[J_a,J_b]\otimes[J_a,J_b]=(C_A/2)T$.
Consequently the resulting tensor, multiplied by $xy$, is
\begin{equation}
 T(T-\rho I),\qquad \rho=\frac{C_A x}{2(x-y)} .
 \label{eq:quadratic}
\end{equation}
The parameter is free on a dense open set. First obtain the polynomial
identity in independent generic $\rho$'s, e.g.\ with $x=1$ and
$y=1-C_A/(2\rho)$. Only then specialize the polynomial tensors.
This covers $\rho=0,C_A/2$ without taking a singular direction in
Eq.~\eqref{eq:triplegluon}.

Let $\lambda_1,\ldots,\lambda_m$ be the distinct nonzero eigenvalues
other than $C_A$. Since $\Tr T=0$, $m\ge1$. Interpolate a polynomial
$p_\xi$ of degree at most $m$ at the $m+1$ nodes by imposing
\begin{equation}
 p_\xi(C_A)=C_A^{-m},\qquad
 p_\xi(\lambda_j)=\xi\lambda_j^{1-m}.
\end{equation}
Then $T^m p_\xi(T)=P+\xi K$, including on the zero eigenspace.
At $\xi=0$ the polynomial has degree $m$ and exactly the $m$
simple roots $\lambda_j$. The leading coefficient $a(\xi)$ and
the local roots $\rho_j(\xi)$ therefore give
\begin{equation}
 P+\xi K=a(\xi)\prod_{j=1}^m T(T-\rho_j(\xi)I)
 \label{eq:gatepoly}
\end{equation}
as a power series about zero. Each factor takes two labels. The
constant tensor $P$ is the case $\xi=0$. To realize $K$ alone,
interpolate value zero at $C_A$ and $\lambda_j^{1-m}$ at each
$\lambda_j$. Factor the resulting constant polynomial over
$\mathbb C$ and use singletons for the unused powers of $T$.
At most $2m$ labels suffice for each of the three tensors. No
inverse of $T$ is used. We account for the root series below.

Number the $E$ sites $e=0,\ldots,E-1$ in order of application.
Write $(G_e)_{j_e\bar j_e,\,i_e\bar i_e}$, with the outputs
first. A bar labels the second ordered product, without complex
conjugation. Choose arbitrary permutations $R,C$ of the sites
to specify successors in each row and column. Make two further
blocks $X_e,Y_e$ equal to $P$ for every site. Different named
blocks use disjoint external labels.

\paragraph{Routing identity.}
Place three blocks at position $e$ on each product, in order of
application:
\begin{equation}
\begin{array}{c|ccc}
  \text{first product at }e & X_e&G_e&Y_e\\
  \text{second product at }e & X_{R^{-1}e}&G_e&Y_{C^{-1}e}.
\end{array}
 \label{eq:routing}
\end{equation}
Each block occurs once per list with the same labels and the internal
depths of Eq.~\eqref{eq:quadratic}. Assign successive depth ranges
independently on each list. Holding the four ends fixed, sum the shared
colors locally, even when the two positions differ. This reorders
finite sums while preserving the matrix order on each chain.

Let $a_e,b_e$ be the two indices before position $e$ and
$a_{e+1},b_{e+1}$ those just after it. Include both end deltas
$\delta_{a_0b_0}\delta_{a_Eb_E}$, stripping the end scalar $C_A$
of Sec.~\ref{sm:directions}. Denote this contraction by $\mathcal C$. The entries of
the two projectors with name $e$ are
\begin{align*}
 (X_e)_{i_e\bar i_{R(e)},\,a_e b_{R(e)}}&=
       d^{-1}\delta_{i_e,\bar i_{R(e)}}\delta_{a_e,b_{R(e)}},\\
 (Y_e)_{a_{e+1} b_{C(e)+1},\,j_e\bar j_{C(e)}}&=
       d^{-1}\delta_{j_e,\bar j_{C(e)}}\delta_{a_{e+1},b_{C(e)+1}} .
\end{align*}
In particular $\bar i_e=i_{R^{-1}(e)}$ and
$\bar j_e=j_{C^{-1}(e)}$. Define permutations $U,V'$ on
$\{0,\ldots,E\}$ by
\[
 U(e)=R(e),\quad U(E)=E,\qquad
 V'(0)=0,\quad V'(e+1)=C(e)+1 \quad(0\le e<E).
\]
The remaining constraints $a_j=b_{U(j)}=b_{V'(j)}$ determine $b$
from $a$ and leave $a$ constant along cycles of $U^{-1}V'$
(\leanref{Routing.gaps}). Each of the $g=\#\mathrm{Cyc}(U^{-1}V')$
cycles contributes $d$ choices. Including the $2E$ projector
normalizations gives
\begin{equation}
 \mathcal C=d^{g-2E}
 \sum_{\{i_e,j_e\}}\prod_e
 (G_e)_{j_e j_{C^{-1}(e)},\, i_e i_{R^{-1}(e)}} .
 \label{eq:network}
\end{equation}
The prefactor depends only on the wiring and $d$. The $G_e$ may be
completely asymmetric.

\subsection{The matching coefficient and the leg count}\label{sm:matchings}
Take $2k$ row vertices $A_i,B_j$ and $2k$ column vertices $C_j,D_i$.
Each site in Eq.~\eqref{eq:network} is an edge between a row and a
column. Use any cyclic order at each vertex. There are $E=2k^2+2k$
edges, with tensors
\begin{equation}
 \begin{array}{c|c|c}
  \text{endpoints}&\text{number}&G_e\\ \hline
  A_i,C_j& k^2&P+qY_{ij}K\\
  B_j,D_i& k^2&P+qK\\
  A_i,D_i& k&K\\
  B_j,C_j& k&K .
 \end{array}
 \label{eq:grid}
\end{equation}
At each vertex a lone compulsory $K$ would meet $\Omega$ and vanish.
The selected variable edges must therefore cover both sides of each
grid. This costs at least $2k$ powers of $q$. Equality forces a pair of
perfect matchings $A_iC_{\pi(i)}$ and $B_{\sigma(i)}D_i$
(\leanref{Routing.lowest_degree}).

Each unchosen edge contributes $d^{-1}$ to Eq.~\eqref{eq:network}
and identifies the two local indices at each end. Removing all $2k^2-2k$
such edges leaves input pairs $(i_e,i_{e'})$ and $(i_{e'},i_e)$ at a
row, hence a swap $S$. The same holds for outputs at a column.
Four steps from $A_i$ reach $A_{\sigma^{-1}\pi(i)}$,
so each cycle of length $\ell$ in the relative permutation gives a
cycle of length $4\ell$ (\leanref{Routing.return_iff}). Reversing
an edge transposes all of $K$. Since $K$ is real symmetric, nonzero
and commutes with $S$, the contraction gives
$\Tr((SK)^{4\ell})=\Tr(K^{4\ell})>0$. Up to common powers of $d$,
the coefficient is
\begin{equation}
 \sum_\pi\left(\prod_iY_{i,\pi(i)}\right)
 \sum_\sigma\prod_{\gamma\in{\rm Cyc}(\sigma^{-1}\pi)}
       \Tr(K^{4|\gamma|})
   =c_{N,k}\Perm_k(Y),\qquad c_{N,k}>0 .
 \label{eq:colorperm}
\end{equation}
For each $\pi$, varying $\sigma$ runs through all relative permutations.
This removes the dependence of the cycle weight on the chosen assignment.
For $k=2$ both assignments give $(\Tr K^4)^2+\Tr K^8$. Given the
contraction above, the averaging identity with a strictly positive
multiplier holds for every nonzero real symmetric $K$ and real grid
(\leanref{Amplitude.Matching.trace_matching}). Polynomial continuation
in $Y$ gives the complex identity.

\paragraph{Costs and unused labels.}
There are at most $3+6mE$ labels including two endpoints and
one spectator. Extra labels can be placed first on both products as
common singletons since $T\Omega=C_A\Omega$. Consecutive depths in
the two products use $O(n)$ shared powers of the limit parameter,
and their normalizations are products of the same powers.
The maps up to Eq.~\eqref{eq:quadratic} on independent parameters
therefore take $O_N(n)$ rational operations. Apply
Section~\ref{sm:limits} with truncation order $2k$. By polynomial
continuation specialize the resulting tuples at the constant roots
of Eq.~\eqref{eq:gatepoly}. At variable sites the coefficient of
$q^j$ in $\rho_l(qY_{ab})$ is a fixed scalar times $Y_{ab}^j$.
For the size argument give the second grid independent entries
$Z_{ij}$, replacing $\rho_l(q)$ there by $\rho_l(qZ_{ij})$. This
keeps coefficient $j$ homogeneous of degree $j$ in the combined
variables before the second grid is specialized.
All these scalars are allowed circuit constants. Substitute the
positive-order coefficients in the shared tuple, include the leading
factors $a$ by series multiplication and take coefficient $2k$.
This is a polynomial operation on coefficient tuples, with
$O_N(n(2k+1)^2)$ additional gates. It does not require an algebraic
root gate on the event data. The resulting approximants have degree at most $2k$.
Specializing the second grid to unit entries is a linear map
on coefficient space and uses only constant substitution. Lower or higher degrees in the first grid
can occur in the approximants but vanish in the full coefficientwise
limit. This is sufficient for both bounds in Sec.~\ref{sm:recovery}.

Finally, by parity take $r=n_-$. Merge two negative gluons at a time
in the first copy and the same two positive gluons in the conjugate
copy. In the equal-fraction transverse deformation of Sec.~\ref{sm:full} with
$\omega=1$ their leading splitting factors are proportional to
$1/[ij]$ and $1/\langle ij\rangle$, respectively, with a unique
parent sign in each copy. After multiplication by $s_{ij}$ only the
product of leading terms survives. The daughter color sum is
$C_A\delta$ on the parent colors. These identities at generic
momenta extend rationally, independently of the beam labels.
Thus $r-2$ such limits recover the MHV weight on $n-r+2$ labels.
Choose two unused positive legs as chart pivots and a third
positive leg $Q$ as the recoil spectator in Sec.~\ref{sm:full}. Each inverse
split changes only the two daughter entries and the free square
spinor of $Q$, by the factor $1-t^2$. The pivots stay fixed because
the net momentum change vanishes. The cost per split is constant.
It suffices that $n-r+2\ge 3+6m(2k^2+2k)$. Since $r\le n/2$, one may take $b_N=36m+1$ for $k\ge2$.
This proves Eq.~\eqref{eq:colorbound}. The same argument applies to the sum
over all placements of the two negative MHV labels, since only the
known numerator changes and its sum is generically nonzero.
The sum $\sum_{u<v}(\langle uv\rangle[uv])^4$ costs $O(n)$ gates.
Expand the fourth power of the bilinear momentum pairing and use
products of sums of the finitely many degree-four monomials in a
single momentum. Diagonal summands vanish. This reduction gives no
lower bound for relative-error approximation.

\paragraph{Cycle weights.} Thasci, edited by Herzog \cite{Thasci}, obtained a fixed-$N$ MHV
reduction with a quartic multiplicity threshold and asked in Sec.~8
whether a quadratic threshold suffices. Proposition~1 supplies such
a construction. Here is also a short way to see the change of scale
directly in the cycle-weighted formulation of that work. Use the cycle-weighted permanent \cite{VereJones,Crane},
$\Perm^{(\alpha)}(M)=\sum_\pi\alpha^{\#\mathrm{Cyc}(\pi)}
\prod_i M_{i,\pi(i)}$. With $J$ the all-ones $k\times k$ matrix,
\begin{equation}
 \Perm^{(\alpha)}\!\begin{pmatrix}0&Y\\J&0\end{pmatrix}
 =\alpha(\alpha+1)\cdots(\alpha+k-1)\Perm_k(Y).
 \label{eq:blockalpha}
\end{equation}
A contributing permutation alternates between blocks. Fix the forward
bijection. Varying the return bijection gives every permutation on the
first block, with one cycle per alternating cycle. Inserting the last
symbol alone or into an existing cycle gives the rising factorial.
This block identity holds over any commutative semiring
(\leanref{Amplitude.Matching.block_identity}).
For $\alpha=N^2-1$ the factor is nonzero. Substitution of $2k$ for
the intermediate order in the grid of Ref.~\cite{Thasci},
Secs.~6.1 and 6.3, gives the sufficient multiplicity
$4s k^2+2(2s+1)k-(s-2)$ using their local operators,
where $s=3$ for $N=2$ and $s=4$ for $N\ge3$.
For example, at $N=3$ and $k=3$ this changes the sufficient
multiplicity in their Eq.~(47) from 4651 to 196. These are
construction sizes, with no optimality claim.
Our proof above is independent of its certified local operators.
It allows a different positive weight for each cycle length.

The construction of Proposition~1 extends to a fixed compact simple
gauge algebra with its standard positive invariant inner product.
In that case start directly with the adjoint decomposition
\cite{DDM}, which uses the Jacobi identity. The spinor factors are
unchanged. The color proof needs only skew adjoint matrices, a single
invariant in the tensor square and the adjoint Casimir identity.
No result on the leading-color approximation follows from this
extension.

\subsection{Every nonabelian common subalgebra}
\label{sm:nonabelian}
\paragraph{Proposition~2.}
With both beam colors summed and every outgoing leg projected onto the same subalgebra, every fixed nonabelian $\mathfrak h\subseteq\mathfrak{su}(N)$ admits the bound
\[
 \underline L(\Perm_k)\le C_{\mathfrak h}(S_n+n)(2k+1)^2,\qquad
 n\ge b_{\mathfrak h}k^2,\quad k\ge2,
\]
for the exact cost of the projected MHV sum, including the almost-everywhere statement for each evaluator in Sec.~\ref{sm:limits}. The constants may depend on the embedding. Together with Eq.~\eqref{eq:cartanweight} this gives the two cases for common Lie subalgebras.

Use the induced positive invariant metric. Write the compact algebra as an orthogonal sum of its center and simple ideals $\mathfrak h_i$. Let $c_i>0$ be the adjoint Casimir of $\mathfrak h_i$ in this metric. Decompose the complexified ambient adjoint into unitary irreducible $\mathfrak h$-modules $R$ of dimension $d_R$ with multiplicities $m_R$. For each fixed outgoing color assignment the matrix $M$ in Eq.~\eqref{eq:frozenmatrix} has a constant unitary change of basis $U$ with $U^\dagger M(z)U=\bigoplus_R M_R(z)\otimes I_{m_R}$. In the original real adjoint basis all direction-independent coefficients are real. Use $U$ on the first chain and $\bar U$ on the second, so $(U\otimes\bar U)\Omega=\Omega$. With $M_R^\#(w)=\overline{M_R(\bar w)}$ we have
\begin{equation}
 \operatorname{Tr}(M(w)^t M(z))=
 \sum_R m_R\operatorname{Tr}\big(M_R^\#(w)^t M_R(z)\big).
 \label{eq:blocks8}
\end{equation}
Here $\#$ conjugates the coefficients only. The $w$ variables remain independent. The trace over the multiplicity space gives $m_R$ once. No cross terms occur between copies or between inequivalent modules. Each block contracts at both ends with $\Omega_R=\sum_j e_j\otimes\bar e_j$. This reasoning requires both beam sums. It applies also to complex and quaternionic types.

Write $J_a$ for the skew-Hermitian generators on $R$ and define, on $R\otimes\bar R$,
\begin{equation}
 T_i=\sum_{a\in\mathfrak h_i} J_a\otimes\overline{J_a},\qquad
 U_s=\sum_i c_i^{s-1}T_i .
 \label{eq:weightedT}
\end{equation}
All generator sums are over orthonormal bases. The Hermitian $T_i$ commute. If $C_i(R)$ is the Casimir on $R$, then
\[
 2(C_i(R)I-T_i)=-\sum_{a\in\mathfrak h_i}
 (J_a\otimes I+I\otimes\overline{J_a})^2\ \succeq\ 0.
\]
The common equality space in a block is the line $\mathbb C\Omega_R$ by Schur's lemma, since the center acts by scalars on $R$. For the joint eigenvalue tuple $t=(t_i)$ write $u_t(s)=\sum_i c_i^{s-1}t_i$. The coefficients $c_i^{-1}$ are strictly positive. Within each block the maximum of $u_t(0)$ therefore requires equality for every ideal and occurs on the singlet alone. Choose $t_*$ attaining the global maximum. It is positive since the restriction contains the adjoint of each simple ideal. Several blocks may tie.

\paragraph{Two realizable operators.}
For an integer $b\ge2$ first fuse $b$ physical labels in the same rooted binary tree in both copies. Take these residues at generic effective directions, before the ordering limits. Equation~\eqref{eq:exactward} fuses two colors by a bracket, with the same orientation on both sides. Use the real compact bracket, stripping the common phase. In ideal $i$, the paired covariance of two subtrees of sizes $a,b-a$ is multiplied at the joining node by the adjoint Casimir,
\[
 c_i^{a-1} c_i^{b-a-1}
 \sum_{\alpha,\beta\in\mathfrak h_i}
 f_{\alpha\beta u} f_{\alpha\beta v}
 = c_i^{b-1}\delta_{uv}.
\]
The first bracket annihilates central inputs and different ideals commute. Thus one effective label gives $U_b$, with the same normalization across all irreducibles.

Two such labels yield commuting operators $X=U_b^2,\ Y=U_{2b}$. The same-order tensor is $X$. Subtracting the crossed tensor gives half the sum of paired commutators, namely $\tfrac12\sum_i c_i^{2b-2} c_i T_i=Y/2$. In Eq.~\eqref{eq:triplegluon} multiply by $xy(y-x)$, giving the homogeneous pencil
\begin{equation}
 yX-x(X-Y/2)=(y-x)X+(x/2)Y .
 \label{eq:pencil}
\end{equation}
Every linear form $A X+B Y$ uses $2b$ legs by setting $x=2B$, $y=A+2B$. First take ordered limits with independent generic $x,y$ in each pair. The normalized result is polynomial in the pair parameters, so its Taylor tuples extend to the exceptional loci $xy(y-x)=0$ by Sec.~\ref{sm:limits}. No singular slope is substituted into a bare propagator.

\paragraph{Separate a singlet despite unequal Casimirs.}
Ignore joint eigenvalues for which $u_t$ vanishes identically. For all remaining $t$ take one sufficiently large integer $b$ such that $u_t(b)u_t(2b)\ne0$ and
\[
 v_t=\frac{u_t(2b)}{u_t(b)^2}=v_{t_*}
 \quad\Longrightarrow\quad t\ \text{is a maximizing singlet}.
\]
To see this, a nonzero finite sum of real exponentials with real exponents has constant nonzero sign for sufficiently large positive argument, by its largest surviving exponent. Apply this fact also to
\[
 u_t(2s)u_{t_*}(s)^2-u_{t_*}(2s)u_t(s)^2.
\]
If this expression vanishes identically and $u_t(0)\ne0$, evaluation at zero gives $u_t(0)=u_{t_*}(0)$. If $u_t(0)=0$ with order $l>0$, the two products have orders $l$ and $2l$, a contradiction. Thus only finitely many integer choices must be excluded.

\paragraph{An explicit search bound.}
Let $r$ count the distinct positive $c_i$ and $M$ the distinct joint tuples with $u_t\not\equiv0$. It suffices to check integers in
\begin{equation}
 2\le b\le 2+(M-1)\left[2(r-1)+\frac{r^2(r+1)}{2}-1\right].
 \label{eq:bsafe}
\end{equation}
Group equal bases. Each $u_t$ has at most $r$ terms and the cross
difference has at most $d'=r^2(r+1)/2$ bases $c_i^2c_jc_l$ with $j\le l$.
Omit the tied maximizing singlets, whose $u_t$ are everywhere positive.
For every remaining tuple the preceding argument and the Vandermonde
matrix on consecutive integers show that each sequence is nonzero
at some integer. These expansions and witnesses are the inputs to the
discrete search bound (\leanref{Spectral.simultaneous}). Indeed a
nonzero sum of $l$ distinct real exponentials has at most $l-1$ zeros
by division by the first exponential and induction using Rolle's theorem.
The tests at $b,2b$ and the cross difference thus exclude at most
$2(r-1)+d'-1$ integers per competitor, proving Eq.~\eqref{eq:bsafe}.
The spectral data are constants for the fixed embedding.

\paragraph{A genuine collision at $b=2$.}
Consider $\mathfrak{su}(3)\oplus\mathfrak{su}(2)$ in $\mathfrak{su}(8)$ with defining representation $2(\mathbf3,\mathbf1)\oplus(\mathbf1,\mathbf2)$. The induced trace metric gives $c=(3,4)$, since the first defining trace occurs twice. We use the defining and adjoint Casimirs in Ref.~\cite{Haber8} with the corresponding metric rescaling. In units $x_i=t_i/c_i$, the two distinct adjoint singlet tuples are $(1,0),(0,1)$ and maximize $u_t(0)=1$. The remaining nontrivial modules are copies of $(\mathbf3,\mathbf2)$ and its conjugate, with singlet value $4/9+3/8<1$. Indeed on $Q_i\subset R_i\otimes\bar R_i$ the Casimir identity gives $t_i=C_i(R_i)-C_i(Q_i)/2$. In the mixed module choose $Q=(\mathbf1,\mathbf3)$. Then $x=(4/9,-1/8)$, giving $u_t(2)=2$, $u_t(4)=4$. Its ratio equals the singlet ratio one. At $b=3$ it becomes $-47/4$. The full check at $b=3$ uses the axis values $\{1,1/2,0,-1/3\}$ and $\{1,1/2,0,-1/2\}$ and the mixed product $\{4/9,-1/18\}\times\{3/8,-1/8\}$. Only the two maximizing tuples retain ratio one. This example explains the dependence of the choice of $b$ on the embedding.

\paragraph{Interpolate and contract.}
Let the number of distinct ratios be $m+1$, and let $\ell$ be the Lagrange basis polynomial equal to one at $v_{t_*}$ and zero at the other nodes. Here $m\ge1$. In a maximizing block $U_b$ has positive singlet eigenvalue and trace zero since every simple generator is traceless. It thus has a nonzero nonsinglet eigenvalue, whose ratio differs from the chosen one. Use the homogeneous polynomial
\begin{equation}
 H_\xi(X,Y)=X^m\{\ell(Y/X)+\xi[1-\ell(Y/X)]\}.
 \label{eq:homgate}
\end{equation}
Expansion removes the displayed division. Identically zero tuples contribute zero. At $\xi=0$ the roots of $\ell$ are simple and nonzero. If $\beta_j(\xi)$ denote the continued roots, the factors are $Y-\beta_j(\xi)X$ times a common leading coefficient, included in the Taylor product as in Eq.~\eqref{eq:gatepoly}. Their series through order $2k$ use only scalar constants fixed before the query. The coefficient of $\xi$, namely $H_1-H_0$, is implemented directly by factoring its homogeneous polynomial, allowing pure $X$ and $Y$ factors.

Use $H_0$ in every auxiliary position $X_e,Y_e$ of Eq.~\eqref{eq:routing}. It kills every block without the chosen ratio. In each remaining block,
\[
 H_0=a_R P_R,\qquad H_\xi=a_RP_R+\xi K_R,\qquad
 a_R=u_{t(R)}(b)^{2m}>0,
\]
where $t(R)$ is its singlet tuple, $P_R=\Omega_R\Omega_R^\dagger/d_R$ and $K_R=U_b^{2m}-a_RP_R$. The Hermitian $K_R$ annihilates $\Omega_R$ and is nonzero by the trace argument. If $S$ swaps the two index lists in these bases, skew-Hermiticity gives $S T_i^t S=T_i$ and hence $S K_R^t S=K_R$. This is a coordinate identity and needs no identification of $R$ with its dual as a representation.

Use $H_\xi$ and the coefficient of $\xi$ in the variable and compulsory sites of Eq.~\eqref{eq:grid}. Apply Eq.~\eqref{eq:network} separately in each surviving block. Reversal of an edge gives a full transpose. Two successive edges around a selected cycle give $S K_R^t S K_R=K_R^2$ up to the starting index. Thus a cycle of length $4l$ contributes $\operatorname{Tr}K_R^{4l}>0$. The shortcut $\operatorname{Tr}((SK_R)^{4l})$ of the real symmetric case need not be valid in complex coordinates.

\paragraph{The coefficient across all blocks.}
Let $E=2k^2+2k$, $h=2k^2-2k$, $p=n-3-6bmE$ and let $g$ count the free cycles of Eq.~\eqref{eq:network}. Write $\Gamma_R=\sum_i C_i(R)+\|\chi_R\|^2$ for the full $\mathfrak h$ Casimir, where a central generator $a$ acts by $i\chi_R(a)I$. It is positive on every surviving block. The $p$ extra singleton labels at the start and the spectator at direction one at the end each contribute $\Gamma_R$ on the paired singlet. After the common gate and kinematic normalizations and specialization of the second grid to ones, the coefficient of $q^{2k}$ is $\Perm_k(Y_{\rm grid})$ times
\begin{equation}
 \sum_{R\ {\rm retained}} m_R \Gamma_R^{p+1}
 a_R^{2E+h} d_R^{g-2E-h}
 \sum_{\tau\in S_k}\ \prod_{\gamma\in{\rm Cyc}(\tau)}
 \operatorname{Tr} K_R^{4|\gamma|} \ >\ 0 .
 \label{eq:blockpositive}
\end{equation}
The $2E$ auxiliary and $h$ unchosen sites account for the powers of $a_R$. The two scalar factors associated with the dimension and Casimir stay inside the sum. Positivity is asserted for this coefficient multiplier, without a positivity assumption on a general complex collinear limit.

It suffices to take $n\ge3+6bm(2k^2+2k)$. For fixed embedding the fusion trees have constant size. A common sequence of nested collinear limits costs $O_{\mathfrak h}(n)$ substitution gates at nonzero parameters. For instance assign each pair of children the parent coordinate and that coordinate plus a new, smaller parameter for the next depth, taking the deepest residue first. All normalized limits and degree-$2k$ substitutions now follow Secs.~\ref{sm:limits} and \ref{sm:matchings}, with the same per-evaluator quantifier. \hfill$\square$

\subsection{A noncommuting plane in SU(3)}
\label{sm:plane}
An explicit example extends beyond Lie subalgebras. In the upper $2\times2$ block take orthonormal Pauli generators $X,Y,Z$ with $[J_X,J_Y]=\kappa J_Z$ and cyclic relations, $\kappa>0$. Sum each outgoing color over $X,Y$ only, keeping the full beam sum. This plane is not closed under brackets. For this projected MHV weight at every fixed $N\ge2$, we prove the inequality and evaluator quantifier of Eq.~\eqref{eq:colorbound} with the threshold given below. In $\mathrm{SU}(3)$ this gives two rank-two projectors with different complexity.

On restriction to this $\mathfrak{su}(2)$ the ambient adjoint consists of a triplet, $2(N-2)$ doublets and singlets, by decomposing a traceless matrix into its four rectangular blocks. Singlets give zero. Use only pairs of labels apart from padding singletons at the start of both lists. With the beams at $0,\infty$, assign positive depths to every outgoing label. Section~\ref{sm:directions} still selects precisely the nonincreasing depth orders. A spectator at one is unnecessary because the beam sums already supply the end pairings.

\paragraph{Linear pair parameters.}
Let $\alpha,\beta$ be independent parameters for one pair. In Eq.~\eqref{eq:triplegluon} put $x=-\beta$, $y=\alpha$, multiply by $xy(y-x)/\kappa^4$ and give the second chain two successive singletons. After the ordered limit the pair tensor in each block is
\begin{equation}
 G(\alpha,\beta)=\frac{1}{\kappa^4}\sum_{a,b=X,Y}
 (\alpha J_bJ_a+\beta J_aJ_b)\otimes\overline{J_bJ_a}.
 \label{eq:plane_pair}
\end{equation}
Each named pair shares both labels across the two lists. Distinct pairs use disjoint labels. Take the limit first on the open set where every $xy(y-x)\ne0$. The normalized tensor network and its finite Taylor tuples are polynomial in the parameters. Only then set any of $x,y,y-x$ to zero by continuation of these polynomials. This avoids differentiating at a singular direction.

\paragraph{Triplet.}
Let $D=\operatorname{span}(X,Y)$ and $u_a=J_a Z/\kappa$. These two $u_a$ are an orthonormal basis of $D$. From skew symmetry and the cyclic brackets,
\[
 J_bJ_a=-\kappa^2(u_bu_a^t+\delta_{ab} ZZ^t).
\]
Thus each ordered pair, before summation, preserves $D$ and the $Z$ line. Let $P=\Omega_D\Omega_D^t/2$, $S$ be the swap and $K=S-P$. On $D\otimes D$ Eq.~\eqref{eq:plane_pair} gives $2\alpha P+\beta S$. On $Z\otimes Z$ it gives $2(\alpha+\beta)$. The beam pairings contain only these two sectors. No commutation along a chain is required, even when a named block appears at different positions in the two lists. The three types of blocks have the following parameters.
\[
\begin{array}{c|cc|c|c}
 D\otimes D &\alpha &\beta &Z\otimes Z & \text{doublet factor}\\ \hline
 P &1/2&0&1&1/8\\
 P+\xi K &(1-\xi)/2&\xi&1+\xi&(1-\xi)/8\\
 K &-1/2&1&1&-1/8
\end{array}
\]
Here $K\Omega_D=0$ and $K^2=I-P$, giving $\operatorname{Tr}K^{4l}=3$ for $l\ge1$. The integer calculation uses $2K$, with trace $3\cdot16^l$ at the same power (\leanref{Plane.cycleTrace}).

\paragraph{Doublets.}
Use $J_a=-i\kappa\sigma_a/2$ with the two off-diagonal Pauli matrices. Even products of the allowed generators are diagonal. Thus within this block the pair products commute on each individual chain and can be aligned inside the closed trace. The second chain contributes the adjoint of its matrix coefficients. The one-pair sum in that trace is
\[
 \frac{1}{\kappa^4}\sum_{a,b=X,Y}
  (\alpha J_bJ_a+\beta J_aJ_b)J_aJ_b
  =\frac{\alpha}{4}I_2.
\]
The $\beta$ terms for identical and distinct labels cancel. Clearing the pair denominator $16$ gives coefficients $4I_2,0$ (\leanref{Plane.doubletCap}). The trace and $2(N-2)$ copies give the prefactor $4(N-2)$.

\paragraph{Padding and subtraction.}
Let $E=2k^2+2k$, $p=n-2-6E\ge0$, and place the $p$ extra common singletons at the start of both chains. Divide each paired singleton by $\kappa^2$. In the triplet it sends $\Omega_D$ to $2Z\otimes Z$ and $Z\otimes Z$ to $\Omega_D$. Starting with $(1,1)$, the coefficients iterate by $(a,b)\mapsto(b,2a)$. In a doublet the invariant vector gains $1/2$ each time. On the two variable grids put $\xi=qY_{ij}$ and $qZ_{ij}$, respectively, with independent formal entries, and set
\[
 A_\pm=\prod_{i,j}(1\pm qY_{ij})(1\pm qZ_{ij}).
\]
Write $\mathcal C_D$ for the two-chain contraction with only the $D$ plane and its original end pairings. The normalized contraction with the full beam sums is exactly
\begin{equation}
 \mathcal C_{\rm full}=
 2^{\lfloor p/2\rfloor}\mathcal C_D+
 2^{\lceil p/2\rceil} A_+
 +4(N-2)\,2^{-p}8^{-3E} A_- .
 \label{eq:planetail}
\end{equation}
In the last term the $2k$ compulsory minus signs multiply to one. In general both explicit corrections contribute at degree $2k$. Subtract them and divide by $2^{\lfloor p/2\rfloor}$ before extracting the coefficient. This costs $O(n)$ operations before truncation. The affine substitutions preserve the degree bookkeeping of Sec.~\ref{sm:matchings}. By Eqs.~\eqref{eq:network} and \eqref{eq:colorperm}, after setting $Z_{ij}=1$ for all $i,j$,
\begin{equation}
 [q^{2k}]\mathcal C_D
 =2^{g-2E-(2k^2-2k)}\,3\cdot4\cdots(k+2)\,\Perm_k(Y).
 \label{eq:planemult}
\end{equation}
The rising product sums $3^{\#\mathrm{Cyc}(\tau)}$ over permutations $\tau$ by insertion of a new symbol. This proves the bound with $n\ge2+6(2k^2+2k)$. For a negative control let $N=3$, $k=2$, $p=0$ and $Y=\left(\begin{smallmatrix}2&3\\6&-9\end{smallmatrix}\right)$. Its permanent vanishes. Yet $[q^4]A_+=[q^4]A_-=-1845$, so extracting degree four without the two corrections would fail.

\paragraph{A second construction without subtraction.}
After the $p=n-6-6E$ common singletons, use four extra legs for
$G(0,1)$ and $G(1,-1)$ in that order on both chains. The first kills
the doublet invariant and the second kills $Z\otimes Z$. On the plane,
$S$ and $2P-S$ both fix $\Omega_D$. The filtered triplet therefore leaves
$2^{\lfloor p/2\rfloor}\mathcal C_D$ for either parity of $p$
(\leanref{Plane.filterAfterPadding}). Both constructions concern this
plane and its conjugates.
Section~\ref{sm:allspaces} treats arbitrary common subspaces with the same quadratic scaling.

\section{Arbitrary noncommuting color subspaces}\label{sm:allspaces}

\paragraph{Proposition~3 (commutation criterion).}
Fix $N$ and a real subspace $V$ of the compact color algebra. Sum the two beam colors without restriction and use the same orthogonal projector onto $V$ on every outgoing leg of an MHV tree. If $[V,V]=0$, Eq.~\eqref{eq:cartanweight} applies. If $[V,V]\ne0$, there are $b,C$ depending only on the embedding such that for $k\ge2$ and every $n\ge b k^2$ one has
\begin{equation}
 \underline L(\Perm_k)\ \le\ C (S_n+n)(2k+1)^2 .
 \label{eq:allspaces}
\end{equation}
The cost models and the per-evaluator, almost-everywhere quantifier are those of Sec.~\ref{sm:limits}. The construction uses one normalized, complexified angular family at the stated multiplicity. Section~\ref{sm:realbarrier} proves that even its identity block can be inaccessible as a limit of real events. Section~\ref{sm:physical} gives explicit constructions for special cases.

Collinear fusions give a fixed list of possibly nonorthogonal colors. A two-valent trace measures their metric and a four-valent trace gives a double bracket. The main issue is to build these traces and the inverse metric with a bounded number of labels per site. We prove stabilization of the joint angular images in two fixed finite-dimensional spaces, first for a pair of chains and then for an edge with two open color arguments. The lengths in the stabilization proof can grow. The physical network uses only fixed lengths chosen once for $V$.

Use the real compact bracket and skew-Hermitian matrices $J_x$ in unitary representations. Absorb common factors of $i$ into the scalar normalizations. The commuting case follows by simultaneous diagonalization. Assume noncommutation throughout the proof.

\subsection{Spectral separation and fixed bracket length}\label{sm:spectral}

Let $F(t)=\sum_\lambda\lambda^t C_\lambda$ have finitely many distinct positive bases
and vector coefficients. If it lies in a complex algebraic set at all
sufficiently large multiples of an integer $q\ge1$, it does so for every
real $t$. Indeed, substitute $F$ into a defining polynomial and group
equal products of bases. Taking $q$th powers preserves distinctness.
On this progression each geometric term is determined by as many
consecutive samples of the sum as there are terms
(\leanref{Interpolation.determine}). To isolate one term, apply the
forward shift minus each other base in turn. The surviving multiplier
is a product of nonzero differences. Thus vanishing on the progression
forces every grouped coefficient to vanish.

\paragraph{Peripheral eigenvectors.}
Suppose a finite family of skew-Hermitian matrices $J_a$ acts irreducibly on a complex space and at least one $J_a$ is nonzero. Identify $u\otimes\bar v$ with $uv^\dagger$ and use the Hilbert--Schmidt product. Set
\begin{equation}
 T(X)=\sum_a J_a X J_a^\dagger .
 \label{eq:positive-transfer}
\end{equation}
This is self-adjoint. Its norm $\rho>0$ is an eigenvalue with positive definite eigenmatrix $H$. Indeed, extremal eigenmatrices can be chosen Hermitian. In an eigenbasis of a Hermitian $X$, $|\langle X,T X\rangle|\le\langle |X|,T|X|\rangle$ holds term by term. The kernel of a positive eigenmatrix is invariant under all the generators.

Allow two such families indexed by $i,j$ with common label set. Write
\[
 L_{ia}=\rho_i^{-1/2}H_i^{-1/2}J_{ia}H_i^{1/2},\qquad
 \Psi_{ij}(X)=\sum_a L_{ia}X L_{ja}^\dagger .
\]
The diagonal maps are unital and their adjoints fix $H_i^2$. The rectangular map is similar to $X\mapsto\sum_aJ_{ia}XJ_{ja}^\dagger/\sqrt{\rho_i\rho_j}$, which is self-adjoint. For an eigenvector with eigenvalue $\lambda$,
\[
 0\preceq\sum_a(L_{ia}X-\lambda X L_{ja})(L_{ia}X-\lambda X L_{ja})^\dagger
 =\Psi_{ii}(XX^\dagger)-|\lambda|^2 XX^\dagger .
\]
Taking the trace against $H_i^2$ proves $|\lambda|\le1$. Equality forces every summand to vanish. Thus $H_i^{1/2}XH_j^{-1/2}$ intertwines the normalized families up to a common sign. Any nonzero such intertwiner is invertible by irreducibility.

In a diagonal block the positive peripheral eigenvalue is simple by Schur's lemma. The only possible other peripheral eigenvalue is $-\rho$, also simple. It occurs exactly when a unitary involution $D$ anticommutes with every $J_a$. Indeed for an anticommuting intertwiner $B$, both $B^\dagger B$ and $B^2$ are scalar, so a scalar normalization suffices. Uniqueness gives $DH=HD$. The two peripheral eigenmatrices $H,DH$ are orthogonal. Thus the restrictions of $H$ to the two eigenspaces of $D$ have equal Hilbert--Schmidt norm. With one sector in the simple-periphery case and two otherwise, let $H_j$ be the positive restrictions normalized separately to norm one. Use sector indices modulo $h=1$ or $2$. The peripheral part of $T^{2L+e}/\rho^{2L+e}$ is
\begin{equation}
 E_e=\sum_{j\bmod h}|H_{j+e}\rangle\langle H_j| .
 \label{eq:periodiccap}
\end{equation}
Each matrix is extended by zero off its sector. Each generator shifts the sector by one modulo $h$.

Let $\mathfrak h$ be the compact algebra generated by an orthonormal basis $v_a$ of $V$. Write its derived algebra as a sum of compact simple ideals. Project $v_a$ to the $i$th ideal as $x_{ia}$. Group two ideals together precisely when a real Lie isomorphism $F_j$ and a real $c_j\ne0$ identify all their projected generators, $x_{ja}=c_j F_j x_{ia}$. In each class take one representative $i$ and set $c_i=1,F_i=I$. Use the negative Killing metric on the representatives. If a representative admits an automorphism $\theta_i$ sending every $x_{ia}$ to $-x_{ia}$, it is unique and involutive since the $x_{ia}$ generate. Define $D_i(l)$ to be its $(-1)^l$ eigenspace, or the whole ideal if there is no such automorphism.

\paragraph{Homogeneous support lemma.}
Let $W_l$ be the span of the outputs of the \emph{one} right-nested bracket on $l$ independent basis labels, $[v_{a_1},[v_{a_2},\ldots,v_{a_l}]\cdots]$. For every sufficiently large $l$,
\begin{equation}
 W_l=\bigoplus_{\rm classes\ i}
 \left\{(c_j^lF_j z)_{j\ {\rm in\ class}\ i}\,:\ z\in D_i(l)\right\}.
 \label{eq:wordspace}
\end{equation}
The center drops out for $l\ge2$. For example the graph $(x,2x)$ inside two copies of $\mathfrak{su}(2)$ generates their direct sum, yet every degree gives just $(x,2^l x)$.

\paragraph{Proof.}
Work first on the representatives. Let $x_a=(x_{ia})_i$, $K_a=\bigoplus_i\operatorname{ad}x_{ia}$, and $M_1=\sum_a x_a x_a^t$. The covariance $M_l$ of the output list satisfies $M_{l+1}=\sum_a K_a M_l K_a^t$. The image is exactly the desired real span. Each complexified adjoint family is irreducible by simplicity. Apply the preceding spectral argument to it, rescaling the $ij$ block of $M_l$ by $(\rho_i\rho_j)^{-(l-1)/2}$. Between distinct representatives no peripheral intertwiner exists. Indeed its conjugation would identify the real Lie algebras generated by the adjoint matrices and send each generator to a common signed multiple of its partner. Faithfulness of the adjoint would place them in the same class. In a diagonal block an anticommuting intertwiner likewise induces exactly the stated automorphism, represented on that block by $\theta_i$.

With $H_i$ the full positive eigenmatrix in that block, the normalized diagonal covariance tends along each parity to
\[
 \frac{\Tr(H_i M_{1,ii})}{\Tr(H_i^2)}
 \begin{cases}
 H_i,&\text{without an involution},\\
 H_i(I+(-1)^l\theta_i),&\text{with an involution}.
 \end{cases}
\]
Here $\theta_i M_{1,ii}=-M_{1,ii}$ in the second case. The coefficient is positive. The normalized covariance has range contained in the stated spaces at every step, and the limit is positive definite there. Hence finite large lengths already attain that range. Scaling back and restoring the grouped copies proves Eq.~\eqref{eq:wordspace}. This argument uses the limit for a rank assertion at fixed $V$ only.

\paragraph{Choice of the physical word.}
For a large even $l$ write $\mathfrak k_i=D_i(l)$. If any $\mathfrak k_i$ is nonabelian, take as a new label the bracket of two independent length-$l$ words. Its abstract space $U$ is the sum of the simple factors of all $[\mathfrak k_i,\mathfrak k_i]$. The actual label is the image under $\iota$ which sends a representative vector into its copies with scales $a_j=c_j^{2l}$. This follows by bilinearity and the independent spans in Eq.~\eqref{eq:wordspace}. Call this the even case.

If every $\mathfrak k_i$ is abelian, each representative has a decomposition $\mathfrak g=\mathfrak k\oplus\mathfrak p$ into the two eigenspaces. Decompose $\mathfrak p$ into orthogonal irreducible real $\mathfrak k$-modules, of dimension one or two since the commuting actions are skew. Different modules bracket to zero by invariance of the metric and $[\mathfrak p,\mathfrak p]\subseteq\mathfrak k$. Each module together with its self-brackets is then an ideal by Jacobi. Simplicity forces a single two-dimensional module and a one-dimensional $\mathfrak k=[\mathfrak p,\mathfrak p]$. This is the compact $\mathfrak{su}(2)$ plane. Use one sufficiently long odd word instead. Now $U$ is a sum of those planes and $a_j=c_j^l$ with this odd length. Call this the plane case.

In either case denote the fixed word length by $b_0$, and write its output list as $\iota f_\nu$ with $\nu$ a tuple of $b_0$ physical indices. On the abstract space
\[
 M=\sum_\nu f_\nu f_\nu^t\succ0.
\]
No independent choice of the components of $f_\nu$ is assumed.

\subsection{Fixed-length blocks for separating traces}
\label{sm:fixedcaps}
For a generic list of directions $z$ and matrices $A_i$ let
\[
 L_s(z;A)=\sum_{\pi\in S_s}
 \frac{A_{\pi_s}\cdots A_{\pi_1}}
 {z_{\pi_1}\prod_{i>1}(z_{\pi_i}-z_{\pi_{i-1}})},\qquad L_0=I .
\]
This is the open ordered product of Sec.~\ref{sm:directions}. The two beams supply its open indices. First remove momentum scales at generic angles. The two lists $z,w$ in the rational kernel are then independent. A consecutive segment at one positive depth gives exactly $L_s$ on its labels, since differences across distinct depths retain only the shallower direction. Two successive segments can be used in either order by choosing depths. Equivalently, scaling all directions of a first group of $r$ labels by $\epsilon$ and multiplying by $\epsilon^r$ retains just orders beginning with that group. The limit factors into two such products. This argument applies independently on each list, allowing empty segments on one side.

For $i\ne j$ the open identity is
\[
 \left.(z_i-z_j)L_s\right|_{z_i=z_j}
   =L_{\widehat i}(X_j\gets [X_i,X_j]),\qquad X_i=A_i.
\]
Only adjacent orders survive. In the order $j,i$ the numerator contains $X_iX_j$, and the reversed order subtracts $X_jX_i$. At $z_i=0$ the residue is $L_{\widehat i}X_i$. These are matrix identities for arbitrary slots, before any trace. They apply inside the edge construction as well as to the whole chain. Use the same orientation on both lists for each shared bracket tree.

Keep every irreducible beam block $R$ of Eq.~\eqref{eq:blocks8} with $J_{\iota U}\ne0$. Other blocks vanish as soon as the fixed color words are fused. At least one is kept by faithfulness. In each block apply Sec.~\ref{sm:spectral} to the original $J_{v_a}$, irreducible because $V$ generates $\mathfrak h$. Write
\[
 W_R=\bigoplus_{j\bmod h_R}\operatorname{End}(R_j).
\]
Any equal-length pair of products preserves $W_R$ since each generator shifts its sector by one. The space $W_R$ contains both beam vectors $I_R$. Its use avoids a rank defect on pairs of \emph{different} parity.

\paragraph{One joint angular family.}
For $m\ge0$ put $s=4m$. Let $X_m$ be the complex Zariski closure of the following tuples in the fixed space $\prod_R\operatorname{End}(W_R)$:
\begin{equation}
 \left(
 \left.\lambda\rho_R^{-s}\sum_{\bf a}
 L_s(z;J_{v_{\bf a}})\otimes L_s^\#(w;J_{v_{\bf a}})
 \right|_{W_R}
 \right)_R .
 \label{eq:jointclosure}
\end{equation}
In $L_s^\#$ conjugate only the matrix coefficients. The sum pairs each physical color exactly once between the two lists. The two sets of angles and the scalar $\lambda$ are common to \emph{all} blocks. The indicated powers of $\rho_R$ normalize the coordinates for this proof only. We restore them in the contraction. Each $X_m$ is irreducible as the closure of a rational image of a nonempty open subset of affine space. Concatenation gives
$X_m X_l\subseteq X_{m+l}$, by the depth argument and polynomiality of matrix multiplication. This family uses no sums of separately chosen angular evaluations.

\paragraph{Crossing gives an invertible limit.}
Write $E_R=E_0$ of Eq.~\eqref{eq:periodiccap}. Distinct singleton depths in the same order on both lists give $(T_R/\rho_R)^{4m}$ in the joint family, tending to $E_R$. For a second specialization take two disjoint groups of $2m$ singletons. Order them $AB$ and $BA$, keeping the internal orders. Denote the normalized tuple by $C_m\in X_m$. Each group before crossing tends to $E_R$ on the full pair space. Even group lengths keep both indices in their original sectors. For inputs in $W_R$ all intermediate indices of the crossing therefore stay in that sector. Its limit is
\begin{equation}
 C_m\longrightarrow B_*=
 \left(\left.\sum_j H_j^2\otimes\overline{H_j^2}\right|_{W_R}\right)_R
 \succ0 .
 \label{eq:crosslimit}
\end{equation}
Indeed in a basis diagonalizing the $H_j$, write $E_{xy,uv}=\delta_{xy}\delta_{uv} h_x h_u$ within one sector, zero otherwise. Then
$\sum_{x,y} E_{x b',a y} E_{a' y,x b}=
\delta_{a'a}\delta_{b'b}h_a^2h_b^2$
for $a,b$ in the same sector. Each $C_m$ is invertible on the specified spaces for all sufficiently large $m$. Neither $T_R$ nor the early crossings need be invertible.

\paragraph{Stabilization lemma.}
Suppose nonempty irreducible closed matrix sets $X_m$ in a fixed finite-dimensional matrix algebra satisfy $X_m X_l\subseteq X_{m+l}$ and contain $C_m\to B_*$ with $B_*$ invertible. Then $X_m$ is constant for all sufficiently large $m$.

Choose $L$ so that $C_l$ is invertible for $l\ge L$ and $k_0$ so that
$X_{k_0}$ has maximal dimension, possible by the ambient bound.
For $l\ge L$ the closed irreducible translate
$X_{k_0}C_l\subseteq X_{k_0+l}$ has maximal dimension, hence equals
$X_{k_0+l}$ by irreducibility. All $X_m$ with $m\ge k_0+L$ now have
maximal dimension, so
\begin{equation}
 X_{m+1}C_l=X_{m+l+1}=X_m C_{l+1}.
 \label{eq:translate}
\end{equation}
Thus for $x\in X_m$ we have $xC_{l+1}C_l^{-1}\in X_{m+1}$. The
ratio tends to the identity. Closedness gives inclusion, and equal
dimension gives equality. These dimension, translation and limit laws
yield stabilization (\leanref{Stabilization.stabilizes}). A single
equality of consecutive dimensions would not suffice. For example,
$X_m$ may equal $\mathbb C I$ up to any chosen length and the entire
matrix algebra thereafter, with $C_m=I$ throughout.

\paragraph{Identity and trace.}
Concatenation makes the common late value $X$ closed under multiplication. The two convergent sequences above lie eventually in this one closed set, so $B_*,E=(E_R)_R\in X$ (\leanref{Stabilization.fixedLimit}). All positive integer powers of $B_*$ lie in $X$. In an eigenbasis every polynomial evaluated on $B_*^t$ is a finite sum of positive-base exponentials in $t$. If it vanishes at all positive integers, it vanishes for all real $t$ by Sec.~\ref{sm:spectral}. Thus $I,B_*^{-1/4}\in X$, and
\begin{equation}
 P=B_*^{-1/4} E B_*^{-1/4}
   =\left(\sum_{j\bmod h_R}|I_j\rangle\langle I_j|\right)_R\in X .
 \label{eq:fixedcap}
\end{equation}
Here $I_j$ is the identity on $R_j$ extended by zero. In fact the two sides of each dyad in $B_*^t E B_*^t$ contain $H_j^{4t+1}$ on that sector. Fix one physical length $\ell=4m$ in the stable range. At this length we have the simultaneous identity and the unnormalized trace pairing, each with the actual block multiplier $\rho_R^\ell$. They are points of the closure of \emph{single} angular blocks of that length. The inverse fourth power is not an extra operation on scattering data.

\subsection{Trace pairings and the inverse metric}\label{sm:metric}

Write $A_x=J_{\iota x}$ on a fixed block $R$ and use the following two vertex tensors in sector $j$:
\begin{align}
 g(x,y)&=-\tfrac12\Tr_j\{A_x,A_y\},\notag\\
 Q(a,b,x,y)&=-\tfrac12\Tr_j\{[A_b,[A_a,A_x]],A_y\}.
 \label{eq:traces4}
\end{align}
Braces denote an anticommutator. Each argument will be one $f_\nu$. We can also use $\alpha Q(a,b,x,y)+\beta Q(b,a,x,y)$ with independent coefficients at each four-valent vertex.

\paragraph{Realization in the complex angular family.}
First fuse every effective edge on both sides in its fixed bracket tree at distinct generic centers. Use the open residues of Sec.~\ref{sm:fixedcaps}. At a four-valent vertex place $x,a,b$ at $z,z+\tau r,z+\tau s$ in that copy. Only orders with the triple contiguous survive at leading order. Grouping their six numerators, the coefficient of $\tau^{-2}$ is
\[
 \frac{[[x,a],b]}{rs}+\frac{[x,[b,a]]}{s(r-s)}
 =\frac{[[x,a],b]}{r(s-r)}+\frac{[[x,b],a]}{s(r-s)} .
\]
This is the triple bracket on the actual colors, before any projection. Multiplication by $rs(s-r)$ gives weights $\alpha=s,\ \beta=-r$. At the next limit give the remaining root and $y$ the same depth and slopes $(1,-1)$ in Eq.~\eqref{eq:triplegluon}. Both coefficients are $-1/2$. The two-valent vertex uses only this last step. Specialize $r=0$, $s=0$ or $r=s$ only on the resulting normalized polynomial, after all generic residues. The other angular list uses the same physical labels in its own prescribed order. This realizes the tensors without expanding a sum over local choices.

\paragraph{Evaluation on the abstract factors.}
Write $U=\bigoplus_i U_i$ for the abstract simple algebras or planes in Sec.~\ref{sm:spectral}. In their invariant metrics, for some coefficients $\gamma_i,\delta_i$ depending on $R,j$,
\begin{equation}
 g(x,y)=\sum_i\gamma_i\langle x_i,y_i\rangle,\qquad
 Q(a,b,x,y)=\sum_i\delta_i
 \langle[b_i,[a_i,x_i]],y_i\rangle .
 \label{eq:metricfactors}
\end{equation}
In the plane case the inner bracket can leave the plane, and the outer bracket returns to it. For each factor either both coefficients vanish or both are strictly positive.

To prove this in the even case, sector $j$ is preserved by all $A_x$. For any simple factor, repeated brackets of its scaled diagonal images span the images with weights $(a_l^q)_l$ for every $q\ge1$, by perfectness. A Vandermonde matrix separates the diagonals with distinct nonzero scales. Each such diagonal therefore acts on the sector. The diagonal copies commute with each other, and the trace form on commuting perfect ideals has zero cross terms by invariance. On each diagonal it is a nonnegative multiple $w_l$ of the chosen invariant metric, positive for a nonzero action. With equal scales grouped this gives
\begin{equation}
 \gamma_i=\sum_l w_l a_l^2,\qquad \delta_i=\sum_l w_l a_l^4 .
 \label{eq:scalepowers}
\end{equation}
For the plane case the same calculation holds on the full $R$, using the full simple ideals. If $h_R=2$, both entries in each anticommutator in Eq.~\eqref{eq:traces4} exchange the two sectors. For any two such matrices $B,C$, cyclicity between rectangular blocks gives $\Tr_j(BC+CB)=\Tr_R(BC)$. Hence use half the full trace weights in Eq.~\eqref{eq:scalepowers}. This symmetrization matters even for a single spin doublet. The unsymmetrized partial trace can be complex and singular.

For each $R,j$ call a factor active if its weights are positive. Some sector of every retained $R$ has an active factor since $J_{\iota U}\ne0$. Wholly inactive sectors drop out once a trace of a four-valent vertex is taken. In each remaining sector let $P_+$ project onto the active coordinates. Write
\[
 g=P_+^t g_+ P_+,\qquad M_+=P_+MP_+^t,\qquad
 C=g_+^{1/2}M_+g_+^{1/2}\succ0 .
\]
Both $g_+$ and $M_+$ are positive definite. They need not commute. Each four-valent vertex factors through $P_+$ at every end.

\paragraph{Two open color arguments.}
Put all four-valent vertices on the first product. Each edge will be a separate segment with two external arguments $x,y$ on the second product. These are the other occurrences of the fused labels at the two incident half-edges. No physical color is fixed. For $s$ fresh shared physical labels define
\[
 K_{s,Rj}(x,y)=\rho_R^{-s}
 \left\langle I_j\left|
 \sum_{\bf a} L_s(z;J_{v_{\bf a}})
 \otimes L_{s+2}^{\#}(w;J_{v_{\bf a}},A_x,A_y)
 \right|I_j\right\rangle .
\]
The two extra matrices are indexed separately in the second angular list. Use even $s$, so each list returns to its own sector. Each external argument costs $b_0$ physical labels shared with the first product. For $s$ a positive multiple of $\ell$ define
\begin{equation}
 Z_s=\overline{\left\{\left(\lambda P_+ M K_{s,Rj} M P_+^t\right)_{R,j}
                    \right\}}^{\,\mathrm{Zar}} .
 \label{eq:openedge}
\end{equation}
Both angular lists and the scalar are shared as in Eq.~\eqref{eq:jointclosure}. Both copies of $M$ come from summing the external tuples $\nu$ in Sec.~\ref{sm:spectral}. Insert the full covariances \emph{before} projecting. A generic ordering can temporarily move an open argument to a different sector.

Each $Z_s$ is irreducible in a fixed finite-dimensional space. Include only sectors with an active factor. A first group of $\ell$ new shared labels can supply the normalized identity from Sec.~\ref{sm:fixedcaps} on the incoming $I_j$. The factors of $\rho_R$ cancel, giving $Z_s\subseteq Z_{s+\ell}$. This sequence stabilizes since each proper inclusion raises the dimension. Let $Z$ be its common late value, and fix one length $s_*$ there.

\paragraph{A path in the fixed closure.}
Take $2u+1$ bivalent vertices in succession, alternating between lists, starting and ending on the second. The first and last open slots are $x,y$. The $2u$ internal effective labels each consume $b_0$ shared physical labels. Between consecutive vertices insert $P$ of length $\ell$. This gives an allowed specialization with $s=2u(b_0+\ell)$. The ends are already paired with $I_j$ in $K_{s,Rj}$. The internal separators use independent lists of fresh labels. After fusion each cut is in $W_R$ by even parity of each bivalent segment. With the remaining parameters fixed, the contraction is polynomial in these separators, so one can substitute their closure points one at a time. For all sufficiently large positive multiples $u$ of $\ell$, $s$ is in the stable range. Therefore $Z$ contains the tuple with components
\begin{align}
 &\rho_R^{-2ub_0} P_+ M(gM)^{2u+1}P_+^t \notag\\
 &\hspace{6mm}=\rho_R^{-2ub_0}g_+^{-1/2}C^{2u+2}g_+^{-1/2}.
 \label{eq:edgepower}
\end{align}
Indeed the $2u$ trace pairings restore $\rho_R^{2u\ell}$. Every internal label gives one covariance. Inserting $g=P_+^t g_+P_+$ proves the compression in this particular path. The second list conjugates the matrix coefficients, which leaves the real symmetrized trace $g$ unchanged. No inverse of a singular metric occurs.

Evaluate any polynomial vanishing on $Z$ on the tuple in Eq.~\eqref{eq:edgepower}. The result is a finite exponential sum in $u$ with positive bases. Restriction to sufficiently large multiples of $\ell$ preserves distinct bases after grouping. The sum thus vanishes at $u=-1$ as well. We obtain the simultaneous fixed-length realization
\begin{equation}
       \left(\rho_R^{2b_0}g_+^{-1}\right)_{R,j}\in Z_{s_*}.
 \label{eq:fixedinverse}
\end{equation}
The physical segment restores a further $\rho_R^{s_*}$. The long paths were used only to prove membership at $s_*$. They do not occur in the final network.

\paragraph{Restoring the beam sums.}
Take a connected closed graph of $m>0$ four-valent vertices and $2m$ edges. Use one segment per vertex and one per edge. Insert the length-$\ell$ trace pairing before, between and after the $3m$ segments. Prepend $p$ common singleton labels in the same order, where
\begin{equation}
 p=n-2-(3m+1)\ell-2m(s_*+2b_0)\ge0 .
 \label{eq:legaccount}
\end{equation}
The count uses each physical label once. In particular the $4m$ external color slots at the edge segments share the tuples at the four-valent vertices. If $\mathcal G_{Rj}$ denotes the graph with the four-valent traces and inverse metrics, the result including both beam sums is
\begin{equation}
 \sum_R m_R\,\rho_R^{n-2-p}
   \sum_{j\ {\rm active}}(\dim R_j)\,
   \Tr_j\!\left(T_R^p(I_R)\right)\,\mathcal G_{Rj}.
 \label{eq:traceformula}
\end{equation}
Each separator splits the two adjacent segments at the same $j$ by Eq.~\eqref{eq:fixedcap}. The last separator supplies $\dim R_j$ and the first supplies the prefix trace. The generators have no common kernel in a retained irreducible block. Thus $T_R$ takes positive definite matrices to positive definite matrices by Eq.~\eqref{eq:positive-transfer}. Every endpoint weight is positive, also for odd $p$ and for $p=0$.

By Eq.~\eqref{eq:metricfactors} all four legs at a vertex now belong to one factor and the inverse metric propagates that factor along every edge. Connectivity forces a single factor on the graph. In orthonormal coordinates its tensor at a vertex is
\begin{equation}
 \frac{\delta_i}{\gamma_i^2}
 \langle y,(\alpha J_b J_a+\beta J_a J_b)x\rangle,
 \qquad J_a x=[a,x]
 \label{eq:virtualgate}
\end{equation}
with the adjoint action in the abstract simple algebra, including the ambient $\mathfrak{su}(2)$ in the plane case. The power $\gamma_i^{-2}$ accounts for half of each of the four incident edges. Thus every active factor has a strictly positive overall multiplier. No bracket closure of $\iota U$ was used.

\subsection{The connected graph and its cost}\label{sm:connected}

Join two vertices of Eq.~\eqref{eq:virtualgate} along $a,b$, using weights $(1,0)$ at the second. Apart from the positive factors just found the open tensor is
\[
 \sum_{a,b}(\alpha J_bJ_a+\beta J_aJ_b)\otimes J_bJ_a .
\]
We call the two pairs of free indices its input and output pairs. Both vertices are on the first physical list. The second physical list implements the intervening metrics.

In the plane case this tensor is $\kappa_i^4(2\alpha P+\beta S)$ on the plane squared by Sec.~\ref{sm:plane}. Only plane coordinates occur on the external edges. One such vertex pair therefore suffices for $P$, $P+\xi K$ and $K=S-P$, up to the same scalar. Here $\Tr K^{4l}=3$ for $l\ge1$.

In the simple case let $c_i$ be the adjoint Casimir in the chosen metric and $T_i=\sum_a J_a\otimes J_a$. Put $D_i=T_i/c_i$. By Sec.~\ref{sm:tensors} the pair gives $c_i^2[(\alpha+\beta)D_i^2-(\beta/2)D_i]$. Thus the same parameters implement any linear form in $X=D_i^2,Y=D_i$ for every factor, with positive scale $c_i^2$. The eigenvalue $1$ of $D_i$ is simple, with projector $P_i$ onto the normalized identity. Form the union of the nodes $1/\lambda$ over all nonzero eigenvalues of all $D_i$. If it has $a+1$ elements, let $p$ have value one at 1 and zero at the other nodes, with degree $a$. There is another node since $\Tr D_i=0$. As in Eq.~\eqref{eq:homgate},
\[
 X^a\big[p(Y/X)+\xi(1-p(Y/X))\big]=P_i+\xi K_i,\qquad
 K_i=D_i^{2a}-P_i .
\]
Read the left side as a homogeneous polynomial, including on the common kernel. It factors into $a$ linear forms, implemented by joining successive pairs of vertices. At $\xi=0$ the roots are simple. For $K_i$ alone factor the coefficient of $\xi$ as a homogeneous polynomial of the same degree. All factors use the same graph. Here $K_i$ is real symmetric, nonzero, kills the identity and commutes with the swap. Each $\Tr K_i^{4l}$ is strictly positive.

Use these tensors directly in the sum on the right of Eq.~\eqref{eq:network}, omitting its external scalar. At every site join one input to the other input of its row successor and one output to the other output of its column successor. This is a closed four-valent graph before inserting the edge segments of Sec.~\ref{sm:metric}. Each site is internally connected, and the incidence graph in Eq.~\eqref{eq:grid} is connected. Consequently the scale in Eq.~\eqref{eq:virtualgate} is common to all assignments within a factor. There are $m=O_V(k^2)$ four-valent vertices.

Section~\ref{sm:matchings} now applies. Unchosen edges give positive dimension factors. At degree $2k$ the chosen edges are the two matchings. With the second variable grid specialized to ones, the coefficient for each factor is a positive scalar times
\[
 \sum_{\pi,\sigma\in S_k}\prod_i Y_{i,\pi(i)}
 \prod_{\zeta\in{\rm Cyc}(\sigma^{-1}\pi)}\Tr K^{4|\zeta|}
   =\left(\sum_{\tau\in S_k}\prod_{\zeta\in{\rm Cyc}(\tau)}\Tr K^{4|\zeta|}\right)\Perm_k(Y).
\]
Equation~\eqref{eq:traceformula} and Eq.~\eqref{eq:scalepowers} give positive coefficients in every nonvanishing sector. At least one survives. Division by the resulting fixed scalar recovers the permanent.

\paragraph{Leg count.}
Let $a=1$ for planes and take $a$ from the construction above otherwise. The grid has $2k(k+1)$ sites, each using $a$ pairs of vertices. Thus $m=4a k(k+1)$. Equation~\eqref{eq:legaccount} works for every
\begin{equation}
 n\ge 2+\ell+4a(3\ell+2s_*+4b_0) k(k+1).
 \label{eq:fixedthreshold}
\end{equation}
All four integers $a,\ell,s_*,b_0$ are fixed before $k$ is chosen. The proof gives no practical estimate of the first stable length. For algebraic input data one can in principle search directly for simultaneous membership of $I,P$ and of the target in Eq.~\eqref{eq:fixedinverse}. At each trial length eliminate the source coordinates of the rational graph after adjoining an inverse for the product of its denominators. The output equations test membership in the image closure. The existence proof guarantees eventual success.

\paragraph{One joint family at multiplicity $n$.}
Strip scales at generic angles as in Sec.~\ref{sm:directions}. Use $0,\infty$ for the two summed beams, with no spectator at 1. A rank drop of the momentum matrix at a later limit is immaterial. The bound has already passed to the rational angular function by Sec.~\ref{sm:limits}. The two lists now have one independent coordinate each per outgoing label.

Use disjoint sets of fresh labels for all separator and edge interiors. On the first list a fused half-edge is in its vertex segment, on the second in its edge segment. The color sum equates the labels, without equating the directions. Group the segments in a common order with an empty side allowed. The singleton prefix, separators, vertices and edges all preserve $W_R$ at their cuts. Indeed the prefix advances both sectors together, a vertex has $4b_0$ letters on one side, and an edge has $s_*$ and $s_*+2b_0$ letters. Discarded representations vanish by the fused vertices. Thus the restricted matrices suffice even before specializing the separators.

Within each list assign independent generic local coordinates, scaled by the distinct depths of the segments. Work backwards from this prescription to open the triple collisions and the shared bracket trees. Forward, first take the bracket residues at disjoint centers, then the triple residues, then the depth limit. At each level disjoint collisions use one common small parameter because all other differences are units at generic centers. This realizes a dense set in the product over \emph{occurrences} of the angular domains. Within each occurrence all representations use the same data. Each allowed scalar multiplies the entire expression, and all such scalars combine into a single prefactor.

\paragraph{A shared coefficient tuple.}
Set $D=2k$. The bracket trees have bounded height. At each level opening and normalizing all collisions costs $O_V(n)$ gates. Generate the depth powers consecutively once and multiply the required powers once per label, also for the normalization. The sum of the rational preprocessing costs is $O_V(n)$ even when the total pole order is quadratic in $n$.

Use Sec.~\ref{sm:limits} with a single shared tuple through order $D$. For each limit first work at generic Taylor centers, then extend the bound to all regular centers of the resulting function. Reversing these operations fails even for $x/(x+t)$ at $x=0$. Its rational limit is one but the value is zero there for $t\ne0$. In particular impose exceptional slopes only on the normalized vertex polynomials. The simple-root series in Sec.~\ref{sm:matchings} use fixed coefficients and $O_V(n(D+1)^2)$ operations. Retain both variable grids until the final specialization. Entry $j$ is homogeneous of degree $j$ in their variables. For fixed $n,k$ the tuple lies in the closed coefficient set $\mathcal C_S$ of Sec.~\ref{sm:limits} with
\[
 S=O_V((S_n+n)(D+1)^2).
\]
This is a border bound on a single computation of the entire tuple. As in Sec.~\ref{sm:recovery}, constructibility follows by fixing one of finitely many circuit shapes and enforcing the output weights by polynomial equations in its constants.

\paragraph{Two closed preimages.}
Let $a$ list the $3m+1$ separator tuples and $r$ the $2m$ raw edge
segments with open slots. Write $F(a,r)$ for the coefficient tuple after
contracting all vertex and prefix data and restoring the powers of
$\rho_R$. The preimage of $\mathcal C_S$ under this polynomial map is
closed. First extend from the dense open angular domain to all regular
choices. Then fix all but one argument at a time. Each section is closed,
so the bound extends from a product of images to the product of their
closures (\leanref{Simultaneous.finiteProduct}).

Write $a_P$ for the list of trace pairings. For each regular raw list $r$, apply this fact to $a$ to obtain $F(a_P,r)\in\mathcal C_S$. Only now do the sectors separate and the inactive ones vanish. In every remaining sector the two incident vertices factor through $P_+$. Summing both external labels therefore gives an exact polynomial factorization
\[
 F(a_P,r)=G\big((\pi(r_e))_{e=1}^{2m}\big),
 \quad
 \pi(r_e)=\big(P_+ M K_{s_*,Rj} M P_+^t\big)_{R,j},
\]
with each edge scalar absorbed into its raw data. Now apply the same
argument to $G$ on the projected edge images to substitute
Eq.~\eqref{eq:fixedinverse} at every edge. The closed sections and the
displayed factorization let both substitutions preserve the same
$\mathcal C_S$ (\leanref{Simultaneous.twoStage}). No discarded entry
needs to converge. Neither polynomial map is evaluated as a separate
circuit.

Taking the degree-$2k$ entry, setting the second grid to ones and dividing by the nonzero scalar in the graph contraction proves Eq.~\eqref{eq:allspaces}, with the same per-evaluator quantifier as Sec.~\ref{sm:limits}. The reduction uses arbitrary constants and border size. It does not specify regular angles realizing the closure points exactly or give a conditioning or bit-cost bound. \hfill$\square$

\paragraph{A second construction of an edge.}
After fixing $\ell$ one can bound the number of smaller pieces needed for an inverse metric up to a positive scalar. Use a segment with open arguments $x,y$ as in Sec.~\ref{sm:metric} and $s=2b_0+2\ell$ internal labels. Allow arbitrary angles. Fuse two internal effective labels $a,b$ and use two internal separators to make three bivalent traces. Put the middle pair $(a,b)$ on the first list. On the second list use either $(x,a),(b,y)$ or $(x,y),(a,b)$. The first choice gives a path. The second closes two edges into a loop.

\begin{center}
\begin{tikzpicture}[x=1cm,y=1cm,
  vtx/.style={draw,circle,inner sep=1.6pt,minimum size=15pt,fill=white},
  first/.style={vtx,fill=black!14},every node/.style={font=\small}]
 \node at (2.6,0.7) {Path};
 \node at (9.8,0.7) {Path and loop};
 \draw (0,0) node[left] {$x$} -- (5.2,0) node[right] {$y$};
 \node[vtx] at (0.85,0) {$g$};
 \node[first] at (2.6,0) {$g$};
 \node[vtx] at (4.35,0) {$g$};
 \node at (1.73,0.27) {$M$};
 \node at (3.47,0.27) {$M$};
 \draw (7.0,0) node[left] {$x$} -- (9.15,0) node[right] {$y$};
 \node[vtx] at (8.08,0) {$g$};
 \draw (10.45,0) to[bend left=40] (12.38,0) to[bend left=40] (10.45,0);
 \node[first] at (10.45,0) {$g$};
 \node[vtx] at (12.38,0) {$g$};
 \node[fill=white,inner sep=.6pt] at (11.42,0.41) {$M$};
 \node[fill=white,inner sep=.6pt] at (11.42,-0.41) {$M$};
 \node at (2.6,-0.88) {$g M g M g$};
 \node at (9.8,-0.88) {$g\,\operatorname{Tr}(C^2)$};
\end{tikzpicture}
\par\small The shaded vertex lies on the first product. White vertices lie on the second. External covariances and common separator scalars are omitted.
\end{center}
For this construction omit $\rho_R^{-s}$ in $K_{s,Rj}$, writing $K^{\rm raw}$, and use coordinates
\[
 F=g_+^{1/2}P_+ M K^{\rm raw} M P_+^t g_+^{1/2}.
\]
One bivalent trace on the first list between consecutive segments contracts them by ordinary multiplication in these coordinates, since $P_+^tg_+P_+=g$. As throughout, separate successive segments by external copies of $P$, with positive block factors accounted for separately. The two choices above have internal forms $\rho_R^{2\ell}gMgMg$ and $\rho_R^{2\ell}\Tr(C^2)g$. In $F$ coordinates the joint tuples are
\[
 A=(\rho_R^{2\ell} C^4)_{R,j},\qquad
 B=(\rho_R^{2\ell}\Tr(C^2) C^2)_{R,j}.
\]
Both are invertible and belong to one irreducible closure $Y$. Write $Y_r$ for the closure of products of $r$ independently parametrized copies. The dimensions are nondecreasing since $Y_r A\subseteq Y_{r+1}$. For some $r\le1+\sum_{R,j}(\dim U_{Rj,+})^2$, where $U_{Rj,+}$ is the active space, two consecutive dimensions agree. Irreducibility then gives
\[
 Y_r A=Y_{r+1}=Y_r B,\qquad
 A^r(BA^{-1})^{2r}
   =\left(\rho_R^{2r\ell}\Tr(C^2)^{2r} I\right)_{R,j}\in Y_r .
\]
Indeed $Y_r=Y_r BA^{-1}$. Returning to physical coordinates yields a positive multiple of $g_+^{-1}$ in each sector. The inverse in this argument compares two closed translates. It requires neither a physical inverse gate nor a sum over the two local choices. Each original edge now uses $r$ segments of this type and $r-1$ bridging traces. Each of the $r$ segments consumes $2b_0+2\ell$ internal labels and two tuples of $b_0$ labels shared with neighboring vertices or bridges. Counting the $(4r-1)m+1$ external separators gives the alternative sufficient threshold
\[
 n\ge 2+\ell+m\big[(8r-1)\ell+8r b_0\big].
\]

\subsection{Geometry and the restriction to real momenta}\label{sm:realbarrier}
\paragraph{Corollary (dimension of the commuting locus).}
For an orthonormal basis of $V$, $\mathcal B(V)=\sum_{a<b}\|[v_a,v_b]\|^2$ is the squared norm of the bracket on $\bigwedge^2 V$. Its zero set on the real Grassmannian of $r$-planes is empty for $r>N-1$ and has codimension $(r-1)N(N-1)$ for $1\le r\le N-1$. Indeed every commuting plane lies in a Cartan by simultaneous diagonalization. Cartans form a family of dimension $N^2-N$ since the torus normalizer adds only finite permutations. Choosing the plane inside adds $r(N-1-r)$ dimensions. A generic such plane contains a matrix with distinct eigenvalues, so its centralizer recovers the unique Cartan. Subtract this incidence dimension from $r(N^2-1-r)$. Thus almost every plane of dimension at least two admits the reduction.

\paragraph{A plane generating all of $\mathfrak{su}(3)$.}
Put $H=i\,\mathrm{diag}(1,-1,0)$ and $X=i(E_{12}+E_{21}+E_{23}+E_{32})$. In the coordinates $E_{ab}-E_{ba}$ for $ab=12,23,13$, three right-nested words are
\[
 HHHX=(8,-1,0),\quad HXHX=(0,0,-3),\quad XXHX=(13,-11,0).
\]
Thus $W_4=\mathfrak{so}(3)$. Bracketing with $H$ gives all three imaginary symmetric off-diagonal directions. Bracketing with $X$ adds two independent diagonal components. Thus $\dim W_5=5$ and the plane cannot lie in a Pauli block. One may use the length-four word directly in Sec.~\ref{sm:fixedcaps}. With the physical basis $H/\sqrt2,X/2$, the covariance in the same three coordinates has determinant $50625/16384$ and is not scalar.

The coefficient limit in Proposition~3 uses complex continuation. Two tests show why both the joint coordinates and the choice of closure matter.

In $\mathfrak{su}(4)$ take the block diagonal subspace $V=\{(x,2x):x\in\mathfrak{su}(2)\}$. Its first brackets have scale ratio four, so it generates the direct sum. Consider just the two adjoint summands $R_1,R_2$ of the beam space, identified in matching bases. For every choice of the angles the unnormalized paired blocks obey
\[
 F_{s,2}=4^s F_{s,1},\qquad \rho_2=4\rho_1 .
\]
The normalized blocks are equal, including on their joint closure. Thus $(I,2I)$ passes the separate tests at a late length and fails the joint test. Without normalization even the two raw graphs of proportionality move with length. For a word of length $b_0$ the two additional arguments on the second list have scale ratio $2^{b_0}$ each. The normalized projected edges have ratio $4^{b_0}$, while $g_2=4^{b_0}g_1$. Consequently $(g_1^{-1},g_2^{-1})$ is impossible in these coordinates. Equation~\eqref{eq:fixedinverse} has exactly the required ratio.

\paragraph{Real obstruction.}
For the full color space of $\mathrm{SU}(N)$, $N\ge2$, on the adjoint beam block and at any fixed $s>0$, the identity map lies outside the ordinary closure of the single paired blocks with $w=\bar z$, even allowing arbitrary complex scalar normalization. This includes arbitrarily nested collisions. The statement concerns one open block, with no restriction on more general reductions.

Here $W_R=\operatorname{End}(R)$. An involution anticommuting with the full adjoint algebra would commute with its brackets, which span it. In a real adjoint basis the paired map on complex matrices is
\[
 X\longmapsto\sum_{\bf a} L_s(z;{\bf a})X L_s(z;{\bf a})^\dagger .
\]
Regrouping its four indices gives $\sum_{\bf a}|L_s(z;{\bf a})\rangle\langle L_s(z;{\bf a})|$. For the identity map this regrouping gives $|I\rangle\langle I|$. Normalize the multilinear tensor of all $L_s$ by its Hilbert--Schmidt norm. The regrouped sum then has trace one. In a sequence approaching the identity the adjusted scalar must tend to the trace of $|I\rangle\langle I|$. Along any convergent subsequence of unit tensors every limiting matrix would therefore be scalar, by positivity and rank one.

\paragraph{Collision argument.}
We prove by induction on $s>0$ that for every such limiting tensor $L$, the linear span of its evaluations $L(X_1,\ldots,X_s)$ contains a nonzero singular matrix. Here each $X_i$ ranges over the real adjoint algebra. At distinct directions $L_s(z;X,\ldots,X)=X^s/\prod z_i$, by partial fractions. A nonzero adjoint $X$ is skew, kills its own Lie algebra element and has nonzero powers. In particular the tensor is nonzero, and $s=1$ is immediate.

Include the fixed point $z_0=0$. For a sequence let $d$ be the smallest distance between the $s+1$ points. Pass to a subsequence on which one minimizing pair is fixed and all differences divided by $d$ converge on the Riemann sphere. Bounded rescaled distance is an equivalence relation. Choose the class $D$ of the pair and keep a representative $c$, choosing $0$ if present. Eliminate the $r=|D|-1$ other members in a fixed order by the exact open identity
\[
 L_s=\frac{L_{\widehat i} X_i}{z_i}
 +\sum_{j\ne i,\ j>0}
 \frac{L_{\widehat i}(X_j\gets[X_i,X_j])}{z_i-z_j}.
\]
The residues are those of Sec.~\ref{sm:fixedcaps} and there is no polynomial part at infinity. Multiply by $d$ at each elimination. In every term the remaining direction list is identical. Divide by the tensor norm of this shorter product, with $L_0=I$ allowed. Its unit tensor has a convergent subsequence with nonzero limit $U$. All rescaled coefficients remain bounded. Every term using a partner outside $D$ tends to zero, even if the shorter product itself develops further collisions.

If $c\ne0$, set the eliminated slots to $A$ and the retained slot to $B$. Only brackets into $c$ survive, since $[A,A]=0$. The result is $U$ with that slot set to $(\operatorname{ad} A)^r B$, times a nonzero scalar. These values span the adjoint algebra. For fixed $A$, skewness gives $\operatorname{im}((\operatorname{ad} A)^r)=\operatorname{im}(\operatorname{ad} A)$, and the algebra is perfect. Thus the span contains the entire evaluation span of $U$, which contains a nonzero singular matrix by induction.

If $c=0$, set every eliminated slot to $A$. Only the first term at every step survives. This gives a nonzero multiple of $U(\ldots) A^r$. Choose a nonzero evaluation of $U$ and then an $A$ making this product nonzero. The ranges of the $A^r$ together span the adjoint space by the same argument. The product is singular. In both cases the rescaled limit is nonzero, so passing back to unit norm changes it by a nonzero scalar only. This contradicts the scalar condition above. Equivalently, by compactness of the unit-tensor closure, for $d_R=\dim R$ there is a gap at each fixed length,
\[
 \sup_z \frac{\sum_{\bf a}|\Tr L_s(z;{\bf a})|^2}
 {d_R\sum_{\bf a}\|L_s(z;{\bf a})\|_{\rm HS}^2}<1 .
\]
Equality would require every matrix to be scalar. No uniform gap as $s$ varies is asserted.

\paragraph{Four labels already separate the closures.}
For the full $\mathfrak{su}(2)$ choose units $J_a x=e_a\times x$. The transfer $T(X)=\Tr(X)I-X^t$ has eigenvalues $2,1,-1$. Take two singleton depths on the first list and a pair at slopes $(b,1+b)$ on the second. After multiplying by $b(1+b)$, Eq.~\eqref{eq:triplegluon} gives $(1+b)T^2-b(T^2-T)=T^2+bT$. Two such segments at $b=\pm\sqrt5$ give $T^4-5T^2=-4I$. Thus the complex closure contains the identity already at length four. The obstruction concerns this open block. It implies no lower bound for approximating the final scalar observable.

\section{Angular scans, truncation and relative accuracy}\label{sm:precision}

\subsection{Exact evaluation with frozen directions}\label{sm:scans}

Write a signed real momentum as
$p_i=\epsilon_i E_i(1,\widehat{\boldsymbol p}_i)$ with $E_i>0$,
and take the two negative labels to be $u,v$. Here the energy sign
$\epsilon_i$ is independent of helicity. Scaling both physical
spinors of a leg by $\sqrt{E_i}$ shows that
\begin{equation}
 W_{n,\mathbf h}=D(\widehat{\boldsymbol p}_1,\ldots,
 \widehat{\boldsymbol p}_n)(E_uE_v)^4\prod_i E_i^{-2}.
 \label{eq:energy}
\end{equation}
One nonzero-energy reference event fixes $D$, including the angular numerator. All subsequent energy scans at these directions cost $O(n)$ operations. We next let $L$ directions vary.

\paragraph{Proposition~4 (after preprocessing).}
Fix two noncollinear beams and a prescribed MHV word. Choose $L\ge4$
active outgoing labels. Freeze all other momenta and the energies of
all but four active legs. Assume that the directions of the beams and
frozen outgoing legs are pairwise distinct. For these frozen data let
$\mathcal U$ be any nonempty open patch of the $2L$ real angular
coordinates on which the four designated null directions are linearly
independent, the four energies solved by conservation are positive,
and all directions are distinct.

Before the query the evaluator may choose its entire program and
arbitrary real constants as functions of the frozen data. This
includes values at reference events fixed in advance. Online we
charge the operations and tests of Sec.~\ref{sm:limits}. For
\emph{each} such deterministic evaluator $A$ exact throughout
$\mathcal U$, there is a null set $Z_A\subset\mathcal U$ such that
at every $x\in\mathcal U\setminus Z_A$,
\begin{equation}
 \underline L(\Perm_k)\le C_N\big(S_A(x)+L\big)(2k+1)^2
 \quad\text{if}\quad k\ge2,\quad L\ge 1+6m(2k^2+2k),
 \label{eq:online}
\end{equation}
where $m$ counts the distinct nonzero eigenvalues other than $C_A$
in Sec.~\ref{sm:tensors}. The bound holds for every choice of frozen data
satisfying the assumptions. $C_N$ is independent of the number
of frozen legs. The null set can depend on the program, patch
and frozen data.

\paragraph{Step 1. Active variables only.}
A fixed frame puts the beams at $0,\infty$. In stereographic coordinates a specified energy transforms by a known rational factor. With the total frozen momentum precomputed, forming the residual momentum, solving the four energy equations and constructing the active momenta cost $O(L)$. The full-dimensional angular chart complexifies by $(x_i,y_i)\mapsto(z_i,w_i)=(x_i+iy_i,x_i-iy_i)$. The frozen scale product is constant, so removing all scales and the nonzero numerator in Eq.~\eqref{eq:directions} also costs $O(L)$.

Fix the program after preprocessing. Its finite paths form a countable family with analytic tests on stable prefixes. Hence its cost $s$ is locally constant almost everywhere (\leanref{Amplitude.AnalyticPaths.locally_constant_cost_ae}). On the stable path of Sec.~\ref{sm:limits}, the shared Taylor tuple of the stripped function through order $2k$ has border size $O_N((s+L)(2k+1)^2)$. Its coefficients are rational in the active centers. Pulling back the closed size condition along this coefficient map extends the bound from the real neighborhood to every regular complex center. Only these coefficients are continued, so the dependence of the program on frozen data can be discontinuous.

\paragraph{Step 2. Keep the frozen directions fixed.}
For a set $I$ of labels between the two beams write the adjoint sum
\begin{equation}
 M_I(z;c_I)=\sum_{\sigma\ {\rm ordering\ of}\ I}
 \frac{J_{c_{\sigma_{|I|}}}\cdots J_{c_{\sigma_1}}}
 {z_{\sigma_1}\prod_{j=2}^{|I|}
          (z_{\sigma_j}-z_{\sigma_{j-1}})},\qquad M_\varnothing=I_d .
 \label{eq:frozenmatrix}
\end{equation}
Use the normalization
$\mathcal D_I(z,w)=\sum_{c_I}\Tr(M_I(w;c_I)^t M_I(z;c_I))$,
which contracts both beam colors. By Sec.~\ref{sm:directions} it differs from the
stripped trace expression only by a nonzero convention factor.
Let $A_0$ be the active labels and $F$ the frozen outgoing labels
with directions $a,\bar a$. Each $a_j$ is finite and nonzero.
Scale both active lists by $t$, retaining independent $z,w$. Then
\begin{equation}
 \lim_{t\to0} t^L M_{A_0\cup F}(tz,a;c)
          = M_F(a;c_F)\,M_{A_0}(z;c_{A_0}) .
 \label{eq:cutchain}
\end{equation}
Only an active label preceded by the root or another active label can supply a denominator of order $t$. Thus all $L$ active labels must come first, leaving the first frozen difference equal to its coordinate in the limit.

Reality of the $J_a$ and conjugacy of the frozen directions give
\[
 B=\sum_{c_F}M_F(a;c_F)^\dagger M_F(a;c_F)=\beta I_d .
\]
Indeed simultaneous color rotation preserves the sum, so irreducibility of the complex adjoint gives the scalar form. Assign one nonzero basis element $H$ to all $f=|F|$ frozen labels. Grouping orderings by first label, translating by its coordinate and inducting gives
\[
 M_F(a;H,\ldots,H)=J_H^f\Big/\prod_{j\in F}a_j .
\]
The induction uses $\sum_i[a_i\prod_{j\ne i}(a_j-a_i)]^{-1}=(\prod_i a_i)^{-1}$ by partial fractions of $\prod_j(a_j-x)^{-1}$ at zero. The nonzero real skew matrix $J_H$ is not nilpotent. Thus $\beta=d^{-1}\sum_{c_F}\|M_F(a;c_F)\|_F^2>0$, with $\beta=1$ for $F=\varnothing$. No conservation law on the isolated frozen chain is needed.

\paragraph{Step 3. Transfer the cost.}
Combining the two copies of Eq.~\eqref{eq:cutchain} gives
\begin{equation}
 \lim_{t\to0} t^{2L}\mathcal D_{A_0\cup F}(tz,a;\,tw,\bar a)
      =\beta\,\mathcal D_{A_0}(z,w).
 \label{eq:frozenreduction}
\end{equation}
For $t\ne0$ the substitution costs $O(L)$ and $t^{2L}/\beta$ is a scalar independent of the query. On Taylor tuples the substitution and rescaling are polynomial maps. Equation~\eqref{eq:frozenreduction} makes the output coefficients regular at $t=0$ for generic active centers, so the joint size bound survives the specialization of Sec.~\ref{sm:limits} (\leanref{Amplitude.ChartDensity.specialize_joint}). This step uses the stripped rational function and requires no physical energy solve at $t=0$. Fix one active label at 1 in both lists and apply Secs.~\ref{sm:directions}--\ref{sm:matchings} to the other $L-1$ labels. This proves Eq.~\eqref{eq:online}. \hfill$\square$

The exceptional null set depends on the evaluator. A program can store the answer at any prescribed $x_*$, test $x=x_*$ in $O(L)$ operations and use the general evaluator elsewhere. The bound allows precomputed scalars and the analytic gates of Sec.~\ref{sm:limits}, excluding arbitrary query oracles and finite precomputed samples. For $L=\lfloor n^\eta\rfloor$, $0<\eta<1$, Eq.~\eqref{eq:online} and the permanent bounds give superpolynomial exact online cost in $n$. Fixed $L$, lower-dimensional scans and finite relative precision lie outside this conclusion.

\paragraph{An interpolation basis.} For the full MHV sum with beams at $0,\infty$, freeze $f=n-2-L$ outgoing directions and vary $z_1,\ldots,z_L$ on an open query patch. Delete these labels in reverse order by Eq.~\eqref{eq:exactward}. At step $j$ a parent $\phi(j)$ can be zero, a frozen direction or an earlier variable. The stripped tensor is $\sum_\phi b_\phi T_\phi$ with constant $T_\phi$, so
\begin{equation}
 b_\phi=\prod_{j=1}^L(z_j-z_{\phi(j)})^{-1},\quad
 R=\prod_{j=1}^L(f+j),\quad
 \mathcal D=b^\dagger G b,\quad
 G_{\phi\psi}=\langle T_\phi,T_\psi\rangle .
 \label{eq:reusebasis}
\end{equation}
Successive residues at the chosen parents isolate each of the $R$ coefficients in a linear combination of the $b_\phi$. Complexifying the real patch makes the two lists independent, so the products of the two bases are also independent. Thus point evaluations span the dual of the real space of Hermitian forms, or a nonzero form would vanish on the patch. Interpolation at $R^2$ suitable queries determines $G$. After preprocessing, evaluation including the scales costs $O(LR+R^2+L)$, polynomial at fixed $L$. This sufficient sample count makes no claim about conditioning or the cost of the reference values.

\paragraph{Allowing $L$ unrestricted outgoing labels.}
Let $B_0$ consist of these labels and both beams, and let $F_0$ denote the remaining legs. For a fixed assignment $\mathbf c$ to $B_0$, set $\alpha_e(H)=H_{bb}-H_{aa}$ on $E_{ab}$ and zero on diagonal colors. In a finite chart the stripped physical weight is exactly
\begin{equation}
 \sum_{\mathbf c}|F_{B_0}(z;\mathbf c)|^2
 \prod_{j\in F_0}\sum_s
 \left|\sum_{e\in B_0}\frac{\alpha_e(H_s)}{z_j-z_e}\right|^2 .
 \label{eq:mask}
\end{equation}
Here the $H_s$ form an orthonormal basis of the full Cartan, or of the chosen common diagonal subspace. The all-diagonal two-point term vanishes upon insertion of the first extra leg. Equation~\eqref{sm:two-determinants} evaluates each balanced kernel in cubic arithmetic cost by elimination. Pivoting is allowed, or one may work at generic points with fixed pivots. There are at most $(N^2-1)^{L+2}$ assignments on $B_0$. Each of the $|F_0|$ diagonal sums costs $O_N(L+2)$ operations. Thus the total arithmetic cost, also for any common diagonal subspace, is
\[
 O_N\!\left((N^2-1)^{L+2}\big[(L+2)^3+n(L+2)\big]\right).
\]
Here $L$ counts unrestricted colors. In the online problem it counts moving directions.

We can also restrict the frozen colors in Proposition~4. When there are frozen outgoing legs, take their common diagonal subspace to be nonzero. With the zero projector on even one such leg the weight vanishes identically. After Eq.~\eqref{eq:cutchain} let $B_F$ be the frozen positive matrix with the restricted color sum. In general $B_F$ need not be scalar. The unrestricted sum on the active side, including the beam at zero, gives
\[
 Q_A=\sum_{c_A} M_A(z;c_A)M_A(w;c_A)^t
       =\mathcal D_A(z,w) I_d/d .
\]
This follows by simultaneous adjoint invariance and irreducibility even for independent $z,w$. The limit contracts to $\operatorname{Tr}(B_F Q_A)$. Its coefficient $\operatorname{Tr}(B_F)/d$ is positive since assigning the same nonzero Cartan generator to every frozen leg gives the nonzero matrix in Eq.~\eqref{eq:frozenmatrix}. For no frozen legs the coefficient is one. Thus Eq.~\eqref{eq:online} applies with no extra labels. This step extends to any fixed frozen restrictions for which $\operatorname{Tr} B_F>0$.

\subsection{Truncation in a color basis}\label{sm:support}

At an event with $0<W_n<\infty$, let $M$ strings in a product of local Hilbert--Schmidt orthonormal bases of $\mathfrak{sl}_N(\mathbb C)$ carry a fraction $p\ge1-\epsilon$ of $W_n$, with $0\le\epsilon<1/2$. Both the bases and the strings may depend on the event. We claim
\begin{equation}
 M\ge(1-2\epsilon)c_N^{-n},\qquad 0<c_N<1,
 \label{sm:support-estimate}
\end{equation}
with $c_N$ depending only on $N$. For $N=3$ with the six off-diagonal matrix units and any real orthonormal Cartan pair on each leg one can take $c_3=1/\sqrt6$ for that class of bases.

Let $P$ project onto the chosen strings and $U=\operatorname{Ad}(g)^{\otimes n}$ for $g\in\mathrm{SU}(N)$. Simultaneous conjugation fixes each color tensor $T_h$, hence also $\rho=\sum_h T_h T_h^*/W_n$. Put $Q=UPU^*$. The projection estimate \cite{DonohoStark1989,EladBruckstein2002} gives
\begin{equation}
 2p=\Tr\rho(P+Q)\le\|P+Q\|\le1+\|PQ\|
 =1+\|PUP\|\le1+M\prod_i m_{B_i}(g).
 \label{sm:projection-norm}
\end{equation}
Here $m_B$ is the largest entry modulus of $\operatorname{Ad}(g)$ in basis $B$. For the lower bound on $\|PUP\|$ use the invariant ensemble $T_h/\sqrt{W_n}$ (\leanref{Amplitude.ColorSupport.invariant_compression_mass}). For the upper bound each matrix element on the retained strings factors over the legs, so the Frobenius norm is at most $M\prod_i m_{B_i}(g)$.

For three colors take the unitary Fourier matrix up to phase. Root-to-root overlaps have modulus $1/3$ and Cartan-to-Cartan overlaps vanish. For any real traceless unit diagonal the two nonconstant Fourier coefficients are conjugate, giving mixed overlaps of modulus $1/\sqrt6$ by Parseval. The inverse transform gives the reverse overlaps. With these tensor entries the bound holds for independently chosen real Cartan pairs (\leanref{Amplitude.ColorSupport.su3_real_cartan_string_support}).

For arbitrary bases, $m_B\in[(N^2-1)^{-1/2},1]$. Equality at one requires mapping one basis line onto another. Each such set is empty or a coset of a proper closed line stabilizer, since an invariant complex line would be an ideal by differentiation. Connectedness gives empty interior, so $m_B<1$ on a nonempty open set for each $B$. By continuity and compactness, $\log c_N=\max_B\int\log m_B(g)\,dg<0$ for normalized Haar measure. Averaging $\sum_i\log m_{B_i}$ selects a single rotation with $\prod_i m_{B_i}(g)\le c_N^n$. This proves Eq.~\eqref{sm:support-estimate} from strictness and tensor factorization (\leanref{Amplitude.ColorSupport.compact_color_string_support}).

\subsection{The angular hierarchy and the exact expansion}\label{sm:hier}

For the full color sum at fixed MHV helicities, angular separation permits a different truncation that retains interference. We count exact arithmetic operations. The expansion in connected corrections is related to algorithms for polymer models \cite{HPR,MH}.

Place beams at $0,\infty$ as in Sec.~\ref{sm:directions}. Consider a rooted full binary tree on the $n-1$ finite labels, including zero. The root has depth zero. Process internal nodes in decreasing depth, with a fixed order for ties. At a node $v$ delete one child representative $i$ and retain the other $j_*$ as representative of $v$. Fix these choices in advance, keeping zero to the end. All current finite labels other than $i,j_*$ are alternative targets $j$. Define
\begin{equation}
 b(v,j)=\operatorname{depth}(v)-\operatorname{depth}(\operatorname{LCA}(v,j)),
 \qquad
 r(v,j)=\frac{z_i-z_{j_*}}{z_i-z_j}.
 \label{eq:hier}
\end{equation}
Here LCA denotes the lowest common ancestor, with $j$ viewed as a leaf. All alternatives have $b(v,j)\ge1$.

\paragraph{Proposition~5.}
Fix $N\ge2$ and $0<\epsilon\le1$. Consider a real $n$-leg event with $n\ge4$, distinct directions and a fixed MHV word. Suppose a tree and schedule are given for which
\[
 |r(v,j)|\le\delta^{b(v,j)},\qquad \delta=1/512
\]
for every alternative. The full-color weight $W$ admits a deterministic estimate $\widehat W$ with $|\widehat W-W|\le\epsilon W$ in
\[
 \operatorname{poly}(n)+n\,2^{O_N(\lceil\log_2(n/\epsilon)\rceil)}
\]
arithmetic operations and tests. The same bound holds with only the event as input if \emph{some} tree and schedule satisfy the inequalities with $\delta_0=1/1024$ in place of $\delta$. No precomputed amplitudes are required. The $1/1024$ condition holds on nonempty real open patches with fixed beams for every $n\ge6$.

\paragraph{Proof.}
In Eq.~\eqref{eq:exactward} bracket the deleted color $i$ into its scheduled target $j_*$ or deviate to $j$. Only $i$ disappears, so every history $a$ has the same available labels. Divide the real bracket by $\sqrt{C_A}$ to obtain $B:V\otimes V\to V$ with $BB^t=I$. Contracting the binary tree of $B$'s against its copy leaves the pairing at infinity, so $\|T_a\|^2=d=N^2-1$. Let $r_a$ be the product of the ratios in Eq.~\eqref{eq:hier} over deviations. In the normalization of Eq.~\eqref{eq:frozenmatrix},
\begin{align}
 \mathcal D&=d C_A^{n-2}\prod_v |z_i-z_{j_*}|^{-2}\, Z,\notag\\
 Z&=\sum_{a,a'} r_a\overline{r_{a'}}\,g(a,a'),\qquad
 g(a,a')=d^{-1}\langle T_{a'},T_a\rangle,\quad |g|\le1.
 \label{eq:treeZ}
\end{align}
A common convention for the order of the two inputs of $B$ is understood. The scheduled pair of histories contributes one.

\paragraph{Factorization of disconnected changes.}
For each deviation $v\to j$, mark the path from $v$ to the next scheduled use $w$ of $j$, even if $w$ retains $j$. Such a use exists since $j$ lies outside the merging pair. On the tree of internal nodes take the union of marked vertices and edges from both histories. Components can be adjacent across unmarked edges.

At $v$ pass $j_*$ through unchanged and route the deleted input to the $j$ input at $w$. Compose all arrivals there chronologically before the operation at $w$. This realizes the history since $j$ has no intervening scheduled use. No extra wire crosses an unmarked edge. A cut there exposes one adjoint pair in the doubled contraction. Both sides are invariant under simultaneous adjoint rotations, so each is proportional to $\Omega$. Inserting $\Omega\Omega^t/d$ preserves invariance and allows every such cut.

After division by the nonzero scheduled contraction, $g(a,a')$ is the product of the individual normalized Gram factors, each bounded by one. Conversely, fixed deletions and representatives allow any vertex-disjoint components to be superimposed. Hence $Z$ sums products of weights $w_\gamma$ over sets of vertex-disjoint connected changes $\gamma$. Each change records the deviations in one component on both copies. Its weight is its isolated Gram factor times its ratios. For marked vertices $S_\gamma$ and total cost $m_\gamma=\sum b(v,j)$ over both copies,
\[
 |w_\gamma|\le\delta^{m_\gamma},\qquad |S_\gamma|\le3m_\gamma .
\]
Indeed, put $a=\operatorname{LCA}(v,j)$ and $b=b(v,j)$. The next scheduled use $w$ of $j$ is at or below $a$, since $j$ must participate by the time the two branches of $a$ merge. Also $w$ has depth at most that of $v$. Both endpoints are thus within $b$ edges of $a$, so the path has at most $2b+1\le3b$ vertices.

\subsection{Relative error, cost and physical events}\label{sm:bounds}
Fix an internal vertex $x$. Encode a deviation whose path $P$ meets $x$ by the copy, ancestor $a$, node $v$ and target $j$. At cost $b$, there are at most $b+1$ ancestors of $x$ including itself and at most $2^b$ nodes $v$ at distance $b$ below $a$. The opposite branch supplies at most $2^b$ targets, since its current clusters are disjoint and all mergers deeper than $v$ have occurred. Thus at most $2(b+1)4^b$ records of cost $b$ meet $x$.

\paragraph{Connected changes.}
Set $c=6/5$. Let $h_\gamma$ count the deviations in $\gamma$ and put
\[
 F_h=\max_x\sum_{\substack{\gamma:\,x\in S_\gamma\\h_\gamma\le h}}
 c^{|S_\gamma|}(2\delta)^{m_\gamma}.
\]
In a fixed order remove the first record through $x$. Each remaining component meets its path $P$. Assign each component to its first contact along $P$ from $v$. The contacts are distinct by vertex disjointness. Union with the removed record recovers the change.

Each position on $P$ contributes at most $1+F_{h-1}$ including the empty choice. The costs add and support sizes are subadditive. With this injective encoding, summing over independent choices gives an upper bound (\leanref{Amplitude.HierarchyBounds.contact_bound}). Thus $F_0=0$ and, with $b_*$ the largest available cost of one deviation (zero if none),
\[
 F_h\le\sum_{b=1}^{b_*} 2(b+1)4^b(2\delta)^b[c(1+F_{h-1})]^{2b+1}.
\]
If $F_{h-1}\le1/3$, the bracket is at most $8/5$. At $\delta=1/512$ the sum is bounded by $\frac{16}{5}\sum_{b=1}^{b_*}(b+1)25^{-b}\le49/180<1/3$. This closes the induction (\leanref{Amplitude.HierarchyBounds.recurrence}). Taking $h$ large enough to include all histories and using $|w_\gamma|\le\delta^{m_\gamma}$ gives
\[
 \sum_{\gamma:\,x\in S_\gamma}c^{|S_\gamma|}2^{m_\gamma}|w_\gamma|\le1/3
 \quad\text{for every vertex }x.
\]

\paragraph{Relative error.}
Find $p=\lceil\log_2(n/\epsilon)\rceil$ by doubling until $2^p\epsilon\ge n$. For $\tau\in[0,1]$, put $w_\gamma(\tau)=\tau w_\gamma$ if $m_\gamma>p$ and $w_\gamma(\tau)=w_\gamma$ otherwise. The sum $Z_U(\tau)$ over disjoint changes supported in $U$ is real because exchanging histories conjugates each term and preserves supports and costs. For $x\in U$, partition the sum according to coverage of $x$ and take real parts to obtain
\[
 Z_U=Z_{U\setminus\{x\}}+
 \sum_{x\in S_\gamma\subseteq U}
 \operatorname{Re}w_\gamma(\tau)\,Z_{U\setminus S_\gamma}.
\]

Since $m_\gamma\ge1$, $2|\operatorname{Re}w_\gamma(\tau)|\le2^{m_\gamma}|w_\gamma|$. Start with $Z_\varnothing=1$. Deleting $S_\gamma\setminus\{x\}$ from $U\setminus\{x\}$ by induction costs at most a factor $c^{|S_\gamma|-1}$. Thus the local bound gives $|Z_U/Z_{U\setminus\{x\}}-1|\le1/(6c)=5/36<1-1/c$. This closes the induction, giving $Z_U>0$ and $Z_{U\setminus S}/Z_U\le c^{|S|}$ for every $S\subseteq U$ (\leanref{Amplitude.HierarchyBounds.deletion}).

Take $U$ to be all $n-2$ internal vertices. Differentiating the finite sum marks one change of cost above $p$. All remaining changes avoid its support, giving
\[
 Z'_U(\tau)=\sum_{m_\gamma>p}
 \operatorname{Re}w_\gamma\,Z_{U\setminus S_\gamma}(\tau).
\]
Each support is nonempty. By the deletion bound and summation over vertices,
\[
 \left|\frac{d}{d\tau}\log Z_U(\tau)\right|
 \le\sum_{m_\gamma>p} c^{|S_\gamma|}|w_\gamma|
 \le n\,2^{-p}/3\le\epsilon/3 .
\]
With the real covering and derivative identities above and $|U|\le\epsilon 2^p$, the logarithmic estimate gives $|Z_U(0)/Z_U(1)-1|\le e^{\epsilon/3}-1\le\epsilon$ (\leanref{Amplitude.Precision.truncation}). The cutoff applies to each connected change, so arbitrarily many small disjoint ones may contribute.

\paragraph{Computation.}
At a specified vertex the number of changes of cost $m$ touching it is at most $2^{18m}$. The internal tree has degree at most three. A depth-first traversal from the vertex encodes a connected set of size $s$ in at most $9^{s-1}$ words. Summing to $3m$ gives at most $9^{3m}$. Assign nonnegative costs totaling $m$ to the $2s$ slots of the two histories in at most $2^{m+2s}$ ways. The target count above gives at most $2^m$ choices in all. Multiplication gives the claimed bound. Enumerate the candidates with this encoding, discarding invalid ones and counting each valid change once.

At $\tau=0$ use the covering recurrence at the root of each subtree, in postorder. Removing a connected support containing that root leaves disjoint descendant subtrees with independent sums. For each candidate of cost at most $p$, only $O(p)$ bracket tensors remain after the exterior scheduled branches are contracted to identity pairings. Its Gram factor takes $d^{O(p)}$ operations by direct summation. Precompute target lists and ratios in polynomial time. Enumeration and the subtree recurrence take $n\,2^{O_N(p)}$ operations. Restoring the kinematic factors preserves the relative error.

\paragraph{Recovering a hidden hierarchy.}
Suppose a schedule works at $\delta_0=1/1024$. Write $D_v$ for the distance between the child representatives at $v$. At an internal child $u$ the eventual representative of its sibling is already available, since it survives until $v$. This alternative has $b=1$ and lies within $D_u+D_v$ of the label deleted at $u$. Thus
\[
 D_u\le\delta_0(D_u+D_v),\qquad
 D_u\le\rho D_v,\qquad \rho=1/1023 .
\]
Summing displacements down a branch places each leaf within $\rho D_v/(1-\rho)$ of the representative of its branch. Put $\eta=2\rho/(1-\rho)=1/511$. Distances across the split lie in $[(1-\eta)D_v,(1+\eta)D_v]$, whereas distances within a child are at most $(1+\eta)\rho D_v<(1-\eta)D_v$. Thus a farthest pair crosses the split and assigning leaves to the nearer endpoint recovers both children.

Recurse on the children, using $O(n^3)$ operations and tests on squared distances overall. Choose any deepest-first schedule retaining zero to the end. If $a=\operatorname{LCA}(v,j)$, then $D_v\le\rho^b D_a$, so the new representatives obey
\[
 |r(v,j)|\le\frac{1+\eta}{1-\eta}\rho^b
 \le\left(\frac{1+\eta}{1-\eta}\rho\right)^b
 < (1/512)^b .
\]
The sibling tests thus imply recovery and the relaxed bounds for every choice of representatives (\leanref{Amplitude.HierarchyRecovery.recovery}). Test the $1/512$ inequalities before evaluation. Success certifies the guarantee and failure excludes the stronger promise, without deciding feasibility at $1/1024$. \hfill$\square$

\paragraph{Physical events.}
Take incoming matrices $\operatorname{diag}(A,0)$ and $\operatorname{diag}(0,B)$ with $A,B>0$, and represent outgoing null momenta by $s(1,z,\bar z,|z|^2)$ in matrix entries. For $0<a<\delta_0/8$ put $\ell^2=B/[A a(1+a^2)]$. Choose four directions and scales
\[
 z=\ell(-a+ia^2,-a-ia^2,1+a,1-a),\qquad
 s=\frac{A}{2(1+a)}(1,1,a,a).
\]
The transverse sum vanishes and the diagonals sum to $A,B$. These noncollinear points cannot share a circle. In units of $\ell$, conjugation symmetry and $1\pm a$ would force center $1$ and radius $a$. Thus the four scales are locally solvable.

Split off the far pair at the root, then separate zero from the near pair. At depth $h$ the distances are between $\ell a^h/2$ and $3\ell a^h$. To split another outgoing leaf at depth $h$, retain its position and offset the new child by $\ell a^h$. Later displacements total at most $\ell a^{h+1}/(1-a)$ per branch, preserving these bounds. Thus $|r(v,j)|\le6a^{b(v,j)}<\delta_0^{b(v,j)}$. Give the new legs small positive scales and solve again for the original four. Positivity and strict inequalities persist on real open patches for every $n\ge6$. Proposition~1 applies there for $k\ge2$ and $n\ge b_N k^2$. The approximation bound does not cover generic jet separations.

\section{Verification}\label{sm:checks}
\paragraph{Reading the Lean links.}
Each Lean link opens a theorem and its proof at commit \texttt{abce985} of Ref.~\cite{Software}. For example, in Eq.~\eqref{eq:colorperm} the paper derives the trace weights from a color contraction. Lean~24, \texttt{Amplitude.Matching.trace\_matching}, takes a nonzero real symmetric $K$ and proves that summing these weights over the second matching gives a positive multiple of the permanent for every real $Y$. The extension to complex $Y$ then follows by polynomial identity. The hypotheses of each linked theorem specify the inputs required from the surrounding argument.

Search \texttt{anc/ProofGuide.txt} by link number to read the statements offline. To reproduce them, build the pinned project following the \href{https://github.com/ybzhang-nxu/amplitude-complexity-barriers/blob/abce98556f5015dfe05e0192855160fedda7a945/lean/README.md}{build instructions}, then run \texttt{lake env lean /path/to/anc/ProofGuide.lean} from \texttt{lean/}. The queries use \texttt{\#check} for types and \texttt{\#print axioms} for dependencies. The full \texttt{Audit.lean} reports dependencies for 391 declarations under Lean~4.33.1, including the imported Theorem~1.4 of Ref.~\cite{Claude}. The quantitative degree-component bound uses the written Theorem~1.1 of Ref.~\cite{OpenAI}.

\paragraph{Scope of the reductions.}
The paper supplies the pole, splitting and soft laws, the color contractions and their angular realization, the leg counts and the fast resultant algorithm. For field operations, curve inputs and regular square roots, $s$ centered gates through order $k$ use at most $7s(k+1)^2$ tape nodes (\leanref{Amplitude.JetCompiler.compile_tape}). Given the positive orders through $k$ of the squared permanent on that tape, recovery adds at most $k(k+5)+1$ nodes (\leanref{Amplitude.GravityCompiler.compile_permanent}). The general unary estimate assumes fast convolution. The relative-error estimate uses the covering identities and local bounds proved in Sec.~\ref{sm:bounds}.

For the event and mean bounds one supplies a countable analytic trace, an absolutely continuous law of full mass on the open domain and a reduction on each open patch of constant cost. One route uses a regular series program with Laurent specialization (\leanref{Amplitude.EventBound.event_and_mean_bound}). The other uses a joint coefficient bound and assumes rational curve selection with size control \cite{Burgisser} for the recovered single output (\leanref{Amplitude.ClosureBound.event_and_mean_of_joint}).

\paragraph{Finite checks.}
With Python~3.10+, NumPy, SymPy and assertions enabled, \texttt{python3 -B anc/verify.py} compares 44 outputs with \texttt{anc/expected.txt}. See \texttt{anc/README.md} for inputs.

\paragraph{Residues and helicity sums.}
At eight and nine points, independent MHV-vertex and KLT calculations \cite{MHVrules,Risager,KLT,Kernel} test the sum of both matching terms. With $x_j=5+(j-3)2^{-20}$, $e=p=1000003$ and either reference spinor $(11,1)^t$ or $(31,1)^t$, the (gluon, gravity) residues modulo $p$ are $(671541,891696)$ and $(84802,952661)$. With the KLT sign $(-1)^n$, the low digit of $p^2\mathcal M_n(p)\bmod p^2$ vanishes and the second gives the residue by Sec.~\ref{sm:slice}. Further checks cover 512 gluon helicity and color residues, terminal orthogonality at $k=2,4$, all 256 helicities in the eight-point gravity projection, the soft limit and Taylor extraction through $k=6$. On 56 rational inputs at four through ten points, including 28 zeros, direct Hodges minors agree with the fixed-degree resultant in Eq.~\eqref{sm:resultant-formula}.

\paragraph{Color and angular limits.}
The leading cyclic and adjoint expressions agree modulo $1000003$ at two depth orders for every seven-leg $\mathrm{SU}(2)$ assignment. At $k=3$, 36 of 18564 site choices survive routing. Tests with asymmetric tensors detect all 23 incorrect uniform index permutations. For $\mathrm{SU}(3)$ and $C_A=3$, $\Tr K^4=108$ and $\Tr K^8=6993/16$. Tests distinguish transpose from adjoint, check common lengths, detect projection before covariance insertion and verify the exact $\mathrm{SU}(3)$ overlaps in Sec.~\ref{sm:support}. Two nonconjugate frozen tails give zero contraction. Large label counts describe contractions after limits. Some inverse checks use floating point. At two conserved six-leg events the sum over $24^2$ history pairs agrees with the exact $\mathrm{SU}(2)$ color sum. We tested cutoffs three through six and tree recovery on 2047 synthetic tree shapes.

\end{document}